\documentclass[aps,prx,reprint,longbibliography,floatfix,10pt,superscriptaddress,nofootinbib]{revtex4-2}
\usepackage{amsmath,amssymb,bm,graphicx,booktabs}
\usepackage[dvipsnames]{xcolor}
\usepackage[colorlinks=true,citecolor=MidnightBlue,linkcolor=MidnightBlue,urlcolor=MidnightBlue]{hyperref}

\newcommand{\ii}{\mathrm{i}}
\newcommand{\hc}{\mathrm{h.c.}}
\newcommand{\id}{\mathbf{1}}
\newcommand{\ket}[1]{\lvert #1\rangle}
\newcommand{\bra}[1]{\langle #1\rvert}
\newcommand{\Z}{\mathbb{Z}}

\graphicspath{{figures/}}

\makeatletter
\newcommand{\bibcontrol}{\immediate\write\@auxout{\string\citation{apsrev42control}}}
\makeatother

\begin{document}

\title{Intrinsic fractional Josephson effect}

\author{Taige Wang}
\affiliation{Department of Physics, Harvard University, Cambridge, MA 02138, USA}
\affiliation{Materials Research Laboratory, Massachusetts Institute of Technology, Cambridge, MA 02139, USA}

\author{Da-Chuan Lu}
\affiliation{Department of Physics, Harvard University, Cambridge, MA 02138, USA}
\affiliation{Department of Physics and Center for Theory of Quantum Matter, University of Colorado, Boulder, CO 80309, USA}

\author{Ashvin Vishwanath}
\affiliation{Department of Physics, Harvard University, Cambridge, MA 02138, USA}

\date{\today}

\begin{abstract}
The Josephson effect probes coherent charge-$2e$ Cooper-pair transfer between superconductors. In a fractional Josephson effect, individual current-phase branches have periodicity greater than $2\pi$. However, such periodicity need not imply bulk charge fractionalization, as illustrated by $4\pi$-periodic Majorana zero-mode junctions. Conversely, we show here that bulk fractionalization alone does not guarantee a protected fractional response. Focusing on Corbino junctions, where localized zero modes are absent, we establish a general criterion for an intrinsic, protected fractional Josephson effect: the insulating barrier must host a fractionally charged anyon with bosonic self-statistics that condenses at both contacts. Boundary condensation exponentially suppresses avoided crossings between branches. Unlike in Majorana junctions, this topological response is also resistant to quasiparticle poisoning. We illustrate why this condensation requirement is essential through an exact solution of the bosonic $\nu=1/2$ Laughlin junction, where semionic statistics prevent boundary condensation and leave unprotected finite-size branch splittings. Our criterion likewise rules out a protected fractional Josephson effect in the $\nu = 1/3$ Laughlin state, while permitting a $6\pi$-periodic response in the chiral $\nu = 4/9$ Jain state. Particularly promising for experiments is a $6\pi$ excitonic Josephson effect in $\nu = 1/3 + 2/3$ quantum Hall bilayers contacted by exciton condensates rather than superconductors. An open Hall-bar geometry enhances the Josephson coupling while preserving this protection and enabling microwave detection with existing experimental capabilities.
\end{abstract}

\maketitle
\raggedbottom

\section{Introduction}
\label{sec:intro}

Tunneling of charge-$2e$ Cooper pairs between two superconductors across an insulating barrier produces a $2\pi$-periodic current-phase relation and an AC Josephson current at frequency $2eV/h$ under a voltage bias $V$~\cite{Josephson1962,AndersonRowell1963,AmbegaokarBaratoff1963}. In this paper, we ask under what conditions a junction instead exhibits a fractional Josephson effect, in which individual current-phase branches repeat only after the phase difference advances by multiples of $2\pi$. We focus on barriers with two-dimensional topological order hosting gapped excitations with fractional charge and anyonic statistics, as exemplified by fractional quantum Hall (FQH) liquids~\cite{Laughlin1983,Wen1990}.

A familiar route to the fractional Josephson effect occurs without bulk charge fractionalization through localized Majorana zero modes~\cite{Kitaev2001}. In Fu--Kane quantum spin Hall junctions and superconducting nanowires, single-electron tunneling produces two $4\pi$-periodic branches distinguished by fermion parity that permute under a $2\pi$ phase advance and generate an AC current at $eV/h$~\cite{Kitaev2001,Kwon2004,FuKane2008,FuKane2009,Lutchyn2010,Oreg2010,Alicea2012,Beenakker2013}, while parafermion domain walls extend this zero-mode mechanism to FQH edges~\cite{Lindner2012,Cheng2012,Clarke2013,Vaezi2013,Mong2014,AliceaFendley2016,Cao2024}. Such zero-mode responses rely on conservation of fermion parity. Unpaired electrons entering from the leads can switch the system between branches, destroying the fractional Josephson effect through quasiparticle poisoning~\cite{FuKane2009,Badiane2011,RainisLoss2012,FrombachRecher2020}. Although fractional signatures have been reported experimentally~\cite{Rokhinson2012,Wiedenmann2016,Bocquillon2017,Deacon2017,Laroche2019}, sweeping faster than the electron poisoning rate requires higher voltages or microwave frequencies, where Landau--Zener transitions even in topologically trivial superconductor-normal-superconductor (SNS) junctions can produce false fractional radiation and missing Shapiro steps~\cite{SauBergHalperin2012,Houzet2013,Dominguez2017,SauSetiawan2017,Dartiailh2021,ZhangFrolov2025}.

\begin{figure}[!tbp]
\centering
\includegraphics[width=\columnwidth]{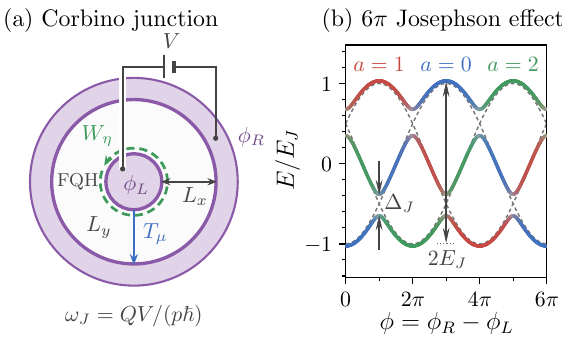}
\caption{Intrinsic fractional Josephson junction. (a) Corbino annulus (shown for an FQH barrier) of width $L_x$ and circumference $L_y$ between charge-$Q$ condensate contacts ($\phi_L, \phi_R$) under bias $V$, showing radial charge-$Q/p$ anyon tunneling $T_\mu$, circumferential winding $W_\eta$ switching between Josephson branches, and the expected fractional AC frequency $\omega_J = QV/(p\hbar)$. (b) $6\pi$-periodic branches without branch mixing (dashed) and exact energy levels with branch mixing (solid, colored by overlap with branches $a = 0, 1, 2$), showing peak-to-peak amplitude $2E_J$ and avoided crossing $\Delta_J$.}
\label{fig:tcSpectrum}
\end{figure}

 This fragility motivates a distinct route based on charge fractionalization in topologically ordered matter. To isolate the role of bulk topological order, we consider a Corbino junction formed by two concentric condensate contacts separated by a gapped topologically ordered annulus, shown in Fig.~\ref{fig:tcSpectrum}(a), whose closed-ring contacts lack endpoints or domain walls that can host localized zero modes. This geometry is well established experimentally in quantum Hall, bilayer exciton, and topological-insulator Josephson studies~\cite{PolshynCorbino2018,ZengCorbino2019,Finck2011,Nandi2012,NandiCorbino2013,ZhangExcitons2025,NguyenExcitons2025,ZhangCorbino2022,ParkCorbino2026}. Senthil and Fisher proposed a $4\pi$ response across a fractionalized insulator with $\Z_2$ topological order~\cite{SenthilFisherGauge2000,SenthilFisher2001Detecting}, and subsequent works predicted a $6\pi$ response in annular $(1/3,-1/3)$ Laughlin bilayers~\cite{Sagi2015,Barkeshli2016,Repellin2018}. While these works demonstrated fractional responses in specific models, a general condition for when bulk fractionalization produces a robust fractional Josephson effect has not previously been made explicit.

Here we establish a general necessary and sufficient criterion for what we call the \emph{intrinsic fractional Josephson effect}, together with the conditions for its topological protection. A naive extrapolation based on the previously established examples might suggest that any gapped barrier with fractionally charged anyons should support such a response. Surprisingly, we find that bulk fractional charge alone is insufficient: the transferred anyon must also condense at both contacts. This criterion draws a sharp distinction across familiar topological orders. Despite hosting charge-$e/3$ quasiparticles, the $\nu = 1/3$ and $\nu = 2/3$ states have no condensable fractional boson and therefore support no protected fractional Josephson effect between superconductors. This is consistent with the absence of a fractional response in recent superconducting twisted-$\mathrm{MoTe}_2$ nanojunctions~\cite{Jia2025}. By contrast, the chiral $\nu = 4/9$ Jain state hosts charge-$2e/3$ bosonic anyons that can condense at superconducting contacts, enabling a protected $6\pi$-periodic response.

Unlike Majorana junctions, this intrinsic response is topologically protected and requires no protecting symmetry. Electrons and other local excitations cannot switch the topological branches, eliminating external quasiparticle poisoning at finite temperature or out of equilibrium. Switching branches instead requires winding a fractional anyon that braids nontrivially with the transferred boson around the ring, which at zero temperature opens avoided crossings $\Delta_J$ between branches, shown in Fig.~\ref{fig:tcSpectrum}(b). Because nontrivial braiding with the condensate confines every such anyon at both contacts, a branch-switching loop cannot propagate along the boundaries and must tunnel through the gapped bulk around the full circumference, suppressing $\Delta_J$ exponentially in $L_y$. Suppressing both real and virtual branch switching allows low-bias measurements well below the Landau--Zener threshold of trivial SNS junctions.

To illustrate why boundary condensation is essential, we contrast quantum Hall Laughlin monolayers, where fractional anyons cannot condense at superconducting contacts, with a Laughlin bilayer that supports condensation of a fractional boson. We focus first on the simplest counterexample: a bosonic $\nu=1/2$ Laughlin state of Cooper pairs, whose fractionally charged excitations are semions. An exact solution shows that because semions cannot condense at the contacts, superconducting proximity leaves the chiral edges gapless and transferring a semion across the ring costs finite-size edge energy of order $\hbar v/L_y$. Consequently, the Josephson branches generically exhibit algebraic avoided crossings of order $\hbar v/L_y$ at weak tunneling, or $O(1)$ splittings at strong asymmetric tunneling, rather than the exponentially small splittings characteristic of boundary condensation. Fine-tuning can bring the two sectors into an accidental $4\pi$-periodic crossing, but any detuning reopens an $O(\hbar v/L_y)$ gap. We numerically calculate the response of the bosonic $\nu = 1/2$ monolayer and contrast it with the bilayer case, where exponentially protected Josephson branches obtain. The experimentally prominent fermionic $\nu=2/3$ state similarly lacks a condensable fractionally charged boson, leading to generic branch splittings of order $\hbar v/L_y$ or larger.

More broadly, branches of period greater than $2\pi$ are not immediately indicative of bulk fractionalization: even without topological order, a single electron carries half the Cooper-pair charge, $e = Q/2$, enabling $4\pi$ branches. Without protecting symmetries, candidate junctions are separated by how their generic avoided crossing $\Delta_J$ scales with width $L_y$: resonant quantum dots~\cite{Billangeon2007,VakhtelVanHeck2023}, short single-channel SNS junctions~\cite{AverinBardas1995}, and strongly coupled asymmetric FQH edges have $\Delta_J = O(1)$, while wide multi-channel SNS junctions~\cite{IvanovRotenBlatter2002,SauBergHalperin2012}, integer quantum Hall edges~\cite{HoppeZulickeSchon2000,VanOstaay2011}, and weakly coupled gapless FQH edges give $\Delta_J \sim O(1/L_y)$, closing only under fine-tuning. Quantum spin Hall and Majorana junctions overcome this need for fine-tuning by protecting single-electron $4\pi$ branches through fermion-parity conservation. 
However, this protection relies on localized zero modes, absent in a smooth Corbino geometry, and can break down when unpaired electrons enter from the leads and give rise to fermion parity poisoning. Only boundary boson condensation across a topologically ordered barrier yields an intrinsic fractional Josephson effect, permitting $6\pi$ and higher periods with symmetry-free protection $\Delta_J \propto e^{-L_y/\xi_y}$.

Realizing this exponentially protected regime is accessible, we believe, with current experimental capabilities. While earlier FQH Josephson proposals relied on superconducting contacts~\cite{Sagi2015,Barkeshli2016}, introducing superconductivity into strong quantizing magnetic fields poses significant experimental challenges~\cite{Amet2016,Seredinski2019,Gul2022,Vignaud2023}. Here we propose alternatives that avoid this difficulty, using $\nu_{\mathrm{tot}} = 1$ interlayer exciton condensates~\cite{Eisenstein2014}, naturally realized in high magnetic fields, to contact a $\nu = 1/3 + 2/3$ quantum Hall state~\cite{ZhangXY2023,WangExcitonJosephson2025,Companion0} formed in the same bilayer. We identify this junction as a particularly promising platform for observing a protected $6\pi$ fractional Josephson effect because both the $\nu_{\mathrm{tot}} = 1$ exciton condensate~\cite{LiDoubleBLG2017,Liu2017,Liu2022,Hao2026} and the $\nu = 1/3 + 2/3$ state~\cite{LiPairing2019,LiuInterlayer2019,ZhangExcitons2025,NguyenExcitons2025} have already been demonstrated in double-layer graphene. Alternatively, working at zero magnetic field allows conventional superconductors to contact the candidate $\nu = -4/3$ fractional quantum spin Hall~\cite{KwanRegnault2024,WangFTI2026} and chiral $\nu = -5/9$ Jain~\cite{Jain1989,Redekop2024MagneticFCI} states in twisted $\mathrm{MoTe}_2$~\cite{Cai2023,Zeng2023,Park2023,Xu2025MoTeSuperconductivity,WangZaletel2025}, or the chiral $\nu = 4/9$ Jain state in rhombohedral graphene~\cite{Lu2024MultilayerFQAH,Han2025ChiralSC}. Across these platforms, an open Hall-bar geometry with gapless outer edges can increase the critical current from exponentially small to $E_J\propto 1/L_x$ scaling while preserving exponentially suppressed branch mixing and without requiring corner zero modes.

The remainder of this paper is organized as follows. In Sec.~\ref{sec:examples}, we solve bilayer and monolayer FQH models analytically and test them with cylinder exact diagonalization. In Sec.~\ref{sec:intrinsic}, we establish the general criterion for an intrinsic fractional Josephson effect and derive the dynamical voltage window. In Sec.~\ref{sec:platforms}, we analyze three $6\pi$ platforms, Hall-bar geometries, quasiparticle poisoning and charging effects, and AC Josephson radiation and microwave Shapiro step measurements.

\section{Solvable Quantum Hall Examples}
\label{sec:examples}

The fractional Josephson effect involves distinct branches that are typically split by avoided crossings $\Delta_J$ at finite size. An adiabatic phase sweep follows a $2\pi$-periodic ground state, and observing a higher periodicity requires a finite sweep rate that traverses these crossings diabatically. If $\Delta_J$ remains $O(1)$ or vanishes only as $1/L_y$, such a response is no more robust than what is possible in a trivial SNS junction. Before proving our general criterion in Sec.~\ref{sec:intrinsic}, we illustrate this contrast across three quantum Hall models: a $(1/3,-1/3)$ Laughlin bilayer with boundary anyon condensation, an idealized bosonic $\nu = 1/2$ monolayer, and the experimentally prominent fermionic $\nu = 2/3$ monolayer, followed by cylinder exact diagonalization of microscopic models.

\subsection{Laughlin bilayer with boundary condensation}
\label{sec:bilayer}

Consider the $(1/3,-1/3)$ Laughlin bilayer with bulk Chern--Simons matrix $K = \operatorname{diag}(3,-3)$, formed by two opposite-chirality $1/3$ fluids~\cite{Sagi2015,Barkeshli2016}. Depending on the contacts, either of two composite bosons can condense. In quantum Hall bilayers, repulsive interactions naturally favor interlayer exciton condensates, as at $\nu = 1/3 + 2/3$ where holes in the filled $\nu_\downarrow = 1$ Landau level form the $-1/3$ fluid. Such excitonic contacts exchange neutral electron-hole pairs $(e,-e)$ of relative layer charge $Q_\uparrow - Q_\downarrow = 2e$ and tunnel $(e/3,-e/3)$ fractional excitons~\cite{Eisenstein2014,ZhangXY2023,WangExcitonJosephson2025,Companion0}. Alternatively, superconducting contacts exchange interlayer Cooper pairs $(e,e)$ of charge $2e$ and tunnel $(e/3,e/3)$ bosons, as studied in zero-field time-reversal-conjugate bands and uniform-field bilayers~\cite{Cheng2012,Sagi2015,Barkeshli2016,Repellin2018}. Because the $\nu_\downarrow = 1$ integer mode decouples from the fractional response as shown in Sec.~\ref{sec:partiallyGapped}, we omit it here and follow previous bilayer studies by writing the common two-mode edge theory in charge-$2e$ superconducting language.

Along each contact $j = L, R$, counterpropagating Laughlin edge fields $\Phi_{\uparrow,j}$ and $\Phi_{\downarrow,j}$ combine into $\Phi_j = \Phi_{\uparrow,j} + \Phi_{\downarrow,j}$. Binding one elementary quasiparticle from each layer forms a composite anyon $\mu = (e/3, e/3)$ of charge $2e/3$, created along contact $j$ by $\mu_j^\dagger = e^{\ii\Phi_j}$. Three $\mu$ anyons fuse into an interlayer Cooper pair created by $(\mu_j^\dagger)^3 = e^{3\ii\Phi_j}$. Because the two layers have opposite chiralities, their exchange phases cancel, so $\mu$ is a boson and $[\Phi_j(y), \Phi_j(y')] = 0$ along the edge.

Proximity exchange of Cooper pairs between contact $j$ at phase $\phi_j$ and the edge yields the boundary Hamiltonian~\cite{Cheng2012,Sagi2015,Barkeshli2016}
\begin{align}
H_{\mathrm{edge}}^{(j)} &= H_{\mathrm{LL}}^{(j)} - \Delta_{\mathrm{prox}}\int_0^{L_y} dy\,\bigl[e^{-\ii\phi_j}\bigl(\mu_j^\dagger(y)\bigr)^3 + \hc\bigr] \nonumber\\
&= H_{\mathrm{LL}}^{(j)} - 2\Delta_{\mathrm{prox}} \int_0^{L_y} dy\,\cos\bigl[3\Phi_j(y) - \phi_j\bigr],
\label{eq:bilayercos}
\end{align}
where $\Delta_{\mathrm{prox}}$ is the proximity amplitude per unit length and $H_{\mathrm{LL}}^{(j)}$ contains the Luttinger kinetic and density terms reviewed in Appendix~\ref{app:bilayer}. Because $[\Phi_j(y), \Phi_j(y')] = 0$, a sufficiently strong cosine term pins $\Phi_j(y)$ uniformly along the contact, opening an $L_y$-independent single-contact edge gap $\Delta_{\mathrm{edge}} > 0$ for phase fluctuations around three fractional minima~\cite{Haldane1995,Cheng2012,Levin2013},
\begin{equation}
\Phi_j = \frac{\phi_j + 2\pi a_j}{3} \qquad (a_j = 0, 1, 2).
\label{eq:pinnedMinima}
\end{equation}
 Microscopically, a disk with a single closed perimeter and no bulk excitations has a unique ground state, since single $\mu$ anyons cannot be created alone and triples are absorbed as Cooper pairs, making $a_j \to a_j + 1$ pure gauge. Early fractional topological insulator studies therefore added ferromagnetic domain walls to trap corner parafermion zero modes~\cite{Cheng2012,Lindner2012,Clarke2013,Vaezi2013}.

An annulus, however, supports topological degeneracy without such domain walls. Consider a Corbino annulus of width $L_x$ between two smooth proximity-gapped contacts at $\phi_L = \phi_R = 0$~\cite{Sagi2015,Barkeshli2016}. Transferring a $\mu$ anyon from $L$ to $R$ leaves both boundaries in a ground state up to exponentially small bulk tunneling, and because three $\mu$ anyons are absorbed as a Cooper pair, the transferred count $n = 0, 1, 2$ spans a threefold ground-state space $\ket{n}$. Simultaneous shifts $(a_L, a_R) \to (a_L + 1, a_R + 1)$ remain pure gauge as on the disk, so only $a \equiv a_R - a_L \bmod 3$ with $\Phi_R - \Phi_L = 2\pi a / 3$ labels distinct pinned states $\ket{a}$. Let $\hat{N}_j$ count $\mu$ bosons on contact $j$. Since $\mu_j^\dagger = e^{\ii\Phi_j}$ gives $[\Phi_j(y), \hat{N}_j] = \ii$, the operator $e^{-2\pi\ii\hat{N}_R/3}$ measures $n \bmod 3$ while shifting $\Phi_R \to \Phi_R + 2\pi/3$,
{\small
\begin{equation}
e^{-2\pi\ii\hat{N}_R/3}\ket{n} = e^{-2\pi\ii n/3}\ket{n},\;\; e^{-2\pi\ii\hat{N}_R/3}\ket{a} = \ket{a + 1},
\label{eq:Z3shiftAction}
\end{equation}}
 so the resulting three physical ground states $\ket{a}$ are related to $\ket{n}$ by the discrete Fourier transform~\cite{Sagi2015,Barkeshli2016}
\begin{equation}
\ket{a} = \frac{1}{\sqrt{3}} \sum_{n=0}^{2} e^{-2\pi\ii a n/3}\ket{n}.
\label{eq:LLfourier}
\end{equation}
At finite contact phases $\phi_L$ and $\phi_R$ with $\phi \equiv \phi_R - \phi_L$, bare radial tunneling $H_t = -t_\mu\int_0^{L_y} dy\,[\mu_R^\dagger(y)\mu_L(y) + \hc]$ with $\mu_R^\dagger\mu_L = e^{\ii(\Phi_R - \Phi_L)}$ couples to Eqn.~\eqref{eq:bilayercos}. Applying the unitary gauge transformation $U = e^{-\ii(\phi_L\hat{N}_L + \phi_R\hat{N}_R)/3}$ via $H \to U^\dagger H U$ shifts $\Phi_j \to \Phi_j + \phi_j / 3$, removing $\phi_j$ from $H_{\mathrm{edge}}^{(j)}$ so the unperturbed ground states remain the $\phi$-independent basis of Eqn.~\eqref{eq:LLfourier}. In this gauge, radial tunneling of the charge-$2e/3$ anyon $\mu$ with bare bulk amplitude $t_\mu \propto e^{-L_x/\xi_x}$ per unit length carries the fractional Josephson phase $e^{\ii\phi/3}$ through $H_t(\phi) = U^\dagger H_t U$,
\begin{equation}
H_t(\phi) = -2 t_\mu \int_0^{L_y} dy\,\cos\bigl[\Phi_R(y) - \Phi_L(y) + \phi/3\bigr],
\label{eq:bilayerTunnel}
\end{equation}
for real $t_\mu > 0$. Because the three states $\ket{n}$ are degenerate up to exponentially small splittings from bulk loops and separated from excited edge modes by $\Delta_{\mathrm{edge}}$, weak single-anyon tunneling across the bulk acts directly at first order. Quantum fluctuations around the pinned minimum $\Phi_R - \Phi_L = 2\pi a / 3$ give a finite, $L_y$-independent expectation value $\bra{a}e^{\ii[\Phi_R(y) - \Phi_L(y)]}\ket{a} = c_\mu e^{2\pi\ii a / 3}$ with $c_\mu > 0$. Defining the unitary transfer operator $T_\mu\ket{n} = \ket{n + 1 \bmod 3}$, which satisfies $T_\mu\ket{a} = e^{2\pi\ii a/3}\ket{a}$ by Eqn.~\eqref{eq:LLfourier}, projects $e^{\ii[\Phi_R(y) - \Phi_L(y)]}$ onto $c_\mu T_\mu$. This projection gives $H_t(\phi) = -(E_J / 2)(e^{\ii\phi/3} T_\mu + \hc)$ and three $6\pi$-periodic branches with $E_J \propto L_y$,
\begin{equation}
E_a(\phi) = -E_J \cos\!\left(\frac{\phi + 2\pi a}{3}\right), \qquad E_J = 2 t_\mu c_\mu L_y,
\label{eq:bilayerE}
\end{equation}
which permute via $a \to a+1$ under $\phi \to \phi + 2\pi$.

 By Eqn.~\eqref{eq:LLfourier}, shifts $T_\mu^k$ of $n$ are diagonal in $\ket{a}$, whereas mixing distinct branches requires an operator diagonal in $\ket{n}$ with $n$-dependent eigenvalues. Because the condensed states $\ket{n}$ are locally indistinguishable, local perturbations reduce to powers of $T_\mu$ and cannot mix $\ket{a}$. Branch mixing instead requires a nonlocal loop around $L_y$, such as winding a single-layer quasiparticle $\eta = (e/3, 0)$. Its mutual braiding $M_{\eta,\mu} = e^{2\pi\ii/3}$ with $\mu = (e/3, e/3)$ gives $W_\eta\ket{n} = e^{2\pi\ii n/3}\ket{n}$ in Fig.~\ref{fig:tcSpectrum}(a) and the $\Z_3$ clock algebra
\begin{equation}
T_\mu^3 = W_\eta^3 = 1, \qquad W_\eta T_\mu = e^{2\pi\ii/3} T_\mu W_\eta,
\label{eq:bilayerClock}
\end{equation}
 permuting the branches off-diagonally via $W_\eta \ket{a} = \ket{a-1}$~\cite{Sagi2015,Barkeshli2016,Repellin2018}. Because $\mu$ condenses at both contacts, $M_{\eta,\mu} \neq 1$ confines $\eta$ at both boundaries. Even at zero temperature without real quasiparticles, however, virtual bulk fluctuations can create a gapped $\eta\bar{\eta}$ pair from the vacuum, tunnel $\eta$ around the full circumference $L_y$, and annihilate it back into the ground state. Including this virtual loop yields the effective three-branch Hamiltonian
\begin{equation}
H(\phi) = -\frac{E_J}{2}\bigl(e^{\ii\phi/3} T_\mu + \hc\bigr) + \frac{\Delta_J}{2}\bigl(W_\eta + W_\eta^\dagger\bigr),
\label{eq:tcH}
\end{equation}
which couples adjacent branches and opens exponentially small avoided crossings $\Delta_J \sim \Delta_{\mathrm{bulk}} e^{-L_y/\xi_y}$ between the $6\pi$ branches in Fig.~\ref{fig:tcSpectrum}(b).

 Geometrically, in the strong-proximity limit, condensing $\mu$ glues the two layers together along both contacts, whether they are superconductors or exciton condensates. Unfolding the lower layer across the contacts flips its spatial orientation and reverses its chirality from $-1/3$ to $+1/3$, mapping the bilayer annulus onto a single chiral $\nu = 1/3$ Laughlin torus of size $2L_x \times L_y$~\cite{Sagi2015}. On this unfolded torus, $T_\mu$ and $W_\eta$ become the two intersecting noncontractible $e/3$ Wilson loops. More generally, any $(1/p,-1/p)$ Laughlin bilayer obeys the corresponding $\Z_p$ clock algebra with $p$ branches of period $2\pi p$, reducing at $p = 2$ to the $(1/2,-1/2)$ bilayer benchmarked in Sec.~\ref{sec:ED}.

\subsection{Quantum Hall monolayers without boundary condensation}
\label{sec:monolayer}

 When the transferred anyon does not have bosonic self-statistics and cannot condense at the contacts, the relevant boundary modes remain gapless, leading generically to algebraic branch splittings $\Delta_J\sim\hbar v/L_y$ or larger for both weak and strong inter-edge quasiparticle tunneling. Indeed, similar algebraic splittings and fine-tuned $4\pi$ crossings already occur even in a spin-polarized $\nu=1$ integer quantum Hall junction between $p$-wave superconductors~\cite{HoppeZulickeSchon2000,VanOstaay2011,KurilovichRainesGlazman2023}, as shown in Appendix~\ref{app:IQH}. We illustrate these limitations first in a chiral bosonic $\nu=1/2$ Laughlin state and then in a counterpropagating fermionic $\nu=2/3$ state.

\emph{Chiral $\nu = 1/2$ Laughlin monolayer.} As a minimal chiral example, consider a single bosonic $\nu = 1/2$ Laughlin layer of tightly bound charge-$2e$ Cooper pairs. Along contact $j$, its elementary quasiparticle is a semion of electric charge $e$ and topological spin $\theta_s = \ii$, created by $s_j^\dagger(y) = {:}e^{-\ii\Phi_j(y)}{:}$, so two semions fuse into a local Cooper pair created by ${:}e^{-2\ii\Phi_j(y)}{:}$ on the edge. First, we consider each edge independently of the other, coupled to a superconducting lead.

Proximity pairing along contact $j$ at phase $\phi_j$ gives
\begin{equation}
H_{\mathrm{edge}}^{(j)} = H_0^{(j)} - \frac{\Delta_{\mathrm{prox}}}{\pi a_0} \int_0^{L_y} dy\,{:}\cos\bigl[2\Phi_j(y) + \phi_j\bigr]{:},
\label{eq:semioncontact}
\end{equation}
where $H_0^{(j)}$ is the free chiral edge Hamiltonian and $a_0$ is the short-distance cutoff so $\Delta_{\mathrm{prox}}$ has units of energy. Although Eqn.~\eqref{eq:semioncontact} resembles Eqn.~\eqref{eq:bilayercos}, the chiral field $\Phi_j(y)$ does not commute with itself at different points along the edge, so $\Phi_j$ cannot be pinned and $\Delta_{\mathrm{edge}} = 0$.

 Instead, $\Delta_{\mathrm{prox}}$ shifts the finite-size energies of the vacuum and semion sectors, as seen explicitly at the canonical $U(1)_2 \simeq SU(2)_1$ point~\cite{FrenkelKac1980,Ginsparg1989,NaudPryadkoSondhi2000}. Because ${:}e^{-2\ii\Phi_j(y)}{:}$ has scaling dimension $1$, its spatial integral combines with the integer charge operator $N_j = 2 J_{0,j}^z \in \Z$ to form global $SU(2)_1$ generators $J_{0,j}^{x,y,z}$. Proximity pairing in Eqn.~\eqref{eq:semioncontact} acts like a transverse Zeeman field $\cos\phi_j\,J_{0,j}^x + \sin\phi_j\,J_{0,j}^y$ on these global $SU(2)$ generators, so a global $SU(2)$ rotation aligns it along $J_{0,j}^z$ while leaving the $SU(2)$-invariant Virasoro generator $L_{0,j}$ unchanged, as shown in Appendix~\ref{app:monolayer},
\begin{equation}
H_{\mathrm{edge}}^{(j)'} = \frac{2\pi\hbar v}{L_y}\left(L_{0,j} - \frac{1}{24}\right) - 2\Delta_{\mathrm{prox}} J_{0,j}^z.
\label{eq:SU2main}
\end{equation}
In this rotated basis, $\Delta_{\mathrm{prox}}$ acts solely as an effective chemical potential for $N_j = 2 J_{0,j}^z \in \Z$ without modifying the chiral oscillators. For a chiral $U(1)_2$ boson, a state with rotated charge $N_j$ and oscillator excitation level $\ell_j = 0, 1, \dots$ has Virasoro weight $L_{0,j}=N_j^2/4+\ell_j$, while $n_j \equiv N_j \bmod 2 \in \{0, 1\}$ remains invariant under the $SU(2)$ rotation and labels the vacuum and semion sectors. Completing the square in $N_j$ gives the exact single-contact spectrum,
\begin{equation}
E_{N_j,\ell_j}^{(j)} = \frac{\pi\hbar v}{2L_y}\left(N_j - \frac{\Delta_{\mathrm{prox}} L_y}{\pi\hbar v}\right)^2 + \frac{2\pi\hbar v}{L_y}\ell_j + \mathrm{const.}
\label{eq:SU2spectrum}
\end{equation}
\begin{figure}[!tbp]
\centering
\includegraphics[width=\columnwidth]{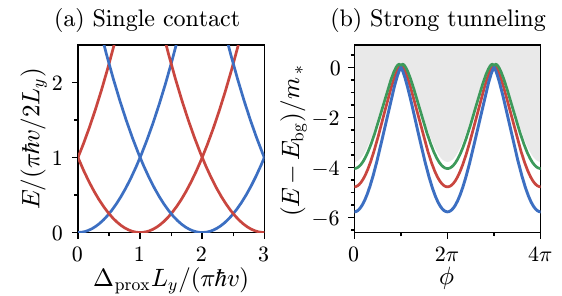}
\caption{Bosonic $\nu = 1/2$ Laughlin monolayer spectrum. (a) Single-contact chiral spectrum from Eqn.~\eqref{eq:SU2spectrum}, showing vacuum (even $N_j$, blue) and semion (odd $N_j$, red) parabolas versus contact coupling strength $\Delta_{\mathrm{prox}}$. (b) Strong-tunneling sine-Gordon spectrum at $L_y / L_* = L_y m_* / (\hbar v) = 40$, showing the ground state (blue), degenerate soliton, antisoliton, and first breather (red), second breather (green), and two-particle continuum (grey) in units of the $\phi = 0$ soliton gap $m_*$.}
\label{fig:laughlinMain}
\end{figure}

Increasing $\Delta_{\mathrm{prox}}$ shifts these even- and odd-$N_j$ parabolas through successive crossings at half-odd-integer values of $\Delta_{\mathrm{prox}} L_y / (\pi\hbar v)$ in Fig.~\ref{fig:laughlinMain}(a). Without bulk excitations, semions can only enter the two contacts in pairs across the annulus, enforcing $n_L + n_R \equiv 0 \pmod 2$ and leaving two transferred-semion sectors $n \equiv n_R = n_L \in \{0, 1\}$ while $\phi$ drops out of the spectrum at $t_s = 0$.

We now consider the effect of {\em weak inter-edge tunneling} and examine how finite-size sector splittings affect the Josephson branches. We turn on radial semion tunneling $H_t = -t_s \int_0^{L_y} dy\,[s_L^\dagger(y) s_R(y) + \hc]$ between the two contacts. Because $s_L^\dagger s_R$ has scaling dimension $h = 1/2 < 2$, inter-edge tunneling is relevant and grows with $L_y$~\cite{Cardy1984}, driving the junction out of the weak-tunneling Josephson regime into strong coupling above a characteristic length $L_* \propto |t_s|^{-2/3}$. At small enough circumference $L_y \ll L_*$, tunneling can be treated as a perturbation. Near the first crossing in Fig.~\ref{fig:laughlinMain}(a), projecting onto the lowest $n = 0$ and $n = 1$ states $(N_L, N_R) = (0,0)$ and $(1,1)$ with the unperturbed $t_s = 0$ energies $\epsilon_0$ and $\epsilon_1$ gives, for symmetric contacts relative to $(\epsilon_0 + \epsilon_1)/2$, the two-level spectrum
\begin{align}
E_\pm(\phi) &= \pm\sqrt{E_J^2 \cos^2(\phi/2) + (\Delta_J/2)^2}, \label{eq:avoided}\\
E_J &\sim |t_s|\sqrt{a_0 L_y}, \qquad \Delta_J = |\epsilon_1 - \epsilon_0| \sim \frac{\hbar v}{L_y}.
\label{eq:semionscales}
\end{align}
Unlike the boundary-condensed bilayer, transferring a semion changes the charge of the gapless chiral edges and pays an $O(\hbar v / L_y)$ energy cost directly, splitting the branches without any nonlocal bulk process characterized by a Wilson loop. Closing $\Delta_J = 0$ into a $4\pi$ crossing generally requires fine-tuning two parameters, matching both the sector energies and the counter-winding $e^{\pm\ii\phi/2}$ tunneling amplitudes, just as in a trivial resonant junction~\cite{VakhtelVanHeck2023}. Spatial inversion symmetry exchanging the two contacts equalizes these amplitudes automatically, leaving a single energy-tuning condition for symmetric contacts.

At {\em large circumference} $L_y \gg L_*$, one might hope that relevant semion tunneling would produce a protected $4\pi$ response on its own by opening a nonperturbative inter-edge gap of order $\hbar v / L_*$ larger than the finite-size spacing $\hbar v / L_y$. To test this possibility, we combine the rotated chiral fields on the inner and outer edges into canonical conjugate non-chiral fields $\bar{\Phi}$ and $\Theta$. Because $\bigl(s_j^\dagger, (-1)^{N_j} s_j\bigr)$ transforms as a spin-$1/2$ doublet under the contact $SU(2)$ rotation while the chemical-potential shift $-2\Delta_{\mathrm{prox}}(J_{0,L}^z + J_{0,R}^z)$ introduces a spatial wavevector $k = 2\Delta_{\mathrm{prox}} / (\hbar v)$ along the counterpropagating edges, expressing $H_t$ in the rotated basis splits radial semion tunneling into two terms,
\begin{align}
H_t' = -2\lambda_0\int_0^{L_y}\! dy\,\Bigl[&\cos\frac{\phi}{2}\,{:}\cos(\sqrt{2\pi}\Theta){:} \nonumber\\
&+ \sin\frac{\phi}{2}\,{:}\cos(\sqrt{2\pi}\bar{\Phi} + ky){:}\Bigr],
\label{eq:HtRotatedMain}
\end{align}
with $\lambda_0 \propto |t_s|\sqrt{a_0}$. Physically, the $\Theta$ cosine term shifts $N_L + N_R$ by $\pm 2$, pairing opposite-chirality excitations at zero net momentum with amplitude $\cos(\phi/2)$, the same term that drives the weak-tunneling crossing at $\phi = \pi$, whereas the $\bar{\Phi}$ cosine term shifts $N_L - N_R$ by $\pm 2$ at momentum mismatch $k$ with amplitude $\sin(\phi/2)$.

At $\phi = 0$, the zero-momentum $\Theta$ term opens a maximum soliton gap $m_* \equiv m(0) = \hbar v / L_* \propto |t_s|^{2/3}$, fixed by Zamolodchikov's exact mass-coupling relation~\cite{Zamolodchikov1995}. In the window $\hbar v / L_y \ll m_* \ll \Delta_{\mathrm{prox}}$, rapid spatial oscillation at $k L_* \gg 1$ averages out the momentum-mismatched $\bar{\Phi}$ term~\cite{PokrovskyTalapov1979} and leaves the integrable $\beta^2 = 2\pi$ quantum sine-Gordon model in $\Theta$~\cite{Zamolodchikov1995,LukyanovZamolodchikov1997,PapaTsvelik2001}. Because ${:}\cos(\sqrt{2\pi}\Theta){:}$ has scaling dimension $1/2$, dimensional scaling sets the phase-dependent soliton gap $m(\phi) = m_*|\cos(\phi/2)|^{2/3}$, the Bethe-ansatz ground-state energy $E_{\mathrm{gs}}(\phi)$, and every zero-momentum excitation plotted for $L_y / L_* = 40$ in Fig.~\ref{fig:laughlinMain}(b)~\cite{ZamolodchikovZamolodchikov1979,Zamolodchikov1995,LukyanovZamolodchikov1997},
\begin{align}
E_{\mathrm{gs}}(\phi) &= E_{\mathrm{bg}} - \frac{L_y m_*^2}{4\sqrt{3}\,\hbar v}\left|\cos\frac{\phi}{2}\right|^{4/3}, \nonumber\\
E_{\mathrm{exc}}(\phi) &= E_{\mathrm{gs}}(\phi) + c\,m_*\left|\cos\frac{\phi}{2}\right|^{2/3},
\label{eq:SGExcitMain}
\end{align}
where $E_{\mathrm{bg}}$ is a $\phi$-independent constant, $c = 1, \sqrt{3}$ label discrete sine-Gordon bound states, and $c \ge 2$ spans the two-particle continuum. At $\phi = \pi$ and $3\pi$ where $\cos(\phi/2) = 0$ in Eqn.~\eqref{eq:HtRotatedMain}, because the contacts themselves have $\Delta_{\mathrm{edge}} = 0$, $m(\phi)$ vanishes and both the discrete bound states and the $c \ge 2$ continuum collapse onto $E_{\mathrm{gs}}(\phi)$ simultaneously in Fig.~\ref{fig:laughlinMain}(b), rather than leaving two isolated branches crossing beneath a fixed contact gap. Within $|\phi - \pi| \lesssim (L_* / L_y)^{3/2}$, $m(\phi)$ drops below $\hbar v / L_y$ and the junction returns to the unpinned chiral $SU(2)_1$ spectrum of Eqn.~\eqref{eq:SU2spectrum}, reopening the generic avoided crossing $\Delta_J = |\epsilon_1 - \epsilon_0| \sim \hbar v / L_y$ unless $\Delta_{\mathrm{prox}}$ is fine-tuned. Moreover, the cancellation $\cos(\phi/2) = 0$ at $\phi = \pi$ relies on equal $e^{+\ii\phi/2}$ and $e^{-\ii\phi/2}$ weights from counter-directed $L \leftrightarrow R$ semion transfers at symmetric contacts. When the two contacts have unequal chemical-potential-to-pairing ratios, their $SU(2)$ rotations assign unequal weights to $e^{\pm\ii\phi/2}$ so the $\Theta$ cosine never cancels at any $\phi$, keeping an $L_y$-independent $O(1)$ gap $\Delta_J = m(\pi) \sim \hbar v / L_*$ open throughout the $2\pi$ cycle. Thus, neither weak nor strong semion tunneling gives rise to exponentially protected fractional Josephson branches.

\emph{Fermionic $\nu = 2/3$ monolayer.} While the bosonic $\nu = 1/2$ state of Cooper pairs is an idealized theoretical model without an experimental realization, the fermionic $\nu = 2/3$ state is the most prominent fractional plateau in hybrid superconductor experiments. Crossed Andreev reflection across narrow superconductors has already demonstrated proximity Cooper-pair conversion on high-field $\nu = 2/3$ quantum Hall edges~\cite{Lee2017,Gul2022}. At zero magnetic field, $\nu = 2/3$ is the flagship fractional Chern insulator plateau in twisted $\mathrm{MoTe}_2$~\cite{Cai2023,Zeng2023,Park2023,XuFQAH2023} and rhombohedral graphene~\cite{Lu2024MultilayerFQAH}, where nearby superconductivity~\cite{Xu2025MoTeSuperconductivity} and on-chip superconducting $\mathrm{Pd}_7\mathrm{MoTe}_2$ Josephson nanojunctions on $3.7^\circ$ twisted $\mathrm{MoTe}_2$~\cite{Jia2025} have been fabricated, with no fractional Josephson effect observed. Although extrinsic factors such as interfacial band bending keeping the barrier metallic may explain its absence in current devices, our analysis shows that even without any extrinsic limitations, an ideal junction gated cleanly into the $\nu = 2/3$ state should {\em not} exhibit a protected fractional Josephson effect, because $\nu = 2/3$ contains no fractionally charged bulk boson.

Although $\nu = 2/3 = 1 - 1/3$ hosts counterpropagating edge modes, superconducting proximity cannot open a full boundary gap and leaves a chiral downstream mode gapless with $\Delta_{\mathrm{edge}} = 0$ at every clean or disordered fixed point~\cite{Levin2013,Mong2014,CanoChengBarkeshliClarkeNayak2015,Gul2022,TamChenLian2025}. Converting fractional quasiparticle transfers into proximity Cooper pairs requires inter-mode electron scattering along the contacts, which is irrelevant on a weakly interacting clean edge and relevant in the Kane--Fisher--Polchinski regime~\cite{KaneFisherPolchinski1994}, though even an irrelevant scattering amplitude suffices to restore $\phi$ sensitivity at finite $L_y$. Because $\Delta_{\mathrm{edge}} = 0$, transferring fractional charge $ne/3 \pmod{2e}$ across the annulus costs $O(\hbar v / L_y)$ finite-size edge energy, leaving an avoided crossing $\Delta_J \sim \hbar v / L_y$ and a $2\pi$-periodic ground state at weak tunneling. Even with fine-tuning, all six charge-$e/3$ sectors cannot align into a $12\pi$ cycle. Forming an unprotected $6\pi$ cycle across three charge-$2e/3$-spaced sectors requires matching both their energies and tunneling amplitudes, taking four tuned parameters in general or two for inversion-symmetric contacts, while aligning four sectors into an $8\pi$ cycle demands still more tuned parameters, as shown in Appendix~\ref{app:nu23}. At large $L_y$ where relevant quasiparticle tunneling becomes nonperturbative, $\Delta_{\mathrm{edge}} = 0$ likewise ensures that any tunneling-induced gap either remains an $L_y$-independent $O(1)$ avoided crossing for asymmetric contacts or collapses back to $O(\hbar v / L_y)$ for symmetric ones, just as in the $\nu = 1/2$ monolayer.

\subsection{Numerical benchmark}
\label{sec:ED}

\begin{figure}[!tbp]
\centering
\includegraphics[width=\columnwidth]{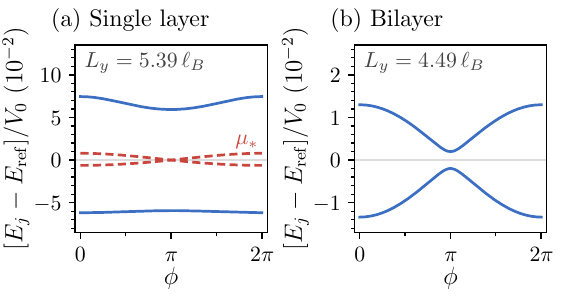}
\caption{Cylinder exact-diagonalization spectrum of the bosonic $\nu = 1/2$ single layer (a) and $(1/2,-1/2)$ bilayer (b). Curves show the two lowest energies relative to $E_{\mathrm{ref}} = [E_0(\pi) + E_1(\pi)]/2$ at the center of the Laughlin plateau (solid blue) and, in (a), at the fine-tuned single-layer chemical potential $\mu_*$ (dashed red).}
\label{fig:EDspectra}
\end{figure}
The analytical results of Sec.~\ref{sec:bilayer} and Sec.~\ref{sec:monolayer} rely on effective edge theories. To test the contrast between contacts with and without fractional anyon condensation directly in a microscopic bulk Hamiltonian, we perform lowest-Landau-level cylinder exact diagonalization. Earlier exact-diagonalization studies demonstrated $6\pi$-periodic branches in a fermionic $(1/3,-1/3)$ bilayer with gapped superconducting edges~\cite{Repellin2018}. Here we compare a bosonic $\nu = 1/2$ single-layer cylinder of $M = 7$ orbitals and circumference $L_y = 5.39\,\ell_B$ ($H_1$) against a $(1/2,-1/2)$ bilayer cylinder of $M = 6$ orbitals per layer and $L_y = 4.49\,\ell_B$ ($H_2$) under identical contact profiles. Bosons of charge $q_b$ occupy Landau-gauge orbitals $m = 0, \dots, M-1$ at guiding centers $X_m$ and interact via the short-range $V_0$ Haldane pseudopotential~\cite{Haldane1983,RezayiHaldane1994} and a weak axial confinement $\kappa|X_m|$,
\begin{align}
H_1 &= H_{V_0} + \sum_m (\kappa|X_m| - \mu_1) n_m, \nonumber\\
H_2 &= H_{V_0}^{\uparrow} + H_{V_0}^{\downarrow} + \sum_{m,\sigma} (\kappa|X_m| - \mu_2) n_{\sigma m},
\label{eq:EDbulk}
\end{align}
where $n_m = b_m^\dagger b_m$ is the orbital occupation, $\mu_1$ and $\mu_2$ are the chemical potentials, and the two layers $\sigma = {\uparrow},{\downarrow}$ experience opposite magnetic fields. Within a truncated grand-canonical Fock space specified in Appendix~\ref{app:EDdetails}, we connect the left and right ends of the cylinder to condensates at phase difference $\phi$ through smooth spatial profiles $F_m(\phi) = f_L(m) + e^{\ii\phi} f_R(m)$,
\begin{align}
V_1(\phi) &= -\Delta_{\mathrm{prox}} \sum_m F_m(\phi) b_m^\dagger + \hc, \nonumber\\
V_2(\phi) &= -\Delta_{\mathrm{prox}} \sum_m F_m(\phi) b_{\uparrow m}^\dagger b_{\downarrow m}^\dagger + \hc
\label{eq:EDsources}
\end{align}
 Here we label orbitals in both layers by their spatial guiding center $X_m$, so $b_{\uparrow m}^\dagger$ and $b_{\downarrow m}^\dagger$ experience opposite magnetic fields and carry opposite $y$-momenta $\pm k_m$. In the single layer, $V_1(\phi)$ injects individual bosons of charge $q_b$ near the two ends. On a chiral lowest-Landau-level edge, injecting charge at guiding center $X_m$ requires finite canonical momentum $k_m = X_m / \ell_B^2$: $b_m^\dagger$ supplies this momentum transfer by breaking $y$-translation symmetry around the cylinder, mimicking interfacial disorder~\cite{HoppeZulickeSchon2000,VanOstaay2011,KurilovichRainesGlazman2023} or an FCI lattice~\cite{ChengZaletelBarkeshliVishwanathBonderson2016} so that pairing is not trivially blocked by kinematics. In the opposite-field $(1/2,-1/2)$ bilayer, by contrast, $V_2(\phi)$ couples the two layers locally at $X_m$ to inject zero-momentum interlayer pairs $b_{\uparrow m}^\dagger b_{\downarrow m}^\dagger$ of total charge $2q_b$ while conserving $N_\uparrow - N_\downarrow$ and $y$-translation symmetry, so $\phi \to \phi + 2\pi$ remains the conventional Josephson period and the transferred $(q_b/2, q_b/2)$ boson carries half the condensed pair charge, matching the $q_b/2$ semion in the single layer.

 Fig.~\ref{fig:EDspectra} confirms that without fine-tuning, the monolayer splitting far exceeds that of the boundary-condensed bilayer at comparable circumference $L_y$, while tuning a single parameter brings the symmetric monolayer to degeneracy as predicted analytically. At $\Delta_{\mathrm{prox}} = 0.4\,V_0$ and the plateau center, the $\nu = 1/2$ monolayer in Fig.~\ref{fig:EDspectra}(a) exhibits a large splitting $\Delta_J = 0.116\,V_0 \gg E_J$ at $\phi = \pi$, shown in solid blue. Tuning $\mu_1$ to $\mu_* = 0.4981\,V_0$ brings the vacuum and semion sectors into the dashed red $4\pi$ crossing, whereas detuning reopens $\Delta_J \propto |\mu_1 - \mu_*|$. In the $(1/2,-1/2)$ bilayer of Fig.~\ref{fig:EDspectra}(b), by contrast, boundary condensation produces two isolated $4\pi$ branches directly at the plateau center without fine-tuning, with $\Delta_J = 0.00395\,V_0 \ll E_J = 0.0130\,V_0$.

\section{Intrinsic Fractional Josephson Effect: General Criterion}
\label{sec:intrinsic}

Both the bilayer and monolayer models of Sec.~\ref{sec:examples} carry fractionally charged bulk anyons, but only the bilayer supports a protected fractional response. We now establish the general criterion for a zero-mode-free Corbino junction in two steps corresponding to the two energy scales of Fig.~\ref{fig:tcSpectrum}(b): Sec.~\ref{sec:criterion} determines when fractional charge transfer produces $2\pi p$-periodic branches with Josephson energy $E_J$, and Sec.~\ref{sec:protection} shows why boundary boson condensation is required to suppress their avoided crossings $\Delta_J$ exponentially with $L_y$.

\subsection{Fractional charge transfer and Josephson branches}
\label{sec:criterion}

We first ask how fractional charge transfer across a Corbino annulus can produce a $2\pi p$-periodic response when the microscopic junction Hamiltonian is strictly $2\pi$-periodic in $\phi$. Consider a gapped topologically ordered annulus of radial width $L_x \gg \xi_x$ and circumference $L_y$ between two contacts that condense local bosons of charge $Q$ at phases $\phi_L = 0$ and $\phi_R = \phi$, shown in Fig.~\ref{fig:tcSpectrum}(a), such as electric charge $Q = 2e$ for Cooper pairs or relative layer charge $Q = Q_\uparrow - Q_\downarrow = 2e$ for interlayer excitons. Although advancing $\phi$ by $2\pi$ is not a bulk large gauge transformation, the decoupled contacts enter the microscopic Hamiltonian $H_{\mathrm{lab}}(\phi)$ solely through local charge-$Q$ exchange $e^{-\ii\phi} B_R^\dagger + \hc$, so $H_{\mathrm{lab}}(\phi + 2\pi) = H_{\mathrm{lab}}(\phi)$ holds identically. Let $H_0$ denote the Hamiltonian at $\phi = 0$ without inter-contact anyon tunneling, let $T_\mu(y)$ tunnel a bulk anyon $\mu$ of fractional charge $Q/p$ radially from $L$ to $R$ at position $y$, and let $\hat{Q}_R$ measure the total charge outside a closed loop running around the middle of the barrier. Performing the gauge transformation $U(\phi) = e^{-\ii\phi\hat{Q}_R/Q}$ via $H(\phi) = U^\dagger(\phi) H_{\mathrm{lab}}(\phi) U(\phi)$ removes $\phi$ from $H_0$ and attaches the fractional Josephson phase $e^{\ii\phi/p}$ to each $\mu$ tunneling event, as derived in Appendix~\ref{app:criterion},
\begin{equation}
H(\phi) = H_0 - \int_0^{L_y} dy\,\bigl[t_\mu e^{\ii\phi/p} T_\mu(y) + \hc\bigr],
\label{eq:projectedTransfer}
\end{equation}
where $t_\mu \propto e^{-L_x/\xi_x}$ is the radial bulk tunneling amplitude per unit length. Because $H_{\mathrm{lab}}(\phi + 2\pi) = H_{\mathrm{lab}}(\phi)$, the transformed Hamiltonian satisfies $H(\phi + 2\pi) = U^\dagger(2\pi) H(\phi) U(2\pi)$, where $U(2\pi) = e^{-2\pi\ii\hat{Q}_R/Q}$ acts nontrivially on fractional transferred charge and shifts $T_\mu(y) \to e^{2\pi\ii/p} T_\mu(y)$. Although the full spectrum must return to itself at $\phi + 2\pi$, tracking an individual $2\pi p$-periodic branch across $\phi \to \phi + 2\pi$ need not return it to itself. Instead, $U(2\pi)$ rotates the branch cyclically into a distinct partner branch, so $2\pi p$-periodic branches necessarily appear in $p$-branch cycles,
\begin{equation}
E_a(\phi) = -E_J\cos\!\left(\frac{\phi + 2\pi a}{p}\right) \quad (a = 0, \dots, p-1),
\label{eq:generalBranches}
\end{equation}
which permute via $a \to a+1$ under $\phi \to \phi + 2\pi$, requiring at least $p$ degenerate ground states in $H_0$. More generally, the ground states partition into a single $p$-branch cycle in the minimal Abelian case, or into multiple cycles of distinct periods and amplitudes in non-Abelian states~\cite{CompanionII}.

Whether single-$\mu$ tunneling acts at low energy and how $E_J$ scales with $L_y$ depend on the boundary fate of $\mu$ at the contacts. By anyon-condensation theory~\cite{BaisSlingerland2009,KitaevKong2012,Levin2013}, $\mu$ can \emph{condense} at both contacts only if it is a bulk boson, $\theta_\mu = +1$, such that $p$ of them can fuse into a condensed local charge-$Q$ boson. Each contact then absorbs single $\mu$ anyons into its ground state while opening an $L_y$-independent single-contact gap $\Delta_{\mathrm{edge}} > 0$ for the boundary excitations coupled to $T_\mu(y)$. Labeling the lowest $H_0$ states within a $p$-branch cycle by the transferred anyon number $n = 0, \dots, p-1$ of charge $n Q / p \pmod Q$, $T_\mu(y)$ has a finite, $L_y$-independent matrix element $\bra{n+1}T_\mu(y)\ket{n} = c_\mu$. Integrating around the circumference gives $E_J = 2|t_\mu c_\mu| L_y \propto L_y e^{-L_x/\xi_x}$. When $\mu$ instead enters \emph{gapless} one-dimensional edges as a primary field of combined scaling dimension $h = h_L + h_R > 0$ with $\Delta_{\mathrm{edge}} = 0$, as in the $\nu = 1/2$ and $\nu = 2/3$ monolayers, its matrix element between adjacent charge sectors decays algebraically with circumference~\cite{Cardy1984},
\begin{equation}
\bra{n+1} T_\mu(y) \ket{n} = c_\mu \left(\frac{2\pi a_0}{L_y}\right)^h,
\label{eq:CFTmatrixElement}
\end{equation}
with an $L_y$-independent dimensionless constant $c_\mu$. At weak tunneling $E_J \ll \hbar v / L_y$, this yields $E_J \propto L_y^{1-h} e^{-L_x/\xi_x}$, reproducing Eqn.~\eqref{eq:semionscales} at $h = 1/2$. Strong inter-edge tunneling, reached either at large $L_y$ for relevant operators with $h < 2$ or through large bare coupling even for $h \ge 2$, opens an $L_y$-independent inter-edge scale $\Delta_t \gg \hbar v / L_y$ and yields extensive scaling $E_J \sim \Delta_t^2 L_y / (\hbar v)$, matching Eqn.~\eqref{eq:SGExcitMain} with $\Delta_t = m_*$. Finally, if $\mu$ is \emph{confined} at either contact, much like a single charge-$e$ electron arriving at a gapped charge-$2e$ BCS lead~\cite{AmbegaokarBaratoff1963} or an FQH edge gapped by insulating backscattering, adding $\mu$ creates a boundary excitation above a finite energy gap. Single-anyon transfer is then blocked at low energy so $E_J = 0$, and virtual tunneling proceeds through the smallest multiple $k \le p$ for which $\mu^k$ contains a condensed boson~\cite{CompanionII}. When every fractional-charge boson is confined, $k = p$ and $p$ anyons must tunnel virtually together as a local charge-$Q$ boson, leaving only a conventional $2\pi$-periodic coupling scaling as $L_y e^{-p L_x/\xi_x}\cos\phi$.

 Here $Q$ denotes the minimal local boson charge condensed in the contacts, which defines the conventional $2\pi$ Josephson period via the contact flux quantum $h/Q$. Condensing a local charge-$Q/p$ boson at the contacts, such as charge-$2e$ pairs at charge-$4e$ leads~\cite{Berg4e2009,RadzihovskyVishwanath2009}, simply reduces the leads themselves to charge-$Q/p$ condensates of conventional period $2\pi$, as shown in Appendix~\ref{app:higherQ}. Meanwhile, gapless single-electron transfer at $e = Q/2$ can form $4\pi$ branches without bulk topological order, so an intrinsic, protected response is decided by how the avoided crossing $\Delta_J$ scales with $L_y$.

\subsection{Boundary condensation and exponential branch protection}
\label{sec:protection}

At finite circumference $L_y$, any Corbino junction without fine-tuning develops avoided crossings $\Delta_J$ between fractional branches, so branch protection is governed by how $\Delta_J$ scales with $L_y$. Symmetry-protected quantum spin Hall and Majorana crossings rely on outer edges or localized zero modes that vanish in a smooth Corbino annulus, while trivial resonant links and multi-channel SNS junctions give $\Delta_J = O(1)$ or $O(1/L_y)$. Below we show how boundary condensation across a topologically ordered annulus suppresses $\Delta_J$ exponentially in $L_y$, whereas uncondensed gapless boundaries leave $\Delta_J \sim O(1/L_y)$ or $O(1)$.

 Consider first a junction where $\mu$ condenses at both contacts. Each branch $\ket{a}$ is an eigenstate of the radial transfer operator $T_\mu$, so mixing $\ket{a}$ into a distinct branch requires an operator that shifts its $T_\mu$ eigenvalue. No local perturbation in the bulk or at the contacts can do so. Instead, switching branches requires winding an anyon $\eta$ that braids nontrivially with $\mu$ around the full circumference $L_y$, as in Fig.~\ref{fig:tcSpectrum}(a), so its closed Wilson loop $W_\eta$ intersects $T_\mu$ and satisfies
\begin{equation}
W_\eta T_\mu = M_{\eta,\mu} T_\mu W_\eta, \qquad M_{\eta,\mu} \neq 1.
\label{eq:generalClock}
\end{equation}
Moving $\eta$ along a contact shifts the condensed $\mu$ phase by $M_{\eta,\mu} \neq 1$, creating a gapped boundary defect and confining $\eta$ at both contacts~\cite{BaisSlingerland2009,KitaevKong2012,Levin2013}. Because $\eta$ cannot propagate gaplessly along either boundary, completing $W_\eta$ requires a virtual $\eta\bar{\eta}$ pair to tunnel around the full circumference $L_y$ through the gapped bulk~\cite{Kitaev2003Toric,BravyiHastingsMichalakis2010}, suppressing branch mixing exponentially as $\Delta_J \sim \Delta_{\mathrm{bulk}} e^{-L_y/\xi_y}$ for any gapped two-dimensional topological order.

In the uncondensed gapless regime, by contrast, no bulk Wilson loop is required to split the branches. Along gapless boundaries with $\Delta_{\mathrm{edge}} = 0$ described by one-dimensional conformal or Luttinger-liquid edge modes generalizing Sec.~\ref{sec:monolayer}, $H_0$ assigns distinct finite-size kinetic energies $\epsilon_n$ to the fractional-charge sectors $\ket{n}$ even before turning on bulk anyon tunneling,
\begin{equation}
\epsilon_n - \epsilon_{n'} = \frac{2\pi\hbar v}{L_y}(h_n - h_{n'}),
\label{eq:cftsize}
\end{equation}
where $h_n$ is the lowest combined boundary scaling dimension in sector $n$ of transferred charge $n Q / p \pmod Q$. In the Josephson branch basis $\ket{a}$, these $O(\hbar v / L_y)$ energy differences act directly as off-diagonal branch mixing and open $\Delta_J \sim \hbar v / L_y$ at weak tunneling. In the strong-tunneling regime $\Delta_t \gg \hbar v / L_y$, generic asymmetric contacts leave an $L_y$-independent $O(1)$ avoided crossing $\Delta_J \sim \Delta_t$, whereas symmetric contacts where the inter-edge gap vanishes at the crossing collapse back to $\Delta_J \sim \hbar v / L_y$. Combining the couplings $E_J$ of Sec.~\ref{sec:criterion} with these avoided crossings $\Delta_J$, the boundary regimes obey
\begin{equation}
{\small
\begin{array}{@{}l@{\hspace{4pt}}l@{\hspace{5pt}}l@{}}
\text{condensed:} & E_J \propto L_y e^{-L_x/\xi_x}, & \Delta_J \sim \Delta_{\mathrm{bulk}} e^{-L_y/\xi_y}, \\[3pt]
\text{gapless, weak:} & E_J \propto L_y^{1-h} e^{-L_x/\xi_x}, & \Delta_J \sim \hbar v / L_y, \\[3pt]
\text{gapless, strong:} & E_J \sim \Delta_t^2 L_y / (\hbar v), & \Delta_J \sim \Delta_t \text{ or } \hbar v / L_y, \\[3pt]
\text{confined:} & E_J = 0 & \text{(no } 2\pi p \text{ branches)}.
\end{array}}
\label{eq:scalingSummary}
\end{equation}

\subsection{Partially gapped boundaries}
\label{sec:partiallyGapped}

In realistic platforms, condensing $\mu$ need not gap the entire boundary. For instance, integer edge modes remain gapless in the $\nu = 1/3 + 2/3$, $\nu = -4/3$, and chiral $\nu = 4/9$ states studied below, while partial condensation on non-Abelian boundaries such as a superconducting Pfaffian contact leaves uncondensed neutral Majorana modes gapless~\cite{BondersonNayak2013Quasi,CanoChengBarkeshliClarkeNayak2015,BarkeshliNayak2015SCGaplessEdge,HustonBurnellJonesPenneys2023}. One might worry that the $O(\hbar v / L_y)$ level spacing of these remaining gapless modes would reintroduce algebraic branch mixing or broaden the AC response. Remarkably, the fractional Josephson response remains exponentially protected.

This robustness follows from mutual statistics. Any edge excitation $\alpha$ that remains gapless at a $\mu$-condensed contact must braid trivially with $\mu$, $M_{\alpha,\mu} = 1$, since nontrivial braiding would confine $\alpha$ at the contact~\cite{BondersonNayak2013Quasi,HustonBurnellJonesPenneys2023}. Tunneling $\mu$ across the bulk therefore does not shift the boundary conditions of the remaining gapless modes around $L_y$, keeping their finite-size spectrum identical across all sectors $\ket{n}$ up to exponentially small splittings from bulk anyon loops. At leading order in bulk tunneling and $a_0 / L_y$, condensed $\mu$ tunneling likewise acts purely on the branch index $a$ without coupling to the gapless edge modes, so the leading-order Hamiltonian separates by branch $a$,
\begin{equation}
H_a(\phi) \simeq E_a(\phi)\id + H_{\mathrm{gapless}}, \qquad \partial_\phi H_{\mathrm{gapless}} = 0.
\label{eq:spectatorTower}
\end{equation}
Every excited edge state $\ket{a,\ell}$ in branch $a$ then carries the exact same fractional supercurrent, and $\partial_\phi H$ has zero matrix element between distinct edge levels,
\begin{equation}
\bra{a,\ell'}\partial_\phi H \ket{a,\ell} \simeq \partial_\phi E_a\,\delta_{\ell'\ell},\;\; I_{a\ell}(\phi) \simeq \frac{Q}{\hbar}\partial_\phi E_a(\phi).
\label{eq:condensedEdgeCurrent}
\end{equation}
 Sweeping $\phi$ therefore does not excite these gapless edge modes at leading order, and their thermal occupation neither shifts nor broadens the $2\pi p$-periodic current. Subleading irrelevant couplings of scaling dimension $h_{\mathrm{irr}} > 2$ can weakly excite these modes within a given branch, but preserve the branch index $a$ and modify the $2\pi p$-periodic current only at $O\bigl((a_0 / L_y)^{h_{\mathrm{irr}} - 1}\bigr)$, as shown in Appendix~\ref{app:sweep}.

\subsection{Dynamical sweep window}
\label{sec:window}

Even when $\Delta_J \propto e^{-L_y/\xi_y}$ is exponentially small, it remains nonzero in any finite device, so a strictly adiabatic DC phase sweep always follows the $2\pi$-periodic ground state in Fig.~\ref{fig:tcSpectrum}(b). Observing a $2\pi p$-periodic branch is therefore inherently dynamical: one applies a finite voltage bias $V$ satisfying $\hbar\dot{\phi} = QV$ to pass diabatically across $\Delta_J$ and remain on a single fractional branch, while sweeping slowly enough not to excite higher states and faster than incoherent branch switching. Across an avoided crossing $\Delta_J$ where the branches have energy slope $|\partial_\phi E_a|$ of order $E_J$, the system stays on the same fractional branch with Landau--Zener probability~\cite{Zener1932,AverinBardas1995,Badiane2011,SanJosePradaAguado2012,Houzet2013}
\begin{equation}
P_{\mathrm{LZ}} = \exp\!\left(-\frac{\pi \Delta_J^2}{2 Q E_J |V|}\right),
\label{eq:LZvoltage}
\end{equation}
up to an $O(1)$ numerical factor. Coherently tracking a single branch without exciting higher states requires operating within the voltage window
\begin{equation}
\frac{\pi \Delta_J^2}{2 Q E_J} \ll |V| \ll V_{\mathrm{ad}}, \qquad \Gamma T_J \ll 1,
\label{eq:voltageWindow}
\end{equation}
where $V_{\mathrm{ad}}$ is the voltage above which sweeping $\phi$ excites higher states, $\Gamma$ is the incoherent branch-switching rate, and $T_J = 2\pi p\hbar / (Q|V|)$ is the fractional Josephson period~\cite{RainisLoss2012}, as derived in Appendix~\ref{app:sweep}.

Eqn.~\eqref{eq:voltageWindow} shows how suppressing both real and virtual branch switching separates an intrinsic fractional response from trivial multi-channel SNS junctions. In Majorana and quantum spin Hall junctions, rapid quasiparticle poisoning $\Gamma$ from unpaired lead electrons~\cite{FuKane2009,Badiane2011,RainisLoss2012,FrombachRecher2020} forces higher voltages or microwave frequencies through $\Gamma T_J \ll 1$. At those higher biases, Landau--Zener transitions across small avoided crossings in trivial SNS junctions produce false fractional radiation and missing Shapiro steps~\cite{AverinBardas1995,Billangeon2007,SauBergHalperin2012,Houzet2013,Dominguez2017,SauSetiawan2017,Kayyalha2019,Dartiailh2021,ZhangFrolov2025}. In trivial junctions of width $L_y$, generic avoided crossings satisfy $\Delta_J \gtrsim O(1/L_y)$, ranging from $O(1)$ in short single-channel links to the $O(1/L_y)$ level spacing of wide multi-channel SNS junctions~\cite{IvanovRotenBlatter2002,SauBergHalperin2012}. Ruling out trivial Landau--Zener signals at low bias therefore requires $\Delta_J$ to vanish faster than $1/L_y$, which FQH monolayers without boundary condensation fail to achieve since $\Delta_J \sim \hbar v / L_y$ or $O(1)$.

In a boundary-condensed Corbino junction, by contrast, suppressed poisoning analyzed in Sec.~\ref{sec:poisoning} and $\Delta_J \propto e^{-L_y/\xi_y}$ push the lower threshold $\pi\Delta_J^2 / (2 Q E_J) \propto L_y^{-1} e^{-2L_y/\xi_y}$ exponentially below any algebraic $1/L_y$ scale while $\Delta_{\mathrm{edge}}$ gaps excited states within each branch. At large $L_y$, this opens an exponentially wide low-voltage window where both trivial SNS junctions and monolayers without boundary condensation stay adiabatic and $2\pi$-periodic, whereas the intrinsic fractional signal survives with $P_{\mathrm{LZ}} \to 1$.

\section{Experimental Considerations}
\label{sec:platforms}

Realizing the condensation criterion of Sec.~\ref{sec:intrinsic} in experiment requires addressing two practical requirements: identifying a topological state that hosts a bosonic anyon of fractional charge $Q/p$, and contacting it with a charge-$Q$ condensate compatible with the magnetic field and spin-valley symmetry of that state. Below we propose three $6\pi$-periodic platforms with $p = 3$ operating in either high magnetic fields or zero-field moir\'e bands.

\subsection{Candidate \texorpdfstring{$6\pi$}{6pi} platforms}
\label{sec:candidatePlatforms}

\emph{Excitonic junctions in $\nu = 1/3 + 2/3$ quantum Hall bilayers.} While earlier FQH Josephson proposals used superconducting contacts~\cite{Sagi2015,Barkeshli2016}, strong quantizing magnetic fields suppress superconductivity and complicate proximity pairing~\cite{Amet2016,Seredinski2019,Vignaud2023}. We instead use $\nu_{\mathrm{tot}} = 1$ interlayer exciton condensates (ECs) that form directly inside the same high-field quantum Hall bilayer~\cite{WenZeeNeutral1992,Moon1995,Eisenstein2014,LiDoubleBLG2017,Liu2017,Liu2022}. Contacting the $\nu = 1/3 + 2/3$ state with $\nu_{\mathrm{tot}} = 1$ ECs condenses the neutral fractional exciton $\mu = (e/3,-e/3)$ of relative layer charge $2e/3 = Q/3$~\cite{Barkeshli2016,ZhangXY2023,Hao2026}, realizing the bilayer model of Sec.~\ref{sec:bilayer} where counterflow voltage and current probe the three $6\pi$ branches of Fig.~\ref{fig:tcSpectrum}(b)~\cite{SuMacDonald2008}. Gate- or spacer-defined $\mathrm{EC}\text{-}(1/3+2/3)\text{-}\mathrm{EC}$ junctions can be patterned in dual-gated graphene bilayers~\cite{ZhangXY2023,WangExcitonJosephson2025,Hao2026,Companion0}.

\emph{Superconducting junctions in $\nu = -4/3$ fractional quantum spin Hall states.} Using conventional superconducting contacts instead of exciton condensates becomes practical at zero magnetic field in moir\'e fractional quantum spin Hall (FQSH) states and fractional Chern insulators (FCIs)~\cite{Cai2023,Zeng2023,Park2023,XuFQAH2023,Lu2024MultilayerFQAH}, where magnetic-vortex losses are absent. A natural spin-singlet pairing platform is the time-reversal-symmetric $\nu = -4/3$ FQSH candidate built from opposite-chirality $\nu = -2/3$ states in spin-locked valleys $K{\uparrow}$ and $K'{\downarrow}$, studied theoretically and in recent experiments on $3.7^\circ$ twisted $\mathrm{MoTe}_2$~\cite{KwanRegnault2024,WangFTI2026,ChouDasSarma2026}. Binding $+e/3$ quasiholes from opposite valleys cancels their opposite exchange phases to form a charge-$2e/3$ boson $\mu = (e/3, e/3)$. Because three $\mu$ quasiparticles form a zero-momentum spin-valley-singlet Cooper pair, they couple directly to an $s$-wave superconductor such as $\mathrm{NbSe}_2$ without spin-flip or intervalley scattering. Given ongoing debate over edge transport at $\nu = -4/3$ where time-reversal-symmetric interactions can localize helical modes~\cite{WangFTI2026,ChouDasSarma2026}, a $6\pi$ Corbino response offers a direct bulk test of fractionalization.

\emph{Superconducting junctions in chiral $\nu = 4/9$ Jain states.} Both platforms above pair opposite-chirality sectors, which might suggest that counterpropagating edge modes are required for boundary condensation. Remarkably, a purely chiral FCI can also satisfy our criterion, showing that an intrinsic fractional Josephson effect depends on the existence of a condensable bulk boson rather than on whether the edge is chiral or counterpropagating. A particularly clear example is the chiral $\nu = 4/9$ Jain state in a single Chern band, whose elementary quasiparticle $\eta$ carries charge $e/9$ and topological spin $\theta_\eta = e^{7\pi\ii/9}$~\cite{Jain1989,WenZee1992}. Three quasiholes $\eta^{-3}$ carry charge $-e/3$ and fermionic spin $\theta_\eta^9 = -1$, so binding $\eta^{-3}$ to a local electron $f$ forms a charge-$2e/3$ boson, as shown in Appendix~\ref{app:49},
\begin{equation}
\mu = \eta^{-3} f, \qquad Q_\mu = \frac{2e}{3}, \qquad \theta_\mu = \theta_\eta^9 \theta_f = +1.
\label{eq:49bosonMain}
\end{equation}
Crucially, three $\mu$ anyons fuse into a local charge-$2e$ Cooper pair while $\eta$ braids nontrivially with $\mu$ via $M_{\eta,\mu} = e^{-2\pi\ii/3}$, so condensing $\mu$ at superconducting contacts confines $\eta$ and produces three topologically protected $6\pi$ branches $E_a(\phi) = -E_J\cos[(\phi + 2\pi a)/3]$. Its particle-hole partner $\nu = -5/9 = -1 + 4/9$, along with $|\nu| = 8/9$, hosts the same charge-$2e/3$ boson~\cite{ChenWen2022Boundaries}. Along the moir\'e Jain hierarchy~\cite{Dong2023CFL,Goldman2023CFL}, optical and SQUID signatures of hole-doped $\nu = -5/9$ have been observed in twisted $\mathrm{MoTe}_2$~\cite{Anderson2024Trion,Redekop2024MagneticFCI} near moir\'e superconductivity~\cite{Xu2025MoTeSuperconductivity,WangZaletel2025}, and quantized zero-field $\nu = 4/9$ transport appears in rhombohedral pentalayer graphene~\cite{Lu2024MultilayerFQAH}, which also hosts chiral superconductivity~\cite{Han2025ChiralSC}.

One might worry that spin and valley polarization of a chiral FCI blocks proximity pairing with an external $s$-wave superconductor. Interfacial spin-orbit coupling, however, converts singlet Cooper pairs into spin triplets~\cite{VanOstaay2011}, while atomic-scale interfacial disorder supplies the $2\boldsymbol{K}$ valley momentum and relaxes inter-mode Fermi-momentum mismatch~\cite{ChenWen2022Boundaries,KurilovichRainesGlazman2023}. Crossed Andreev reflection across narrow spin-orbit superconductors has already demonstrated such disorder-enabled Cooper-pair conversion on chiral quantum Hall edges even in strong magnetic fields~\cite{Lee2017,Gul2022}, while an intrinsic valley-polarized chiral superconductor matches spin and valley momentum automatically.

 On-chip solid-state reaction of Pd with $3.7^\circ$ twisted $\mathrm{MoTe}_2$ already forms atomically sharp superconducting $\mathrm{Pd}_7\mathrm{MoTe}_2$ contacts across $L_x \sim 30$ to $100\,\mathrm{nm}$ with micron-scale $L_y \gg L_x$~\cite{Jia2025}, and concentric Pd seed electrodes could form a closed Corbino ring directly. Whereas Sec.~\ref{sec:monolayer} showed that even ideal gating onto the prominent single-valley $\nu = -2/3$ plateau, or similarly $\nu = -3/5$, yields no protected fractional Josephson effect, gating these same $\mathrm{Pd}_7\mathrm{MoTe}_2$ nanojunctions onto $\nu = -4/3$ or $-5/9$ tests our $6\pi$ prediction directly.

\subsection{Corbino versus Hall-bar geometries}
\label{sec:geometries}

\begin{figure}[!tbp]
\centering
\includegraphics[width=\columnwidth]{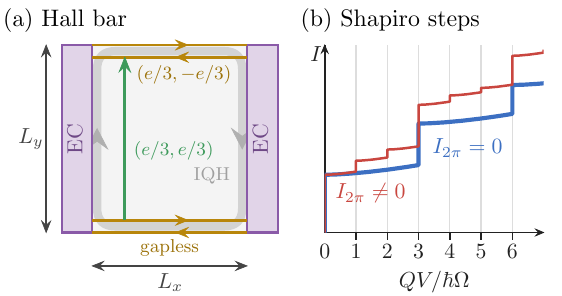}
\caption{Hall-bar geometry and microwave Shapiro response. (a) Open Hall bar of length $L_x$ and width $L_y$ connecting two exciton condensates (ECs) and forming an $\mathrm{EC}\text{-}(1/3+2/3)\text{-}\mathrm{EC}$ junction: the counterpropagating $(e/3, -e/3)$ modes remain gapless along the top and bottom vacuum edges with $E_J \propto 1/L_x$, the parallel chiral integer mode $\mathrm{IQH}$ carries no counterflow, and $(e/3, e/3)$ quasiparticle tunneling across the gapped bulk width $L_y$ sets $\Delta_J \propto e^{-L_y/\xi_y}$. (b) DC $I\text{--}V$ curve under microwave drive $\Omega$ for the two-harmonic Corbino tunnel model of Eqn.~\eqref{eq:mixedBranchMain}: a pure $6\pi$ current ($I_{2\pi} = 0$, blue) produces vertical Shapiro current steps only at $QV / (\hbar\Omega) = 3m$, whereas a nonzero $2\pi$ harmonic ($I_{2\pi} \neq 0$, red) restores smaller conventional steps~\cite{Kwon2004} at integer $QV / (\hbar\Omega) \neq 3m$.}
\label{fig:shapiro}
\end{figure}

The Corbino ring of Fig.~\ref{fig:tcSpectrum}(a) is ideal for isolating pure bulk physics from that attributable to outer boundaries or corner modes. However, its main experimental limitation is that the fractional Josephson energy $E_J \propto L_y e^{-L_x/\xi_x}$ decays exponentially across the gapped barrier width $L_x$, restricting measurable critical currents to very narrow barriers of a few magnetic lengths. The open Hall bar of Fig.~\ref{fig:shapiro}(a) can overcome this limitation without sacrificing topological protection, so that $E_J$ is orders of magnitude larger and far easier to measure experimentally. Whenever the top and bottom edges to the vacuum carry a gapless mode for the condensed boson $\mu$, they connect the two contacts analogously to a ballistic SNS link and increase $E_J$ from exponential $e^{-L_x/\xi_x}$ decay to algebraic $1/L_x$ scaling. Crucially, these edge paths do not allow transitions between the topological Josephson branches. Branch switching processes still need an anyon to cross the gapped bulk of width $L_y$ so $\Delta_J \propto e^{-L_y/\xi_y}$ remains exponentially small.

An $\mathrm{EC}\text{-}(1/3+2/3)\text{-}\mathrm{EC}$ Hall bar provides an explicit realization of this large $1/L_x$ enhancement of the fractional Josephson coupling without introducing corner zero modes, as illustrated in Fig.~\ref{fig:shapiro}(a). Along each vacuum boundary, separate layer charge conservation forbids interlayer exciton backscattering, keeping the $(e/3,-e/3)$ fractional-exciton phase $\Phi = \Phi_\uparrow + \Phi_\downarrow$ gapless. In $\nu = 1/3 + 2/3$, imposing phase difference $\phi$ between the EC contacts pins $\Phi$ to different boundary values at the two ends and creates a spatial gradient $\partial_x\Phi$ across length $L_x$ along both outer edges~\cite{Kulik1970,Ishii1970,FazioHekkingOdintsov1995,MaslovStone1996,FuKane2009,StoneLin2011}. Because the gapped bulk locks both edges to the same branch $a$, as shown in Appendix~\ref{app:hallbarEJ}, the junction energy is piecewise parabolic,
\begin{equation}
E_a(\phi) = E_0 + \frac{\hbar v_\Phi}{12\pi L_x}\min_{m\in\Z}(\phi + 2\pi a + 6\pi m)^2,
\label{eq:HallBarParabola}
\end{equation}
where $v_\Phi$ is the outer-edge fractional-exciton velocity, $E_0$ is a $\phi$-independent background energy, and $m \in \Z$ labels the $2\pi$ phase-winding sector of $\Phi$ along each outer edge. Advancing $\phi$ by $6\pi$ shifts $m \to m - 1$, maintaining $6\pi$ periodicity without corner zero modes. Differentiating Eqn.~\eqref{eq:HallBarParabola} yields a $6\pi$-periodic sawtooth supercurrent whose fundamental harmonic sets the Josephson energy via the edge transit time $L_x / v_\Phi$,
\begin{equation}
E_J = \frac{3\hbar v_\Phi}{\pi L_x}.
\label{eq:HallBarEJ}
\end{equation}

 Not every gapless outer edge produces this $1/L_x$ enhancement: in a layer-polarized $\nu = 1 + 0$ Hall bar between exciton-condensate contacts~\cite{WangExcitonJosephson2025}, the outer edge carries a gapless chiral electron mode in layer $\uparrow$ while layer $\downarrow$ is empty and gapped, so $(e,-e)$ excitons cannot propagate along the edges and $E_J$ still decays exponentially across the bulk.

Unlike exciton condensates, which conserve total electric charge, superconducting leads condense charge-$2e$ pairs and can trap corner Majorana zero modes at outer insulating edges. In a standalone $(1/3,-1/3)$ fractional topological insulator with gapped outer edges, each superconducting corner binds a $\Z_6$ parafermion zero mode that factorizes into a $\Z_3$ parafermion and a $\Z_2$ Majorana mode~\cite{Lindner2012,Cheng2012,Clarke2013,Cao2024}. Whereas the $6\pi$-periodic $\Z_3$ sector is protected by bulk fractionalization, the $\Z_2$ Majorana sector that would double the period to $12\pi$ is fragile, since unpaired electrons reaching a corner poison the $\Z_2$ parity while leaving the $\Z_3$ sector intact. Even without poisoning, uncondensed chiral electron modes along the contacts in $\nu = 4/9$, $-5/9$, or superconducting $\nu = 1/3 + 2/3$ connect the corners across $L_y$ and split this $\Z_2$ doubling algebraically at $O(\hbar v / L_y)$ without mixing the $\Z_3$ branches. At $\nu = -4/3$, each $-2/3 = -1 + 1/3$ valley instead supplies an integer quantum spin Hall sector whose extra corner Majorana hybridizes locally with the first even if backscattering gaps the outer edge, leaving pure $6\pi$-periodic $\Z_3$ parafermions~\cite{Mong2014}.

The $\Z_2$ Majorana sector of a $\Z_6$ parafermion junction~\cite{Lindner2012,Cheng2012,Clarke2013,Vaezi2013,Cao2024} has a direct counterpart in the Fu--Kane quantum spin Hall (QSH) bar~\cite{FuKane2009}. When ferromagnets gap the outer edges, the fermion parity of the two corner Majorana modes on a given edge distinguishes the two $4\pi$ Josephson branches. As shown in Appendix~\ref{app:hallbar}, gauging $\Z_2$ fermion parity yields a toric code in which the electron $f$ and the neutral parity flux $m$ fuse to form a charge-$e$ boson $e = f \times m$~\cite{RanVishwanathLee2008,BarkeshliBondersonChengWang2019}. The superconducting contacts condense $e$ and the ferromagnetic edges condense $m$, so each corner still binds a Majorana mode~\cite{Bombin2010,BarkeshliJianQi2013}. Joining the two $m$-condensed edges to form a smooth Corbino annulus removes all four corner modes, but tunneling of $e$ through the gapped bulk still produces two $4\pi$ branches~\cite{SenthilFisherGauge2000,SenthilFisher2001Detecting}. Their protection is now intrinsic because the $m$ string that switches branches must wind around the annulus, suppressing branch mixing as $\Delta_J \propto e^{-L_y/\xi_y}$.

\subsection{Poisoning and charging effects}
\label{sec:poisoning}

Operating within the low-bias window of Eqn.~\eqref{eq:voltageWindow} in an actual device requires suppressing two potential sources of branch degradation: incoherent quasiparticle poisoning of the branch lifetime $\Gamma^{-1}$, and electrostatic island charging that adds to $\Delta_J$. Consider first quasiparticle poisoning. In Fu--Kane quantum spin Hall and Majorana nanowire junctions, the two $4\pi$ branches differ only by electron fermion parity. Unpaired electrons from the superconducting leads can therefore flip the branch directly even at low temperature, while along an open QSH edge the helical Andreev branches merge with the bulk superconducting continuum at $\phi = 0, 2\pi$ and exchange quasiparticles with the leads every cycle~\cite{FuKane2009,Badiane2011,RainisLoss2012,Houzet2013,FrombachRecher2020}. An intrinsic boundary-condensed FQH or FCI junction eliminates both sources of poisoning by the leads. External leads and gates contain only local electrons or integer excitons, which braid trivially with $\mu$ and cannot change the topological branch index $a$, while $\Delta_{\mathrm{edge}}$ keeps all $p$ branches separated from the boundary continuum at every $\phi$. Inside the barrier, changing branches requires transporting a confined bulk anyon $\eta$ with $M_{\eta,\mu} \neq 1$ around $L_y$ in the Corbino ring of Fig.~\ref{fig:tcSpectrum}(a) or across $L_y$ in the Hall bar of Fig.~\ref{fig:shapiro}(a). At zero temperature, virtual $\eta$ tunneling across $L_y$ sets the coherent avoided crossing $\Delta_J \propto e^{-L_y/\xi_y}$, while any bath-assisted relaxation between branches requires the same nonlocal $\eta$ transfer and is likewise exponentially suppressed in $L_y$. On a disorder-pinned plateau at finite temperature, incoherent branch switching is instead dominated by thermally activated $\eta$ quasiparticles across $\Delta_{\mathrm{bulk}}$. Once excited, these mobile quasiparticles can diffuse across $L_y$ without exponential tunneling suppression, giving $\Gamma(T) \propto e^{-\Delta_{\mathrm{bulk}} / (k_B T)}$ for $k_B T \ll \Delta_{\mathrm{bulk}}$.

 Electrostatics can also mix branches without bulk anyon loops, since any term that distinguishes the transferred-charge states $\ket{n}$ is diagonal in $\ket{n}$ and acts off-diagonally on the Fourier branches $\ket{a}$ to open an avoided crossing $\Delta_J$. In an open Hall bar, or in a superconducting Corbino device with an overhead lead to the inner disk as in Fig.~\ref{fig:tcSpectrum}(a), macroscopic reservoirs pin the contact phases and eliminate island charging.

In an excitonic Corbino device, the floating inner exciton condensate disk gives rise to an additional challenge. Since the neutral interlayer excitons carry relative layer charge rather than net electric charge, they cannot leave through a single overhead wire, making a floating inner EC disk the excitonic analog of a superconducting Cooper-pair box~\cite{Koch2007Transmon}. In a Cooper-pair box, background offset charge shifts the island energy and causes severe charge-noise dephasing. There, this problem can be solved by shunting into the transmon regime of large Josephson-to-charging ratio, which localizes the condensate phase so that only $2\pi$ quantum phase slips sense the offset charge, suppressing the charge dispersion exponentially~\cite{LikharevZorin1985,Koch2007Transmon}. Here, adding a central metallic contact inside the inner EC disk mediates interlayer electron hopping of amplitude $t_{\mathrm{in}}$~\cite{Finck2011,Nandi2012,NandiCorbino2013,Companion0}. After $n$ fractional anyons tunnel across the FQH ring, this central hopping shifts the integer $(e,-e)$ exciton number $\hat{N}$ by $\pm 1$ while conserving $n \bmod p$~\cite{Moon1995}. With single-electron charging energy $E_C = e^2 / (2C)$, inner-disk phase $\phi_{\mathrm{in}}$ conjugate to $\hat{N}$, and displacement-field offset $N_g$, sector $n$ obeys the transmon Hamiltonian~\cite{LikharevZorin1985,MatveevLarkinGlazman2002,Koch2007Transmon}, reviewed in Appendix~\ref{app:higherQ},
\begin{align}
H_{\mathrm{in}}^{(n)} &= 4E_C\left(\hat{N} - \frac{n}{p} - N_g\right)^2 - t_{\mathrm{in}}\cos\phi_{\mathrm{in}}, \nonumber\\
\Delta_J &\lesssim \Delta_{\mathrm{bulk}} e^{-L_y/\xi_y} + E_C \left(\frac{t_{\mathrm{in}}}{E_C}\right)^{3/4} e^{-\sqrt{8 t_{\mathrm{in}} / E_C}},
\label{eq:transmonMain}
\end{align}
mapping $t_{\mathrm{in}}$ onto the transmon Josephson energy and $N_g + n/p$ onto the offset charge. Without strong interlayer hopping, both capacitive charging $E_C$ and any static or random displacement field $N_g$ distinguish the ground-state energies of $\ket{n}$ at $O(E_C)$ and open an avoided crossing $\Delta_J$. For $t_{\mathrm{in}} \gg E_C$, pinning $\phi_{\mathrm{in}}$ suppresses this $\ket{n}$-diagonal energy dispersion uniformly across $N_g$ to the $2\pi$ phase-slip bound in Eqn.~\eqref{eq:transmonMain}, keeping both $\Delta_J$ and displacement-field charge-noise sensitivity exponentially small as the disk capacitance grows with $L_y$.

\subsection{Josephson signatures}
\label{sec:measurements}

\emph{AC Josephson radiation.} Measuring these $6\pi$-periodic branches requires finite-bias probes operating inside the dynamical window of Eqn.~\eqref{eq:voltageWindow}, since slow DC phase sweeps equilibrate across avoided crossings and recover a conventional $2\pi$-periodic current-phase relation~\cite{Houzet2013}. Consider first a gapped Corbino tunnel junction in the weak-tunneling regime $L_x \gg \xi_x$, where higher-charge tunneling harmonics decay exponentially faster in $L_x$ than single-$\mu$ tunneling, leaving the pure sinusoidal branch dispersion of Eqn.~\eqref{eq:generalBranches}. To account for possible parallel Cooper-pair or integer-exciton leakage, we also allow a weak conventional $2\pi$-periodic harmonic $E_{2\pi} \ll E_J$,
\begin{align}
E_a(\phi) &= -E_J\cos\!\left(\frac{\phi + 2\pi a}{p}\right) - E_{2\pi}\cos\phi, \nonumber\\
I_a(\phi) &= I_J\sin\!\left(\frac{\phi + 2\pi a}{p}\right) + I_{2\pi}\sin\phi,
\label{eq:mixedBranchMain}
\end{align}
with $I_J = Q E_J / (p\hbar)$ and $I_{2\pi} = Q E_{2\pi} / \hbar$. Biasing at a DC voltage $V$ within Eqn.~\eqref{eq:voltageWindow} winds the phase at $\dot{\phi} = QV / \hbar$ and drives coherent AC Josephson radiation at the fractional frequency $\omega_J = QV / (p\hbar)$~\cite{Deacon2017}, or $\omega_J = 2eV / (3\hbar)$ across all three $6\pi$ platforms, without broadening from remaining gapless edge modes as shown in Sec.~\ref{sec:partiallyGapped}. This fractional radiation signature carries over directly to an open Hall bar with critical current enhanced to $E_J \propto 1/L_x$: although the piecewise-parabolic outer-edge dispersion of Eqn.~\eqref{eq:HallBarParabola} adds higher harmonics at $k\omega_J$, including $I_{2\pi} = I_J / 3$ at $3\omega_J = QV / \hbar$, its fundamental emission peak remains at $\omega_J = 2eV / (3\hbar)$, distinguishing it from any $2\pi$-periodic junction driven below its Landau--Zener threshold, which has zero spectral weight at the fractional frequency.

\emph{Shapiro steps.} In a gapped Corbino junction, applying a microwave drive of frequency $\Omega$ and AC amplitude $V_{\mathrm{ac}}$ converts the two-harmonic current of Eqn.~\eqref{eq:mixedBranchMain} into a clean period-$p$ pattern of vertical DC Shapiro current steps, shown for $p = 3$ in Fig.~\ref{fig:shapiro}(b). In the pure fractional limit $I_{2\pi} = 0$, phase-locking between $\omega_J = QV / (p\hbar)$ and the $m$th harmonic of $\Omega$ produces vertical current steps only at integer $m$ satisfying $QV / (\hbar\Omega) = m p$~\cite{Shapiro1963,Russer1972,Houzet2013},
\begin{equation}
V_m = \frac{m p \hbar \Omega}{Q}, \qquad \Delta I_m = 2 I_J \left|J_m\!\left(\frac{Q V_{\mathrm{ac}}}{p\hbar\Omega}\right)\right|,
\label{eq:ShapiroVoltages}
\end{equation}
where $J_m$ is the $m$th Bessel function. A $6\pi$ Corbino junction with $p = 3$ therefore exhibits steps only at $QV / (\hbar\Omega) = 0, 3, 6, \dots$ with two out of every three integer steps absent, shown in blue in Fig.~\ref{fig:shapiro}(b). When a weak $I_{2\pi} \neq 0$ harmonic is present, smaller conventional steps reappear at the remaining integers $QV / (\hbar\Omega) = s \neq 3m$ with height $2 I_{2\pi}|J_s(Q V_{\mathrm{ac}} / \hbar\Omega)|$, producing the period-$3$ alternation of tall and short integer steps shown in red in Fig.~\ref{fig:shapiro}(b).

In excitonic junctions, coupling to out-of-plane interlayer dipoles requires near-field microwave gates or direct RF counterflow bias rather than uniform far-field radiation~\cite{SuMacDonald2008,Companion0}, which does not couple to the counterflow current.

One might expect this simple period-$3$ step pattern to carry over unchanged to an open Hall bar, but with enhanced step heights $I_J \propto 1/L_x$. Instead, the ballistic outer edges that boost $E_J$ complicate the Hall-bar Shapiro response in two ways. First, because the outer edges host gapless standing-wave excitations spaced by $\pi\hbar v_\Phi / L_x$, staying on the adiabatic ground-state branches of Eqn.~\eqref{eq:HallBarParabola} restricts the microwave frequency and DC bias to $\hbar\Omega, Q|V| \ll \hbar v_\Phi / L_x$. Second, even within this adiabatic regime, differentiating Eqn.~\eqref{eq:HallBarParabola} yields a nonsinusoidal sawtooth current with slow $1/k$ harmonics $I_{J,k} = (-1)^{k+1} I_J / k$. The $k \ge 2$ harmonics lock extra steps at $QV / (\hbar\Omega) = 3\ell / k$~\cite{Russer1972,FazioHekkingOdintsov1995}, obscuring the $3m$ pattern of Fig.~\ref{fig:shapiro}(b). Because the $k$th harmonic winds $k$ times faster in phase, these extra steps rival the $3m$ plateaus at weak drive, and the $3m$ steps dominate only for $Q V_{\mathrm{ac}} \gtrsim 3\hbar\Omega$, as shown in Appendix~\ref{app:shapiro}. This sawtooth harmonic structure makes gapped Corbino junctions better suited for clean Shapiro-step measurements and open Hall bars better suited for fractional AC radiation, with topological protection in either case confirmed by operating inside the low-bias window of Eqn.~\eqref{eq:voltageWindow}.

Finally, one might worry that finite temperature $T$ requires cooling below the small finite-size spacing $\hbar v / L_y$ of remaining gapless edge modes. By Eqn.~\eqref{eq:spectatorTower}, however, thermal occupation of those decoupled modes does not degrade the fractional supercurrent: resolving either signature requires only $k_B T \ll \Delta_{\mathrm{bulk}}$ to suppress thermal branch switching, $\Gamma(T) T_J \ll 1$, together with $k_B T \lesssim E_J$ against thermal phase fluctuations~\cite{StoneLin2011}.

\section{Discussion}
\label{sec:discussion}

We have established a general criterion for a protected fractional Josephson effect arising from bulk topological order, without requiring localized Majorana or parafermion modes. While fractional charge allows tunneling bulk quasiparticles to acquire a phase $e^{\ii\phi/p}$, robust fractional Josephson branches require condensation of fractionally charged quasiparticles with bosonic self-statistics at both contacts. This gaps the relevant boundary modes and ensures that tunneling between distinct topological branches is exponentially suppressed, $\Delta_J \sim \Delta_{\mathrm{bulk}} e^{-L_y/\xi_y}$. Our criterion explains why fractional charge alone is insufficient as in $\nu=1/3$ or $\nu=2/3$ monolayers, where algebraic $\Delta_J \sim \hbar v / L_y$ or larger $O(1)$ splittings between topological branches are the norm. We identify promising candidates for the protected $6\pi$ fractional Josephson effect, in $\nu=1/3+2/3$ quantum Hall bilayers coupled to exciton condensates, and in zero-field $\nu=-4/3$ fractional quantum spin Hall and chiral $\nu=-5/9$ Jain states in twisted $\mathrm{MoTe}_2$ and chiral $\nu=4/9$ Jain fractional Chern insulators in rhombohedral graphene coupled to superconductivity. Because these junctions require no protecting symmetry and are immune to electron poisoning from the leads, they can operate at low bias free of trivial Landau--Zener transition-induced false signals.

Particularly promising is the $\nu=1/3+2/3$ quantum Hall bilayer with exciton-condensate contacts, which provides a natural route to fractional Josephson physics without requiring superconductivity in a strong magnetic field. Moreover, an open Hall-bar geometry can enhance the Josephson coupling while retaining the exponential protection in $L_y$. Experimental signatures include fractional-frequency AC Josephson radiation and a characteristic pattern of Shapiro steps.

More broadly, we pointed out how the fractional Josephson effect provides a microscope into the world of anyons as well as a probe of boundary condensation~\cite{thorngren2023}. From a symmetry perspective, the Corbino annulus bounded by two anyon-condensed contacts realizes a symmetry topological field theory, or SymTFT, sandwich~\cite{JiWen2020,McGreevy2023,SchaferNameki2023,PaceSchaferNamekiZhang2026}, whose distinct topological branches exhibit weak symmetry breaking~\cite{WangLevin2013Weak}: they are indistinguishable by local operators, and are distinguished instead by the expectation value of nonlocal anyon tunneling across the bulk. Because this nonlocal tunneling operator generates the supercurrent, the fractional Josephson response provides a direct, measurable probe of both SymTFT and weak symmetry breaking. Several directions follow naturally from this framework. Quantitative device modeling of gate- and spacer-defined $\nu = 1/3 + 2/3$ excitonic junctions can identify optimal spacer thicknesses and critical currents~\cite{Companion0}, while extending this perspective to non-Abelian topological order and boundary condensation of non-Abelions connects Josephson measurements to categorical symmetry breaking, quantum dimensions, and braiding~\cite{CompanionII}.

\emph{Note added.} During completion of this manuscript, preprints appeared studying defect-bound zero modes in FQH--superconductor structures~\cite{CaoSohalKouFradkin2026,CaoFradkin2026}, distinct from the zero-mode-free mechanism that is the focus here.

\begin{acknowledgments}
We thank Meng Cheng, Cory R. Dean, Michael P. Zaletel, Clemens Kuhlenkamp, Junyi Cao, Wenjie Ji, and Nigel Cooper for helpful discussions. T.W., D.L., and A.V. were supported by the Simons Collaboration on Ultra-Quantum Matter, which is funded by the Simons Foundation (651440, A.V.). T.W. also acknowledges support from the Harvard Quantum Initiative Fellowship and DOE Office of Basic Sciences Grant No.~DE-FG02-03ER46076, and A.V. acknowledges funding from NSF DMR-2220703. The exact diagonalization benchmarks were performed using Mosaic, developed by T.W. Our computations were run on the FASRC Cannon cluster supported by the FAS Division of Science Research Computing Group at Harvard University. OpenAI's ChatGPT~6 was used to assist with aspects of the analytical derivation for the $\nu=1/2$ Laughlin monolayer, and the authors independently checked the derivation and verified its conclusions. Anthropic's Claude Fable~5.2 assisted with cluster job submissions and numerical workflows, while ChatGPT and Google Gemini~4 Carbon were used for language editing and improving the presentation of the manuscript.
\end{acknowledgments}

\appendix

\section{Boundary pinning and clock algebra in the \texorpdfstring{$(1/p,-1/p)$}{(1/p,-1/p)} Laughlin bilayer}
\label{app:bilayer}

Here we review the Luttinger boundary-pinning calculation~\cite{Cheng2012,Levin2013,Barkeshli2016} and Chern--Simons clock algebra~\cite{Wen1995Edge,Sagi2015,Barkeshli2016} for a general $(1/p,-1/p)$ Laughlin bilayer ($p \ge 2$, specialized to $p = 3$ in Sec.~\ref{sec:bilayer}). The bulk is governed by the Abelian Chern--Simons action $S_{\mathrm{CS}} = \frac{1}{4\pi}\int dt\,dx\,dy\,\epsilon^{\mu\nu\lambda} a_{I\mu} K_{IJ}\partial_\nu a_{J\lambda}$ with $K = \operatorname{diag}(p,-p)$~\cite{Wen1990,WenZee1992,Wen1995Edge}. Along contact $j = L,R$, the counterpropagating chiral Laughlin fields $\Phi_{\uparrow,j}$ and $\Phi_{\downarrow,j}$ obey $[\partial_y\Phi_{\uparrow,j}(y), \Phi_{\uparrow,j}(y')] = \pm\ii(2\pi/p)\delta(y - y')$ and $[\partial_y\Phi_{\downarrow,j}(y), \Phi_{\downarrow,j}(y')] = \mp\ii(2\pi/p)\delta(y - y')$. Defining the condensed-boson phase $\Phi_j = \Phi_{\uparrow,j} + \Phi_{\downarrow,j}$ and its dual field $\Theta_j = \Phi_{\uparrow,j} - \Phi_{\downarrow,j}$ gives
\begin{align}
[\Phi_j(y), \Phi_j(y')] &= [\Theta_j(y), \Theta_j(y')] = 0, \nonumber\\
[\partial_y\Theta_j(y), \Phi_j(y')] &= \pm\ii\frac{4\pi}{p}\delta(y - y'),
\label{eq:bilayerCommApp}
\end{align}
where the upper and lower signs refer to opposite boundary orientations. In electron variables, the vertex operators $e^{\ii\Phi_j}$ and $e^{\ii\Theta_j}$ create the two mutually dual bosonic anyons $(e/p, \pm e/p)$ condensed respectively by superconductors and exciton condensates, while writing layer $\downarrow$ in hole variables as in Sec.~\ref{sec:bilayer} interchanges $\Phi_j$ and $\Theta_j$. Including intralayer velocity $v$ and interlayer forward-scattering interaction yields the Luttinger Hamiltonian
\begin{equation}
H_{\mathrm{LL}}^{(j)} = \frac{p\hbar}{8\pi}\int_0^{L_y} dy\,\bigl[v_\Phi(\partial_y\Phi_j)^2 + v_\Theta(\partial_y\Theta_j)^2\bigr],
\label{eq:bilayerHLLApp}
\end{equation}
with effective velocity $v_{\mathrm{eff}} = \sqrt{v_\Phi v_\Theta}$ and Luttinger parameter $K_{\mathrm{LL}} = \sqrt{v_\Theta / v_\Phi}$. Rescaling to $\tilde{\phi}_j = (\sqrt{p}/2)\Phi_j$ and $\tilde{\theta}_j = (\sqrt{p}/2)\Theta_j$ puts Eqn.~\eqref{eq:bilayerCommApp} in canonical form $[\partial_y\tilde{\theta}_j(y), \tilde{\phi}_j(y')] = \pm\ii\pi\delta(y - y')$ with logarithmic correlator $\langle\tilde{\phi}_j(y)\tilde{\phi}_j(0)\rangle = -(K_{\mathrm{LL}}/2)\ln(|y|/a_0)$. The proximity cosine term $\cos[p\Phi_j(y) - \phi_j] = \cos[2\sqrt{p}\,\tilde{\phi}_j(y) - \phi_j]$ therefore has renormalization-group scaling dimension
\begin{equation}
h_{p\Phi} = p\,K_{\mathrm{LL}} = p\sqrt{\frac{v_\Theta}{v_\Phi}}.
\label{eq:bilayerScalingDim}
\end{equation}
Attractive interaction between the two components of $\mu_j^\dagger = e^{\ii\Phi_j}$ (such as interlayer electron-hole Coulomb attraction in the excitonic bilayer) increases $v_\Phi$ relative to $v_\Theta$ and drives $h_{p\Phi} < 2$, making the proximity coupling perturbatively relevant~\cite{Haldane1995,Cheng2012,Levin2013,Barkeshli2016}. Even when $h_{p\Phi} > 2$ at weak proximity strength, a bare amplitude $\Delta_{\mathrm{prox}}$ exceeding the short-distance kinetic energy scale $\hbar v_{\mathrm{eff}} / a_0^2$ still pins $\Phi_j$ into the gapped phase.

Expanding $\Phi_j(y) = (\phi_j + 2\pi a_j)/p + \delta\Phi_j(y)$ ($a_j = 0, \dots, p-1$) to quadratic order around a pinned minimum of $-2\Delta_{\mathrm{prox}}\int_0^{L_y} dy\,\cos[p\Phi_j(y) - \phi_j]$ gives
\begin{align}
H_{\mathrm{quad}}^{(j)} = \int_0^{L_y} dy\,\Bigl[&\frac{2\pi\hbar v_\Theta}{p}\Pi_{\Phi,j}^2 + \frac{p\hbar v_\Phi}{8\pi}(\partial_y\delta\Phi_j)^2 \nonumber\\
&+ p^2\Delta_{\mathrm{prox}}(\delta\Phi_j)^2\Bigr],
\label{eq:bilayerQuad}
\end{align}
where $\Pi_{\Phi,j} = \mp\frac{p}{4\pi}\partial_y\Theta_j$ satisfies $[\delta\Phi_j(y), \Pi_{\Phi,j}(y')] = \ii\delta(y - y')$, so the boundary $\mu$-boson number $\hat{N}_j = \oint_0^{L_y} dy\,\Pi_{\Phi,j}(y)$ obeys $[\Phi_j(y), \hat{N}_j] = \ii$. Diagonalizing Eqn.~\eqref{eq:bilayerQuad} yields a gapped relativistic mode $\hbar\omega(k) = \sqrt{\Delta_{\mathrm{edge}}^2 + (\hbar v_{\mathrm{eff}} k)^2}$ with local edge gap and correlation length
\begin{equation}
\Delta_{\mathrm{edge}} = \sqrt{8\pi p\,\hbar v_\Theta \Delta_{\mathrm{prox}}}, \qquad \xi_{\mathrm{edge}} = \frac{\hbar v_{\mathrm{eff}}}{\Delta_{\mathrm{edge}}}.
\label{eq:bilayerGapExplicit}
\end{equation}
Gapped Gaussian fluctuations give a finite, $L_y$-independent single-contact Debye--Waller factor $e^{-\langle\delta\Phi_j(0)^2\rangle/2} \sim (a_0 / \xi_{\mathrm{edge}})^{K_{\mathrm{LL}}/p} > 0$. Individual boundary vertex operators $e^{\ii\Phi_j(y)}$ are not gauge invariant on their own, whereas the gauge-invariant open Wilson line connecting the two contacts across the annulus,
\begin{align}
\mu_R^\dagger(y)\mu_L(y) \equiv{}& {:}e^{\ii\Phi_R(y)}{:}\exp\!\left(\ii\int_0^{L_x}\! dx\,\boldsymbol{\ell}_\mu^T \boldsymbol{a}_x(x,y)\right) \nonumber\\
&\times {:}e^{-\ii\Phi_L(y)}{:},
\label{eq:openWilsonBilayer}
\end{align}
with $\boldsymbol{\ell}_\mu = (1,1)^T$, acquires ground-state expectation value $c_\mu e^{2\pi\ii a / p}$ in branch $\ket{a}$ after the gauge transformation shifting $\Phi_j \to \Phi_j + \phi_j / p$, where $c_\mu = e^{-[\langle\delta\Phi_L(0)^2\rangle + \langle\delta\Phi_R(0)^2\rangle]/2} > 0$. Multiplying by the bare radial tunneling amplitude $t_\mu$ and integrating over $y \in [0, L_y]$ yields $E_J = 2 |t_\mu| c_\mu L_y$ in Eqn.~\eqref{eq:bilayerE}.

In the absence of bulk quasiparticles, Gauss's law $\epsilon^{ij}\partial_i a_{Ij} = 0$ implies $\oint dy\,\boldsymbol{a}_y(L_x,y) = \oint dy\,\boldsymbol{a}_y(0,y)$, locking the total $\mu$-anyon numbers on the two boundaries to $n_L + n_R \equiv 0 \pmod p$ and reducing the $p^2$ boundary minima to $p$ global transfer states $\ket{n}$ with $n \equiv n_R \equiv -n_L \pmod p$. Because $e^{-2\pi\ii\hat{N}_R/p}$ measures $n \bmod p$ via $e^{-2\pi\ii\hat{N}_R/p}\ket{n} = e^{-2\pi\ii n/p}\ket{n}$ while shifting $\Phi_R \to \Phi_R + 2\pi/p$ so that $e^{-2\pi\ii\hat{N}_R/p}\ket{a} = \ket{a+1}$, the pinned states $\ket{a}$ with $a \equiv a_R - a_L \bmod p$ are related to $\ket{n}$ by the discrete Fourier transform $\ket{a} = p^{-1/2}\sum_{n=0}^{p-1} e^{-2\pi\ii a n / p}\ket{n}$, reducing to Eqn.~\eqref{eq:LLfourier} at $p = 3$. A single-layer quasiparticle $\boldsymbol{\ell}_\eta = (1,0)^T$ wound around $L_y$ via $W_\eta = \exp[\ii\oint_0^{L_y} dy\,\boldsymbol{\ell}_\eta^T \boldsymbol{a}_y(x_0,y)]$ intersects the radial line in Eqn.~\eqref{eq:openWilsonBilayer} once. From the canonical Chern--Simons commutator $[a_{Ix}(x,y), a_{Jy}(x',y')] = \ii 2\pi (K^{-1})_{IJ}\delta(x - x')\delta(y - y')$, Baker--Campbell--Hausdorff braiding gives~\cite{Wen1990,WenZee1992,Sagi2015}
\begin{equation}
W_\eta T_\mu = \exp\!\bigl(2\pi\ii\boldsymbol{\ell}_\eta^T K^{-1}\boldsymbol{\ell}_\mu\bigr) T_\mu W_\eta = e^{2\pi\ii/p} T_\mu W_\eta,
\label{eq:CSclockApp}
\end{equation}
which yields Eqn.~\eqref{eq:bilayerClock} at $p = 3$.

\section{Spin-polarized \texorpdfstring{$\nu = 1$}{nu = 1} integer quantum Hall junction}
\label{app:IQH}

Here we derive the exact spectrum of the spin-polarized $\nu = 1$ integer quantum Hall Corbino ring between two $p$-wave superconducting contacts at phase difference $\phi = \phi_R - \phi_L$ referenced in Sec.~\ref{sec:monolayer}. Along the outer ($R$, velocity $+v$) and inner ($L$, velocity $-v$) chiral fermion edges $\psi_R(y)$ and $\psi_L(y)$, Pauli exclusion forces local pairing to carry a spatial derivative of scaling dimension $2$~\cite{HoppeZulickeSchon2000,VanOstaay2011}. Including induced $p$-wave pairing velocity $u$ ($|u| < v$), chemical potential $\mu$, and inter-edge electron tunneling $t$ across $L_x$, the real-space edge Hamiltonian is
\begin{align}
H_{\mathrm{IQH}} = \int_0^{L_y} dy\,\Bigl[&\psi_R^\dagger(-\ii\hbar v\partial_y - \mu)\psi_R + \psi_L^\dagger(\ii\hbar v\partial_y - \mu)\psi_L \nonumber\\
&- \Bigl(\frac{\ii\hbar u}{2}\psi_R^\dagger\partial_y\psi_R^\dagger + \frac{\ii\hbar u}{2}e^{-\ii\phi}\psi_L^\dagger\partial_y\psi_L^\dagger \nonumber\\
&\quad + t\,\psi_R^\dagger\psi_L + \hc\Bigr)\Bigr],
\label{eq:IQHrealspace}
\end{align}
where we set $\phi_L = \phi$ and $\phi_R = 0$ (equivalent to $\phi_L = 0, \phi_R = \phi$ under spatial inversion). Passing to momentum space in the Nambu basis $\Psi_k = (\psi_{R,k}, \psi_{R,-k}^\dagger, \psi_{L,k}, \psi_{L,-k}^\dagger)^T$ yields $H_{\mathrm{IQH}} = \frac{1}{2}\sum_k \Psi_k^\dagger \mathcal{H}_{\mathrm{IQH}}(k,\phi)\Psi_k$ with Bogoliubov--de Gennes matrix
\begin{equation}
\mathcal{H}_{\mathrm{IQH}}(k,\phi) =
{\small
\begin{pmatrix}
\hbar v k - \mu & \hbar u k & -t & 0 \\
\hbar u k & \hbar v k + \mu & 0 & t \\
-t & 0 & -\hbar v k - \mu & \hbar u k e^{-\ii\phi} \\
0 & t & \hbar u k e^{\ii\phi} & -\hbar v k + \mu
\end{pmatrix}}.
\label{eq:IQHBdG}
\end{equation}
At $t = 0$ and $\mu = 0$, the upper and lower $2\times 2$ blocks are independent and each edge splits into two copropagating chiral Majorana modes of velocities $v \pm |u|$ ($|u| < v$)~\cite{HoppeZulickeSchon2000,VanOstaay2011,KurilovichRainesGlazman2023}, leaving $\Delta_{\mathrm{edge}} = 0$.

At finite $t$ and $\mu$, evaluating $\det[\mathcal{H}_{\mathrm{IQH}}(k,\phi) - E\id] = 0$ gives a biquadratic equation in $E$,
\begin{align}
\bigl[E^2 &- (\hbar v k)^2 - t^2 - \mu^2 - (\hbar u k)^2\bigr]^2 \nonumber\\
&= 4(\hbar v k)^2\bigl[\mu^2 + (\hbar u k)^2\bigr] \nonumber\\
&\quad + 4 t^2\bigl[\mu^2 + (\hbar u k)^2\sin^2(\phi/2)\bigr],
\label{eq:IQHbiquadratic}
\end{align}
whose positive branches satisfy
\begin{align}
E_\pm^2(k,\phi) ={}& (\hbar v k)^2 + t^2 + \mu^2 + (\hbar u k)^2 \nonumber\\
&\pm 2\Bigl\{(\hbar v k)^2\bigl[\mu^2 + (\hbar u k)^2\bigr] \nonumber\\
&\qquad + t^2\bigl[\mu^2 + (\hbar u k)^2\sin^2(\phi/2)\bigr]\Bigr\}^{1/2}.
\label{eq:IQHdisp}
\end{align}
At $\phi = \pi$, $\sin^2(\phi/2) = 1$ makes the radical a perfect square, simplifying the lower branch to
\begin{equation}
E_-(k,\pi) = \left|\sqrt{(\hbar v k)^2 + t^2} - \sqrt{\mu^2 + (\hbar u k)^2}\right|.
\label{eq:IQHgap}
\end{equation}
Around a smooth Corbino ring enclosing no superconducting vortex, fermions obey antiperiodic boundary conditions $\psi_j(y + L_y) = -\psi_j(y)$~\cite{ReadGreen2000}, quantizing $k_n = (2\pi / L_y)(n + 1/2)$ ($n \in \Z$). Because $k_n \neq 0$, the fixed-parity avoided-crossing gap at $\phi = \pi$ is $\Delta_J = 2\min_n E_-(k_n,\pi)$, which is generically of order $\hbar v / L_y$ and closes to a $4\pi$-periodic crossing only when $\mu$ is fine-tuned to $\mu^2 = (\hbar^2 v^2 - \hbar^2 u^2)k_n^2 + t^2$, reopening linearly in $\delta\mu$ away from resonance.

\section{Asymmetric contacts and sine-Gordon crossover in the \texorpdfstring{$\nu = 1/2$}{nu = 1/2} monolayer}
\label{app:monolayer}

Here we detail the $SU(2)_1$ current-algebra solution of the bosonic $\nu = 1/2$ Laughlin annulus in Sec.~\ref{sec:monolayer} and generalize it to arbitrary proximity amplitudes $\Delta_j$, phases $\phi_j$, chemical potentials $\mu_j$, and velocities $v_j$ ($j = L,R$, with $\varepsilon_j = 2\pi\hbar v_j / L_y$). On contact $j$, the dimension-$1$ local Cooper pair ${:}e^{-2\ii\Phi_j(y)}{:}$ and chiral density $\partial_y\Phi_j(y)$ define $SU(2)_1$ zero modes $J_{0,j}^+ = (J_{0,j}^-)^\dagger = \frac{1}{2\pi a_0}\int_0^{L_y} dy\,{:}e^{-2\ii\Phi_j(y)}{:}$ and $J_{0,j}^z = \pm\frac{1}{2\pi}\int_0^{L_y} dy\,\partial_y\Phi_j(y)$ obeying $[J_{0,j}^+, J_{0,j}^-] = 2 J_{0,j}^z$ and $[J_{0,j}^z, J_{0,j}^\pm] = \pm J_{0,j}^\pm$~\cite{FrenkelKac1980,Ginsparg1989,NaudPryadkoSondhi2000,TamChenLian2025}. Writing $J_{0,j}^\pm = J_{0,j}^x \pm \ii J_{0,j}^y$, the single-contact Hamiltonian at $t_s = 0$ takes the Sugawara form
\begin{align}
H_{\mathrm{edge}}^{(j)} ={}& \varepsilon_j\left(L_{0,j} - \frac{1}{24}\right) - \mu_j J_{0,j}^z \nonumber\\
&- 2\Delta_j\bigl(\cos\phi_j\,J_{0,j}^x + \sin\phi_j\,J_{0,j}^y\bigr).
\label{eq:generalSU2}
\end{align}
Setting $R_j = \sqrt{\Delta_j^2 + \mu_j^2/4}$ and $\alpha_j \in [0,\pi]$ via $\cos\alpha_j = \mu_j / (2R_j)$ and $\sin\alpha_j = \Delta_j / R_j$, the global $SU(2)$ rotation $U_j = e^{-\ii\phi_j J_{0,j}^z} e^{-\ii\alpha_j J_{0,j}^y}$ leaves the $SU(2)$-invariant Virasoro operator $L_{0,j}$ unchanged and aligns the linear combination of chemical potential and proximity terms along $J_{0,j}^z$, mapping Eqn.~\eqref{eq:generalSU2} to
\begin{equation}
H_{\mathrm{edge}}^{(j)'} = \varepsilon_j\left(L_{0,j} - \frac{1}{24}\right) - 2R_j J_{0,j}^z.
\label{eq:rotatedSingleContact}
\end{equation}
In the rotated frame, the $U(1)$ current modes satisfy $[J_{m,j}^z, J_{n,j}^z] = \frac{m}{2}\delta_{m+n,0}$, so defining canonical bosons $J_{m,j}^z = \sqrt{m/2}\,a_{m,j}$ and $J_{-m,j}^z = \sqrt{m/2}\,a_{m,j}^\dagger$ ($m > 0$) with $N_j = 2 J_{0,j}^z \in \Z$ expresses $L_{0,j} = (J_{0,j}^z)^2 + 2\sum_{m=1}^\infty J_{-m,j}^z J_{m,j}^z$ as
\begin{equation}
L_{0,j} = \frac{N_j^2}{4} + \sum_{m=1}^\infty m\,a_{m,j}^\dagger a_{m,j}.
\label{eq:L0oscillator}
\end{equation}
With oscillator level $\ell_j = \sum_{m=1}^\infty m\,a_{m,j}^\dagger a_{m,j} = 0, 1, \dots$, completing the square in $N_j$ yields
\begin{equation}
E_{N_j,\ell_j}^{(j)} = \frac{\varepsilon_j}{4}\left(N_j - \frac{2R_j}{\varepsilon_j}\right)^2 + \varepsilon_j \ell_j - \frac{R_j^2}{\varepsilon_j} - \frac{\varepsilon_j}{24},
\label{eq:generalSU2spec}
\end{equation}
which reduces to Eqn.~\eqref{eq:SU2spectrum} at $\mu_j = 0$ ($R_j = \Delta_{\mathrm{prox}}$, $\alpha_j = \pi/2$). Finite-range density interactions break global $SU(2)$ symmetry perturbatively without opening an edge gap.

To evaluate inter-edge semion tunneling $H_t = -t_s\int_0^{L_y} dy\,[s_L^\dagger(y)s_R(y) + \hc]$ in the rotated frame, we use the spin-$1/2$ doublet transformation of the primary $\Psi_j = \bigl(s_j^\dagger, (-1)^{N_j} s_j\bigr)^T$ ($2 J_{0,j}^z = \pm 1$) under $U_j$,
\begin{equation}
U_j^\dagger \Psi_j U_j =
\begin{pmatrix}
e^{\ii\phi_j/2}\cos\frac{\alpha_j}{2} & e^{\ii\phi_j/2}\sin\frac{\alpha_j}{2} \\
-e^{-\ii\phi_j/2}\sin\frac{\alpha_j}{2} & e^{-\ii\phi_j/2}\cos\frac{\alpha_j}{2}
\end{pmatrix}\!
\widetilde{\Psi}_j,
\label{eq:semionDoubletRot}
\end{equation}
where $\widetilde{\Psi}_j = \bigl(\tilde{s}_j^\dagger, (-1)^{N_j}\tilde{s}_j\bigr)^T$ and $\tilde{s}_j(y) = {:}e^{\ii\widetilde{\Phi}_j(y)}{:}$ acts in the rotated basis. Setting $\phi_L = 0$ and $\phi_R = \phi$, expanding $U_R^\dagger U_L^\dagger s_L^\dagger(y) s_R(y) U_L U_R$ separates terms that conserve $N_L + N_R$ ($\tilde{s}_L^\dagger \tilde{s}_R$ and $\tilde{s}_L \tilde{s}_R^\dagger$) from terms that shift $N_L + N_R$ by $\pm 2$ ($\tilde{s}_L^\dagger \tilde{s}_R^\dagger$ and $\tilde{s}_L \tilde{s}_R$).

\emph{Weak-tunneling regime ($L_y \ll L_*$).} Near the first crossing $2R_j / \varepsilon_j \approx 1/2$ between the rotated vacuum $\ket{v_j} = \ket{N_j=0, \ell_j=0}$ and semion state $\ket{s_j} = \ket{N_j=1, \ell_j=0}$, let
\begin{align}
D &= \bigl(E_{1,0}^{(L)} + E_{1,0}^{(R)}\bigr) - \bigl(E_{0,0}^{(L)} + E_{0,0}^{(R)}\bigr) \nonumber\\
&= \frac{\varepsilon_L + \varepsilon_R}{4} - (R_L + R_R)
\label{eq:detuningD}
\end{align}
denote the energy difference at $t_s = 0$ between $\ket{v_L v_R}$ and $\ket{s_L s_R}$. Only the $\Delta(N_L + N_R) = \pm 2$ piece of Eqn.~\eqref{eq:semionDoubletRot} connects $\ket{v_L v_R}$ to $\ket{s_L s_R}$. Using the primary matrix element $\bra{s_j}\tilde{s}_j^\dagger(y)\ket{v_j} \propto (a_0 / L_y)^{1/4}$~\cite{Cardy1984}, projecting $H_L' + H_R' + H_t'$ onto $\{\ket{v_L v_R}, \ket{s_L s_R}\}$ gives the $2\times 2$ effective Hamiltonian up to a $\phi$-independent energy offset,
\begin{equation}
{\footnotesize\setlength{\arraycolsep}{3pt}
H_{\mathrm{eff}}(\phi) =
\begin{pmatrix}
-D/2 & -J_s(A e^{-\ii\phi/2} + B e^{\ii\phi/2}) \\
-J_s(A e^{\ii\phi/2} + B e^{-\ii\phi/2}) & D/2
\end{pmatrix}},
\label{eq:HeffTwoState}
\end{equation}
with $J_s \sim |t_s|\sqrt{a_0 L_y}$ and
\begin{equation}
A = \sin\frac{\alpha_L}{2}\cos\frac{\alpha_R}{2}, \qquad B = \cos\frac{\alpha_L}{2}\sin\frac{\alpha_R}{2}.
\label{eq:ABdefs}
\end{equation}
Diagonalizing Eqn.~\eqref{eq:HeffTwoState} gives $E_\pm(\phi) = \pm\frac{1}{2}[D^2 + 4 J_s^2|A e^{\ii\phi/2} + B e^{-\ii\phi/2}|^2]^{1/2}$, whose minimum gap at $\phi = \pi$ is
\begin{equation}
\Delta_J = \sqrt{D^2 + 4 J_s^2(A - B)^2}.
\label{eq:monolayerTwoParam}
\end{equation}
When $\alpha_L \neq \alpha_R$, $A \neq B$ in general, so closing $\Delta_J = 0$ at $\phi = \pi$ requires tuning two parameters: $D = 0$ and $\alpha_L = \alpha_R$ ($\mu_L / \Delta_L = \mu_R / \Delta_R$). Symmetric contacts or $\mu_{L,R} = 0$ satisfy $A = B$ automatically and leave the single condition $D = 0$. This two-parameter crossing has the same resonant Breit--Wigner structure as a trivial resonant Josephson junction~\cite{VakhtelVanHeck2023}, with the discrete level detuning replaced here by the $O(\hbar v / L_y)$ chiral edge spacing. This parameter count does not rely on exact $SU(2)_1$ symmetry: in any two-level effective Hamiltonian $H_{\mathrm{eff}}(\phi)$, sweeping $\phi$ leaves at most two real conditions to reach a crossing, or one for inversion-symmetric contacts, though any local perturbation shifts the resonance and reopens $\Delta_J \sim \hbar v / L_y$.

\emph{Strong-tunneling sine-Gordon regime ($L_y \gg L_*$).} Once $J_s \gtrsim \varepsilon_{L,R}$ ($L_y \gtrsim L_*$), two-state projection fails and the full multi-mode fields must be retained. For $v_L = v_R = v$, the rotated right-moving ($\widetilde{\Phi}_R$) and left-moving ($\widetilde{\Phi}_L$) chiral bosons obey $[\widetilde{\Phi}_{R,L}(y), \partial_{y'}\widetilde{\Phi}_{R,L}(y')] = \mp(\ii\pi)\delta(y - y')$. Because of their opposite chiralities, creating a rotated semion via $\tilde{s}_j^\dagger = {:}e^{-\ii\widetilde{\Phi}_j}{:}$ raises the charge zero mode $2 J_{0,j}^z$ by $+1$, where $2 J_{0,R}^z = +\frac{1}{\pi}\int_0^{L_y} dy\,\partial_y\widetilde{\Phi}_R$ and $2 J_{0,L}^z = -\frac{1}{\pi}\int_0^{L_y} dy\,\partial_y\widetilde{\Phi}_L$. Defining canonical non-chiral conjugate fields
\begin{equation}
\Phi(y) = \frac{\widetilde{\Phi}_R(y) - \widetilde{\Phi}_L(y)}{\sqrt{2\pi}}, \quad \Theta(y) = \frac{\widetilde{\Phi}_R(y) + \widetilde{\Phi}_L(y)}{\sqrt{2\pi}},
\label{eq:PhiThetaDefs}
\end{equation}
which satisfy $[\Phi(y), \partial_{y'}\Theta(y')] = -\ii\delta(y - y')$, maps $H_{\mathrm{edge}}^{(L)'} + H_{\mathrm{edge}}^{(R)'}$ directly to
\begin{align}
H_{\mathrm{edge}}' ={}& E_{\mathrm{bg}} + \frac{\hbar v}{2}\int_0^{L_y} dy\,\bigl[(\partial_y\Phi - q_+)^2 \nonumber\\
&+ (\partial_y\Theta - q_-)^2\bigr],
\label{eq:HbdDualBoson}
\end{align}
with $E_{\mathrm{bg}} = -(R_L^2 + R_R^2)/\varepsilon - \varepsilon / 12$ and $q_\pm = (R_R \pm R_L)/(\sqrt{2\pi}\,\hbar v)$. Shifting $\Phi(y) = \bar{\Phi}(y) + q_+ y$ and $\Theta(y) = \bar{\Theta}(y) + q_- y$ eliminates $q_\pm$ from Eqn.~\eqref{eq:HbdDualBoson} and introduces spatial wavevectors $k_\pm = \sqrt{2\pi}\,q_\pm = (R_R \pm R_L)/(\hbar v)$ inside the vertex operators $\tilde{s}_L^\dagger \tilde{s}_R \propto {:}e^{\ii\sqrt{2\pi}\Phi}{:}$ and $\tilde{s}_L^\dagger \tilde{s}_R^\dagger \propto {:}e^{-\ii\sqrt{2\pi}\Theta}{:}$. Inserting Eqn.~\eqref{eq:semionDoubletRot} into $H_t$ then gives
\begin{align}
H_t' ={}& -2\lambda_0 \int_0^{L_y}\! dy\,\Bigl[A_\Theta(\phi){:}\cos\bigl(\sqrt{2\pi}\bar{\Theta} + k_- y + \chi_-\bigr){:} \nonumber\\
&\quad + A_\Phi(\phi){:}\cos\bigl(\sqrt{2\pi}\bar{\Phi} + k_+ y + \chi_+\bigr){:}\Bigr],
\label{eq:semionRotatedTransfer}
\end{align}
where $\lambda_0 \propto |t_s|\sqrt{a_0}$ and $\chi_\mp(\phi)$ are spatially uniform phases absorbing constant operator-ordering and Klein-factor phases. By unitarity of Eqn.~\eqref{eq:semionDoubletRot}, $A_\Theta(\phi) = |A e^{\ii\phi/2} + B e^{-\ii\phi/2}|$ and $A_\Phi(\phi) = |\cos\frac{\alpha_L}{2}\cos\frac{\alpha_R}{2}e^{\ii\phi/2} - \sin\frac{\alpha_L}{2}\sin\frac{\alpha_R}{2}e^{-\ii\phi/2}|$ satisfy $A_\Theta^2(\phi) + A_\Phi^2(\phi) = 1$,
\begin{align}
A_\Theta^2(\phi) &= \sin^2\frac{\alpha_L + \alpha_R}{2}\cos^2\frac{\phi}{2} + \sin^2\frac{\alpha_L - \alpha_R}{2}\sin^2\frac{\phi}{2}, \nonumber\\
A_\Phi^2(\phi) &= \cos^2\frac{\alpha_L + \alpha_R}{2}\cos^2\frac{\phi}{2} + \cos^2\frac{\alpha_L - \alpha_R}{2}\sin^2\frac{\phi}{2}\!.
\label{eq:APhisq}
\end{align}
At $\Delta_{L,R} = 0$ and $\mu_{L,R} = \mu > 0$ ($\alpha_{L,R} = 0$), Eqn.~\eqref{eq:APhisq} gives $A_\Theta = 0$ and $A_\Phi = 1$ with wavevector $k_+ = \mu / (\hbar v)$, leaving the annulus edges gapless for $\mu \gg m_*$ just as in Eqn.~\eqref{eq:IQHgap}. At $\mu_{L,R} = 0$ ($\alpha_{L,R} = \pi/2$), it gives $A_\Theta(\phi) = |\cos(\phi/2)|$ and $A_\Phi(\phi) = |\sin(\phi/2)|$ as in Eqn.~\eqref{eq:HtRotatedMain}.

For $R_L = R_R = R$ ($k_- = 0$, $k_+ = 2R / (\hbar v)$) in the window $\hbar v / L_y \ll m_* \ll R$ ($\xi_* = \hbar v / m_*$), rapid spatial oscillation $k_+ \xi_* \gg 1$ averages out the incommensurate $\bar{\Phi}$ cosine term at second order in $\lambda_0 / R$~\cite{PokrovskyTalapov1979}. Holding $R \sim \hbar v / L_y$ at the first contact crossing violates $m_* \ll R$ once $m_* \gg \hbar v / L_y$, so the $\bar{\Phi}$ cosine term cannot be averaged out in that regime. Within $\hbar v / L_y \ll m_* \ll R$, the low-energy theory reduces to the $\beta^2 = 2\pi$ ($\zeta = \beta^2 / (8\pi - \beta^2) = 1/3$) quantum sine-Gordon model in $\bar{\Theta}$~\cite{Zamolodchikov1995,LukyanovZamolodchikov1997,PapaTsvelik2001},
\begin{align}
H_{\mathrm{SG}}(\phi) ={}& E_{\mathrm{bg}} + \frac{\hbar v}{2}\int_0^{L_y} dy\,\bigl[(\partial_y\bar{\Phi})^2 + (\partial_y\bar{\Theta})^2\bigr] \nonumber\\
&- 2\lambda_0 A_\Theta(\phi)\int_0^{L_y} dy\,{:}\cos\bigl(\beta\bar{\Theta} + \chi_-\bigr){:}.
\label{eq:HSGexplicit}
\end{align}
At $\beta^2 = 2\pi$ ($h_{\mathrm{SG}} = \beta^2 / (4\pi) = 1/2$, planar CFT normalization $\langle V_+(y)V_-(0)\rangle = |y|^{-1}$ with $2{:}\cos\beta\bar{\Theta}{:} = V_+ + V_-$), Zamolodchikov's exact mass-coupling relation~\cite{Zamolodchikov1995,LukyanovZamolodchikov1997} sets the soliton mass $m(\phi) = m_* |A_\Theta(\phi)|^{2/3}$, with $\phi = 0$ gap
\begin{align}
m_* &= \frac{2\,\Gamma(1/6)}{\sqrt{\pi}\,\Gamma(2/3)}\!\left[\frac{\pi\,\Gamma(3/4)}{\Gamma(1/4)}\,\frac{\lambda_0}{\hbar v}\right]^{2/3}\!\!\hbar v \nonumber\\
&\approx 4.83\,(\hbar v)^{1/3}\lambda_0^{2/3},
\label{eq:ZamolodchikovMass}
\end{align}
exact extensive ground-state energy
\begin{align}
E_{\mathrm{gs}}(\phi) &= E_{\mathrm{bg}} - \frac{L_y m(\phi)^2}{4\hbar v}\tan\!\left(\frac{\pi\zeta}{2}\right) \nonumber\\
&= E_{\mathrm{bg}} - \frac{L_y m_*^2}{4\sqrt{3}\,\hbar v}|A_\Theta(\phi)|^{4/3},
\label{eq:ZamolodchikovEgs}
\end{align}
and breather masses $m_{B_n}(\phi) = 2m(\phi)\sin(n\pi\zeta/2)$ ($n = 1, 2$)~\cite{ZamolodchikovZamolodchikov1979}. Specifically, $m_{B_1}(\phi) = m(\phi)$ forms a degenerate $SU(2)_1$ triplet $(S, \bar{S}, B_1)$ with the soliton and antisoliton, which are permitted as single kinks on the closed ring because $N_R - N_L \in 2\Z$ winds $\Theta$ by integer multiples of $\sqrt{2\pi}$. The second breather lies at $m_{B_2}(\phi) = \sqrt{3}\,m(\phi)$, with relativistic dispersions $\sqrt{m_\alpha(\phi)^2 + (\hbar v k_y)^2}$ plotted at $k_y = 0$ for $L_y m_* / (\hbar v) = 40$ and $\mu_{L,R} = 0$ in Fig.~\ref{fig:laughlinMain}(b). By Eqn.~\eqref{eq:APhisq}, $A_\Theta(\phi)$ vanishes only at $\phi = (2k+1)\pi$ when $\alpha_L = \alpha_R$ ($\mu_L / \Delta_L = \mu_R / \Delta_R$, the same symmetry condition as Eqn.~\eqref{eq:monolayerTwoParam}), returning within $|\phi - (2k+1)\pi| \lesssim (L_* / L_y)^{3/2}$ to the gapless $O(\hbar v / L_y)$ chiral edge levels. Generic $\alpha_L \neq \alpha_R$ keeps $m(\phi) > 0$ for all $\phi$, while $|R_R - R_L| \gg m_*$ makes the $\bar{\Theta}$ cosine term oscillate rapidly in space as well and leaves the edges gapless. In a disordered ring where $\alpha_L(y) - \alpha_R(y)$ varies over scales larger than $\xi_*$, tuning global gate voltages can no longer close $m(\pi)$ across the entire circumference at once.

\section{Counterpropagating \texorpdfstring{$\nu = 2/3$}{nu = 2/3} monolayer junction}
\label{app:nu23}

Here we show why the $\nu = 2/3$ bulk has no fractionally charged boson, compute the edge scaling dimensions, prove that $\phi$ drops out exactly without inter-mode electron conversion, and analyze the spectrum at weak and strong inter-mode scattering for the fermionic $\nu = 2/3$ monolayer Corbino junction in Sec.~\ref{sec:monolayer}. In the MacDonald basis $K = \operatorname{diag}(1,-3)$ and $\boldsymbol{t} = (1,1)^T$~\cite{KaneFisherPolchinski1994}, any bulk excitation $\boldsymbol{\ell} = (l_1, l_2)^T$ carries topological spin and electric charge
\begin{equation}
\theta_{l_1,l_2} = e^{\ii\pi(l_1^2 - l_2^2/3)}, \qquad Q_{l_1,l_2} = e\!\left(l_1 - \frac{l_2}{3}\right),
\label{eq:nu23spinCharge}
\end{equation}
so $\theta_{l_1,l_2} = +1$ requires $l_2$ to be a multiple of $3$ and forces integer charge $Q_{l_1,l_2} \in e\Z$. Along each edge $j = L,R$, the counterpropagating integer ($\Phi_{1,j}$) and fractional ($\Phi_{2,j}$) chiral bosons obey $[\partial_y\Phi_{1,j}(y), \Phi_{1,j}(y')] = \pm\ii 2\pi\delta(y - y')$ and $[\partial_y\Phi_{2,j}(y), \Phi_{2,j}(y')] = \mp\ii(2\pi/3)\delta(y - y')$, with electron operators $\psi_{1,j} = {:}e^{\ii\Phi_{1,j}}{:}$ and $\psi_{2,j} = {:}e^{-\ii 3\Phi_{2,j}}{:}$ and charge-$e/3$ quasiparticle $q_j = {:}e^{-\ii\Phi_{2,j}}{:}$. Modulo Cooper pairs $\psi_{1,j}\psi_{2,j}$, two minimal bulk quasiparticles carry charge $2e/3$: $q_j^2 = {:}e^{-\ii 2\Phi_{2,j}}{:}$ ($\boldsymbol{\ell} = (0,-2)^T$) and $\tilde{q}_j = \psi_{1,j} q_j^\dagger = {:}e^{\ii(\Phi_{1,j} + \Phi_{2,j})}{:}$ ($\boldsymbol{\ell} = (1,1)^T$), related by inter-mode electron scattering $\psi_{1,j}^\dagger\psi_{2,j}$ via $q_j^2 = \tilde{q}_j\,\psi_{1,j}^\dagger\psi_{2,j}$.

\emph{Clean $SU(2)_1$ basis and scaling dimensions.} Passing to canonical counterpropagating upstream and downstream fields~\cite{TamChenLian2025},
\begin{align}
\Phi_{u,j} &= \frac{\Phi_{1,j} - 3\Phi_{2,j}}{\sqrt{2}}, \qquad \Phi_{d,j} = \sqrt{\frac{3}{2}}(\Phi_{1,j} - \Phi_{2,j}), \nonumber\\
\Phi_{1,j} &= \sqrt{\frac{3}{2}}\Phi_{d,j} - \frac{\Phi_{u,j}}{\sqrt{2}}, \qquad \Phi_{2,j} = \frac{\Phi_{d,j}}{\sqrt{6}} - \frac{\Phi_{u,j}}{\sqrt{2}},
\label{eq:nu23canonical}
\end{align}
diagonalizes the commutators to $[\partial_y\Phi_{u,j}(y), \Phi_{u,j}(y')] = \mp\ii 2\pi\delta(y - y')$ and $[\partial_y\Phi_{d,j}(y), \Phi_{d,j}(y')] = \pm\ii 2\pi\delta(y - y')$. At the clean Gaussian point
\begin{equation}
H_{\mathrm{clean}}^{(j)} = \frac{\hbar}{4\pi}\int_0^{L_y} dy\,\bigl[v_u(\partial_y\Phi_{u,j})^2 + v_d(\partial_y\Phi_{d,j})^2\bigr],
\label{eq:nu23Hclean}
\end{equation}
any vertex ${:}e^{\ii(\alpha\Phi_{u,j} + \beta\Phi_{d,j})}{:}$ has conformal weights $(h_u, h_d) = (\alpha^2/2, \beta^2/2)$, single-edge scaling dimension $h_j = h_u + h_d$, and symmetric two-edge tunneling dimension $h = 2h_j$. Expressing the boundary and tunneling operators via Eqn.~\eqref{eq:nu23canonical} gives
\begin{align}
\psi_{1,j}\psi_{2,j} &= {:}e^{\ii\sqrt{2}\Phi_{u,j}}{:}, && (h_u, h_d) = (1, 0), \nonumber\\
\psi_{1,j}^\dagger\psi_{2,j} &= {:}e^{\ii(2\sqrt{2}\Phi_{u,j} - \sqrt{6}\Phi_{d,j})}{:}, && (h_u, h_d) = (4, 3), \nonumber\\
q_j &= {:}e^{\ii(\Phi_{u,j}/\sqrt{2} - \Phi_{d,j}/\sqrt{6})}{:}, && (h_u, h_d) = \Bigl(\frac{1}{4}, \frac{1}{12}\Bigr), \nonumber\\
q_j^2 &= {:}e^{\ii(\sqrt{2}\Phi_{u,j} - \sqrt{2/3}\Phi_{d,j})}{:}, && (h_u, h_d) = \Bigl(1, \frac{1}{3}\Bigr), \nonumber\\
\tilde{q}_j &= {:}e^{\ii(-\sqrt{2}\Phi_{u,j} + 4\Phi_{d,j}/\sqrt{6})}{:}, && (h_u, h_d) = \Bigl(1, \frac{4}{3}\Bigr).
\label{eq:nu23weights}
\end{align}
At this clean decoupled point, $\psi_{1,j}\psi_{2,j}$ has $h_j = 1$ purely in $\Phi_{u,j}$ and generates the chiral $SU(2)_1$ rotation of Eqn.~\eqref{eq:rotatedSingleContact} without opening an edge gap, while $\psi_{1,j}^\dagger\psi_{2,j}$ has $h_{\mathrm{bs}} = 7$ and single-$e/3$ tunneling $q_L^\dagger q_R$ has $h = 2/3$.

\emph{Exact phase removal and weak backscattering.} Consider the two-contact annulus Hamiltonian with general intra-edge density interactions $H_{\mathrm{LL}}^{(j)}[\partial_y\Phi_{1,j}, \partial_y\Phi_{2,j}]$, proximity pairing $\Delta_j$, radial $e/3$ tunneling $t_q$, and inter-mode electron scattering $w_j$,
\begin{align}
H_{2/3}(\phi_L,\phi_R) ={}& \sum_{j=L,R}\Bigl(H_{\mathrm{LL}}^{(j)} - \int_0^{L_y}\! dy\,\bigl[\Delta_j e^{-\ii\phi_j}\psi_{1,j}\psi_{2,j} \nonumber\\
&\quad + w_j \psi_{1,j}^\dagger\psi_{2,j} + \hc\bigr]\Bigr) \nonumber\\
&- t_q\int_0^{L_y}\! dy\,\bigl[q_L^\dagger(y) q_R(y) + \hc\bigr].
\label{eq:nu23fullH}
\end{align}
Shifting $\Phi_{1,j}(y) \mapsto \Phi_{1,j}(y) + \phi_j$ ($j = L,R$) leaves $\partial_y\Phi_{1,j}$ and $q_j = {:}e^{-\ii\Phi_{2,j}}{:}$ invariant, eliminates $\phi_j$ from $e^{-\ii\phi_j} \psi_{1,j}\psi_{2,j}$, and maps $w_j \psi_{1,j}^\dagger\psi_{2,j} \mapsto w_j e^{-\ii\phi_j} \psi_{1,j}^\dagger\psi_{2,j}$. At $w_L w_R = 0$, $\phi = \phi_R - \phi_L$ drops out of Eqn.~\eqref{eq:nu23fullH} identically for arbitrary $\Delta_j$, $t_q$, edge velocities, and circumference $L_y$, without truncating to low-lying edge states. Physically, $\psi_{1,j}\psi_{2,j}$ rotates the $SU(2)_1$ sector $\Phi_{u,j}$ while conserving the downstream $U(1)$ charge $k_j \in \Z$ of $\Phi_{d,j}$ ($N_{u,j} \equiv k_j \pmod 2$), giving single-contact energy levels at $t_q = w_j = 0$
\begin{align}
E_{N_{u,j}, k_j, \ell_{u,j}, \ell_{d,j}}^{(j)} ={}& \varepsilon_{u,j}\!\left(\frac{N_{u,j}^2}{4} + \ell_{u,j}\right) + \varepsilon_{d,j}\!\left(\frac{k_j^2}{12} + \ell_{d,j}\right) \nonumber\\
&- R_j N_{u,j} + \mathrm{const.},
\label{eq:nu23singleContact}
\end{align}
with level spacings $\varepsilon_{u,j} = 2\pi\hbar v_u / L_y$ and $\varepsilon_{d,j} = 2\pi\hbar v_d / L_y$, oscillator levels $\ell_{u,j}, \ell_{d,j} \ge 0$, and effective proximity strength $R_j$.
Each $q_j$ shifts $k_j \to k_j \pm 1$ whereas $\psi_{1,j}^\dagger\psi_{2,j}$ shifts $k_j \to k_j \pm 6$, reflecting $q_j^6 = \psi_{2,j}^2 = (\psi_{1,j}\psi_{2,j})(\psi_{1,j}^\dagger\psi_{2,j})$. At $w_j = 0$, $H_{2/3}$ conserves $K_{\mathrm{tot}} = k_L + k_R$. Turning on weak $w_{L,R}$ around an isolated $K_{\mathrm{tot}} = 0$ eigenstate gives zero first-order shift and generates a conventional $2\pi$-periodic correction $-\delta E_{2\pi}\cos\phi$ with $\delta E_{2\pi} = O(w_L w_R)$ at second order via cross-contact $(\psi_{2,L}^\dagger\psi_{1,L})(\psi_{1,R}^\dagger\psi_{2,R})$ processes. Near the first contact crossing ($k_L = -k_R \in \{-1, 0, +1\}$), $e/3$ tunneling of amplitude $t_1$ connects only these three consecutive charge states while $k_L = \pm 2, 3$ sit $O(\hbar v / L_y)$ higher in energy. Because two $+e/3$ transfers and one $-2e/3$ transfer carry zero net charge rather than a $2e$ Cooper pair, a gauge transformation removes $\phi$ from the direct matrix elements within $\{-1, 0, +1\}$, leaving three non-crossing levels around $-\sqrt{2}\,|t_1|$, $0$, and $+\sqrt{2}\,|t_1|$ that acquire only weak, individually $2\pi$-periodic $\cos\phi$ modulation from virtual transitions through $k_L = \pm 2, 3$.

\emph{Strong backscattering and Kane--Fisher--Polchinski regime.} Even when $w_j$ is nonperturbative so $k_j$ is conserved only modulo $6$, $\Delta_{\mathrm{edge}} = 0$ splits the six transferred-charge sectors $Q_n = ne/3 \pmod{2e}$ ($n \in \{0,\dots,5\}$) at $O(\hbar v / L_y)$. Including a downstream chemical-potential shift $r_{d,j}$ in Eqn.~\eqref{eq:nu23singleContact}, minimizing over $N_{u,j} \equiv k_j \pmod 2$ shifts all odd-$n$ sectors relative to even-$n$ sectors by a common upstream offset $d_{\mathrm{odd},j} \in [-\varepsilon_{u,j}/4, +\varepsilon_{u,j}/4]$ set by $R_j$, while the downstream mode assigns the convex parabolic cost $\frac{\varepsilon_{d,j}}{12}\min_{m\in\Z}(n + 6m - r_{d,j})^2$. On a symmetric annulus ($E_L = E_R$), $\epsilon_n = E(-n) + E(n)$ satisfies $\epsilon_1 = \epsilon_5$ and $\epsilon_2 = \epsilon_4$, leaving four levels $\epsilon_0$, $\epsilon_{2,4}$, $\epsilon_{1,5}$, and $\epsilon_3$. Equalizing the two even-parity levels $\epsilon_0 = \epsilon_{2,4}$ requires $2 r_d^2 = (2 - r_d)^2 + (4 - r_d)^2$, fixing $r_d = \pm 5/3 \pmod 6$ where both equal $\frac{50}{9}\frac{\varepsilon_d}{12}$. At $r_d = \pm 5/3$, however, the two odd-parity downstream costs are $\frac{68}{9}\frac{\varepsilon_d}{12}$ ($n = 1,5$) and $\frac{32}{9}\frac{\varepsilon_d}{12}$ ($n = 3$) and carry the exact same upstream offset $2 d_{\mathrm{odd}}$, so $\epsilon_{1,5} - \epsilon_3 = \frac{1}{3}\varepsilon_d \neq 0$ and all six sectors cannot align into a $12\pi$ cycle. The same obstruction holds for asymmetric contacts in Eqn.~\eqref{eq:nu23singleContact}: each folded parabola violates constant positive second difference at no more than two adjacent sites, one even and one odd, so at least one even and one odd site in $\Z_6$ retain second differences $2(a_L + a_R) \pm 2(d_{\mathrm{odd},L} + d_{\mathrm{odd},R})$ with $a_j = \varepsilon_{d,j} / 12 > 0$, whose positive sum prevents both from vanishing. When $v_u > v_d / 3$, fine-tuning $r_d = \pm 5/3$ with $d_{\mathrm{odd}} > +\frac{1}{12}\varepsilon_d$ makes the three even-parity sectors $n \in \{0,2,4\}$ the ground-state manifold, while $r_d = \pm 4/3$ with $d_{\mathrm{odd}} < -\frac{1}{12}\varepsilon_d$ similarly isolates the three odd-parity sectors $n \in \{1,3,5\}$. Because three consecutive $+2e/3$ transfers across $\{0,2,4\}$ or $\{1,3,5\}$ sum to a $2e$ Cooper pair with total phase $e^{\pm\ii\phi}$, projecting onto $\{0,2,4\}$ with traceless energies $\epsilon_0 + \epsilon_2 + \epsilon_4 = 0$ and nearest-sector tunneling magnitudes $J_{02}, J_{24}, J_{40}$ yields the depressed cubic $\lambda^3 - P\lambda + Q_0 + 2 J_{02} J_{24} J_{40}\cos(\phi - \phi_0) = 0$, where $P = \frac{1}{2}(\epsilon_0^2 + \epsilon_2^2 + \epsilon_4^2) + J_{02}^2 + J_{24}^2 + J_{40}^2$. Closing both the lower and upper crossings to form a $6\pi$-periodic three-branch cycle $-E_J\cos[(\phi + 2\pi a)/3]$ requires $Q_0 = 0$ and $J_{02} J_{24} J_{40} = (P/3)^{3/2}$, which by the arithmetic--geometric mean inequality holds if and only if $\epsilon_0 = \epsilon_2 = \epsilon_4$ and $J_{02} = J_{24} = J_{40}$. Reaching a $6\pi$ cycle therefore requires fine-tuning four parameters in general, or two ($\epsilon_0 = \epsilon_{2,4}$ and $J_{02} = J_{24}$) when spatial inversion symmetry exchanges $L \leftrightarrow R$ and enforces $\epsilon_2 = \epsilon_4$ and $J_{02} = J_{40}$, whereas tuning a single parameter closes at most one crossing into a $4\pi$ two-branch loop. Tuning $d_{\mathrm{odd}}$ as well at symmetric contacts can bring at most four sectors such as $\{0,2,3,4\}$ together at low energy while $\{1,5\}$ remain gapped by $\varepsilon_d / 3$, ruling out $10\pi$ and $12\pi$ cycles and requiring at least three tuned conditions even for inversion-symmetric contacts to close all three crossings into an $8\pi$ cycle.

Similarly, repulsive inter-mode interaction drives the edge toward the Kane--Fisher--Polchinski charge-neutral basis $\Phi_{\rho,j} = \sqrt{3/2}(\Phi_{1,j} + \Phi_{2,j})$ and $\Phi_{\sigma,j} = (\Phi_{1,j} + 3\Phi_{2,j})/\sqrt{2}$~\cite{KaneFisherPolchinski1994}, lowering the scaling dimension of $\psi_{1,j}^\dagger\psi_{2,j} = {:}e^{-\ii\sqrt{2}\Phi_{\sigma,j}}{:}$ to $(h_\rho, h_\sigma) = (0, 1)$ ($h_{\mathrm{bs}} = 1$), so $\psi_{1,j}^\dagger\psi_{2,j}$ becomes relevant both as a uniform conversion term ($h_{\mathrm{bs}} < 2$) and under random disorder ($h_{\mathrm{bs}} < 3/2$)~\cite{GiamarchiSchulz1988,KaneFisherPolchinski1994}. In this regime, the neutral-singlet $2e/3$ quasiparticle $\tilde{q}_j = {:}e^{\ii\sqrt{2/3}\Phi_{\rho,j}}{:}$ satisfying $\tilde{q}_j^3 = (\psi_{1,j}\psi_{2,j})(\psi_{2,j}^\dagger\psi_{1,j})^2$ acquires $(h_\rho, h_\sigma) = (1/3, 0)$ and also becomes relevant across the junction ($h = 2/3 < 2$). Because any even-electron combination $\psi_{1,j}^{n_1}\psi_{2,j}^{n_2} = {:}e^{\ii(n_1\Phi_{1,j} - 3n_2\Phi_{2,j})}{:}$ has nonvanishing self-commutator proportional to $n_1^2 - 3n_2^2 \neq 0$, every clean and disordered proximity fixed point remains gapless ($\Delta_{\mathrm{edge}} = 0$)~\cite{Levin2013,TamChenLian2025}: weak tunneling still requires fine-tuning against $\Delta_J \sim \hbar v / L_y$ detuning, while relevant tunneling at large $L_y$ mixes the gapless excited edge states without exponential protection.

\section{Cylinder exact diagonalization details}
\label{app:EDdetails}

Here we summarize the microscopic Hamiltonians, Fock-space cutoffs, and two-level fits for the cylinder exact diagonalization in Sec.~\ref{sec:ED}. Setting $\ell_B = 1$ and measuring energies in units of the short-range Haldane pseudopotential $V_0 = 1$, lowest-Landau-level orbitals on a cylinder of circumference $L_y$ in Landau gauge read~\cite{Haldane1983,RezayiHaldane1994}
\begin{equation}
\varphi_m(x,y) = \frac{1}{\pi^{1/4}\sqrt{L_y}}\,e^{\ii k_m y} e^{-(x - X_m)^2/2},
\label{eq:LLLorbital}
\end{equation}
with $k_m = X_m = (2\pi / L_y)[m - (M-1)/2]$ ($m = 0, \dots, M-1$). Fixing the guiding-center span $L_x = X_{M-1} - X_0 = 7$ sets $L_y = 2\pi(M-1)/7$. Projecting the contact interaction $V(\boldsymbol{r}_1 - \boldsymbol{r}_2) = 4\pi\ell_B^2 V_0 \delta^{(2)}(\boldsymbol{r}_1 - \boldsymbol{r}_2)$ onto Eqn.~\eqref{eq:LLLorbital} gives the parent Laughlin interaction
\begin{align}
H_{V_0} &= \frac{1}{2}\sum_{\{m_i\}} V_{m_1 m_2 m_3 m_4}\,b_{m_1}^\dagger b_{m_2}^\dagger b_{m_4} b_{m_3}, \nonumber\\
V_{m_1 m_2 m_3 m_4} &= \frac{2\sqrt{2\pi}\,V_0}{L_y}\,\delta_{m_1+m_2, m_3+m_4} \nonumber\\
&\quad\times e^{-[(X_{m_1}-X_{m_3})^2 + (X_{m_1}-X_{m_4})^2]/2}
\label{eq:HV0matrix}
\end{align}
(normalized so a two-boson relative-$m=0$ state on the plane has energy $V_0$). In the opposite-field layer $\downarrow$, reversing the magnetic field reverses the sign of $k$ at fixed guiding center $X_m$, so labeling orbitals in both layers by $X_m$ gives $b_{\downarrow m}^\dagger$ momentum $-k_m$. Consequently, in the opposite-field bilayer only the superconducting Cooper-pair source $b_{\uparrow m}^\dagger b_{\downarrow m}^\dagger$ in $V_2(\phi)$ conserves $N_\uparrow - N_\downarrow$ and carries zero net $y$-momentum, whereas an exciton operator $b_{\uparrow m}^\dagger b_{\downarrow m}$ would carry momentum $2k_m \neq 0$, and vice versa after particle-hole conjugation to a uniform-field electron-hole bilayer. In the single layer, $b_m^\dagger$ in $V_1(\phi)$ inevitably shifts total $y$-momentum by $k_m$ and mixes all momentum sectors. We use axial confinement $\kappa = 0.08$, proximity strength $\Delta_{\mathrm{prox}} = 0.4$, and smooth contact profiles of width $w = 2$,
\begin{align}
f_L(m) &= \frac{1 + \operatorname{erf}(X_0 + w - X_m)}{2}, \nonumber\\
f_R(m) &= f_L(M - 1 - m).
\label{eq:EDprofile}
\end{align}

To avoid artificial detuning, each chemical potential in Fig.~\ref{fig:EDspectra} is fixed before turning on $\Delta_{\mathrm{prox}}$ from the $\Delta_{\mathrm{prox}} = 0$ ground-state energies $\varepsilon_N$ via
\begin{equation}
\mu_{\mathrm{mid}} = \frac{(\varepsilon_{N_0+\Delta N} - \varepsilon_{N_0}) + (\varepsilon_{N_0} - \varepsilon_{N_0-\Delta N})}{2\,\Delta N},
\label{eq:mumid}
\end{equation}
where $N_0$ is the target ground-state boson number and $\Delta N$ is the boson number injected per proximity event. For the single layer ($M = 7$, $L_y = 5.3856\,\ell_B$, scanned over $33$ phases on $[0,2\pi]$), the $\Delta_{\mathrm{prox}} = 0$ energies $(\varepsilon_2, \varepsilon_3, \varepsilon_4) = (0.16106, 0.37310, 0.72550)\,V_0$ at $(N_0,\Delta N) = (3,1)$ give $\mu_1 = 0.28222\,V_0$, diagonalized in the grand-canonical space $N \leq 7$, $n_m \leq 6$ across all momentum sectors (dimension $3425$). For the balanced bilayer ($M = 6$ per layer, $L_y = 4.4880\,\ell_B$, scanned over $9$ phases on $[0,2\pi]$), $(\varepsilon_4, \varepsilon_6, \varepsilon_8) = (0.43858, 0.99891, 2.75330)\,V_0$ at $(N_0,\Delta N) = (6,2)$ give $\mu_2 = 0.57868\,V_0$, diagonalized in the $N_\uparrow = N_\downarrow \leq 6$, zero-total-momentum space of dimension $15798$, where Fock states hitting the per-orbital occupation cutoff $n_{\sigma m} = 6$ carry weight below $10^{-10}$ and the highest particle-number sector $N_{\uparrow,\downarrow} = 6$ carries weight $3.6 \times 10^{-3}$.

Across $\phi \in [0, 2\pi]$, the two lowest ED levels in Fig.~\ref{fig:EDspectra} follow Eqn.~\eqref{eq:avoided} plus a conventional $2\pi$-periodic harmonic,
\begin{align}
E_{0,1}(\phi) ={}& E_{\mathrm{ref}} + a_{0,1}(1 + \cos\phi) \nonumber\\
&\mp \frac{1}{2}\sqrt{\Delta_J^2 + 4 E_J^2 \cos^2(\phi/2)},
\label{eq:EDtwolevelFit}
\end{align}
where $E_{\mathrm{ref}} = [E_0(\pi) + E_1(\pi)]/2$ and $\Delta_J = E_1(\pi) - E_0(\pi)$ is read directly at $\phi = \pi$. Because expanding the last term at $\Delta_J \gg E_J$ produces $\mp [E_J^2/(2\Delta_J)](1 + \cos\phi)$ proportional to $a_{0,1}(1 + \cos\phi)$, we extract $E_J$ first from the splitting $E_1(\phi) - E_0(\phi)$ alone and then fit $a_{0,1}$ linearly. In the bilayer of Fig.~\ref{fig:EDspectra}(b), this gives $E_J = 0.0130\,V_0$ and $a_0 \approx a_1 = -1.0 \times 10^{-4}\,V_0$ ($\Delta_J = 0.00395\,V_0$, root-mean-square error $3.3 \times 10^{-7}\,V_0$), well isolated below $E_2(\pi) - E_1(\pi) = 0.344\,V_0$.

In the single layer at $\phi = \pi$, $F_m(\pi) = f_L(m) - f_R(m)$ is odd under orbital inversion, so $H_1 + V_1(\pi)$ commutes with $\mathcal{R}: b_m \mapsto -b_{M-1-m}$. The two lowest states at $\phi = \pi$ carry opposite parities $\mathcal{R} = \pm 1$ with zero off-diagonal tunneling matrix element, identifying $\Delta_J = E_1(\pi) - E_0(\pi) = 0.1160\,V_0$ at $\mu_{\mathrm{mid}}$ with the sector splitting $|D|$ of Eqn.~\eqref{eq:monolayerTwoParam}. Tuning $\mu_1$ crosses these $\mathcal{R} = \pm 1$ states at $\mu_* = 0.4981\,V_0$, shown by the dashed red curves in Fig.~\ref{fig:EDspectra}(a), with linear reopening $\Delta_J \approx 0.67\,|\mu_1 - \mu_*|$. At $\mu_{\mathrm{mid}}$, Eqn.~\eqref{eq:EDtwolevelFit} gives $E_J = 0.0322\,V_0$ and $a_0 \approx a_1 = 2.9 \times 10^{-3}\,V_0$ (error $2.1 \times 10^{-4}\,V_0$), where the $2\pi$ harmonic comes from virtual bulk processes and profile overlap across $L_x - 2w = 3\,\ell_B$. Because $\Delta_{\mathrm{prox}} = 0.4\,V_0$ exceeds the bare $N = 3$ edge spacing ($0.070\,V_0$) and mixes $N = 2, 3, 4$ where $N = 4$ already exceeds half filling of the $M = 7$ orbitals, this small droplet lies outside the continuum CFT scaling limit while cleanly contrasting contacts without and with boundary condensation.

\section{Charge-gauge transformation and boundary perturbation theory}
\label{app:criterion}

Here we derive the charge-gauge transformation in Eqn.~\eqref{eq:projectedTransfer} and the perturbation-theory scalings in Eqn.~\eqref{eq:scalingSummary} across the confined, gapless, and condensed boundary regimes in Sec.~\ref{sec:criterion} and Sec.~\ref{sec:protection}.

\emph{Explicit proximity Hamiltonian and gauge transformation.} Before the gauge transformation, the junction Hamiltonian with $\phi_L = 0$ and $\phi_R = \phi$ takes the form
\begin{align}
H_{\mathrm{lab}}(\phi) ={}& H_{\mathrm{bulk}} - \int_0^{L_y}\! dy\,\bigl[t_\mu T_\mu(y) + \hc\bigr] \nonumber\\
&- \int_0^{L_y}\! dy\,\bigl[\Delta_L B_L^\dagger(y) + \Delta_R e^{-\ii\phi} B_R^\dagger(y) + \hc\bigr].
\label{eq:HlabApp}
\end{align}
 Here $B_j^\dagger(y)$ creates a local charge-$Q$ boson along interface $j$, such as $c_{j\uparrow}^\dagger c_{j\downarrow}^\dagger$ at superconducting contacts or an interlayer electron-hole pair at excitonic contacts, and $T_\mu(y)$ transfers one bulk anyon $\mu$ of charge $Q/p$ radially outward across the mid-annulus loop $\mathcal{C}_{\mathrm{mid}}$, shifting $\ket{n} \to \ket{n+1}$. Let $\hat{Q}_R$ measure the smoothed excess charge outside $\mathcal{C}_{\mathrm{mid}}$, satisfying $[\hat{Q}_R, B_R^\dagger(y)] = Q B_R^\dagger(y)$, $[\hat{Q}_R, B_L^\dagger(y)] = 0$, and $[\hat{Q}_R, T_\mu(y)] = (Q/p)T_\mu(y)$. Transforming by $U(\phi) = e^{-\ii\phi\hat{Q}_R/Q}$ removes $e^{-\ii\phi}$ from $B_R^\dagger(y)$ and maps $H(\phi) \equiv U(\phi)^\dagger H_{\mathrm{lab}}(\phi) U(\phi)$ directly to Eqn.~\eqref{eq:projectedTransfer}, where $H_0$ is Eqn.~\eqref{eq:HlabApp} at $\phi = 0$ and $t_\mu = 0$. Writing $\hat{Q}_R / Q = \hat{N}_R + \hat{n}/p$ with integer boson number $\hat{N}_R$ and fractional anyon sector $n \in \{0, \dots, p-1\}$, $B_R^\dagger(y)$ shifts $\hat{N}_R \to \hat{N}_R + 1$ at fixed $n$, so $[H_0, \hat{n}] = 0$. Since $e^{-2\pi\ii\hat{N}_R} = \id$, advancing $\phi \to \phi + 2\pi$ satisfies $H(\phi + 2\pi) = U(2\pi)^\dagger H(\phi) U(2\pi)$ with $U(2\pi) = e^{-2\pi\ii\hat{n}/p}$.

\emph{Confined regime and $L_y$ extensivity.} When every fractional-charge bulk anyon is confined at both contacts, $H_0$ has a unique ground state $\ket{0}$ in $n = 0$ and gaps all fractional quasiparticle states in $n \neq 0$ above a finite confinement or pairing gap $\Delta_{\mathrm{qp}} > 0$ (correlation length $\xi_{\mathrm{qp}}$). Any $k$-anyon fusion outcome $\tilde{\mu} \in \mu^k$ carrying fractional charge $kQ/p \notin Q\Z$ faces its own confinement gap unless $\tilde{\mu}$ itself condenses at both contacts. Consequently, any process starting and ending in $\ket{0}$ transfers an integer multiple of $p$ anyons ($\Delta n \equiv 0 \pmod p$), so fractional $\cos(\phi/p)$ harmonics vanish identically to all orders ($E_J = 0$). A single transfer $T_\mu(y)$ creates a pair of mobile gapped excitations whose momentum eigenstates carry $1/\sqrt{L_y}$ normalization, so $\int_0^{L_y} dy$ enforces momentum conservation along $y$ and keeps each individual transition matrix element $L_y$-independent and of order $|t_\mu|\xi_{\mathrm{qp}} \ll \Delta_{\mathrm{qp}}$. Because $\mu^p$ fuses into a local condensate boson, the lowest nonvanishing contribution is order $p$,
\begin{align}
\delta E^{(p)}(\phi) &= -2\operatorname{Re}\!\left[t_\mu^p e^{\ii\phi} \!\int_0^{L_y}\!\! dy_1\cdots dy_p\,G_\mu^{(p)}(y_1,\dots,y_p)\right] \nonumber\\
&= -E_{2\pi}\cos\phi,
\label{eq:confinedCluster}
\end{align}
where $P_0 = \ket{0}\bra{0}$ projects onto $\ket{0}$ of energy $E_0$, $R_0 = (1 - P_0)/(H_0 - E_0)$ is the reduced resolvent, and the connected kernel
\begin{align}
G_\mu^{(p)}(y_1,\dots,y_p) &= \bra{0}T_\mu(y_1) R_0 \cdots R_0 T_\mu(y_p)\ket{0}_c
\label{eq:connectedKernel}
\end{align}
decays exponentially as $e^{-|y_i - y_j|/\xi_{\mathrm{qp}}}$ whenever any pair of coordinates separates beyond $\xi_{\mathrm{qp}}$. Integrating the $p - 1$ relative coordinates yields $(\xi_{\mathrm{qp}} / \Delta_{\mathrm{qp}})^{p-1}$ while the single center-of-mass integral gives $L_y$, yielding a conventional $2\pi$-periodic term $E_{2\pi} \sim L_y |t_\mu|^p \xi_{\mathrm{qp}}^{p-1} / \Delta_{\mathrm{qp}}^{p-1} \propto L_y e^{-p L_x/\xi_x} / \Delta_{\mathrm{qp}}^{p-1}$ controlled at arbitrary $L_y$ by $|t_\mu|\xi_{\mathrm{qp}} / \Delta_{\mathrm{qp}} \ll 1$.

\emph{Gapless regime and finite-size branch mixing.} When $\mu$ remains a gapless boundary primary of scaling dimensions $h_L$ and $h_R$ ($h = h_L + h_R > 0$), conformal mapping from the plane to a cylinder of circumference $L_y$~\cite{Cardy1984} gives Eqn.~\eqref{eq:CFTmatrixElement}. Integrating uniformly over $y \in [0, L_y]$ yields $E_J \sim |t_\mu| a_0^h L_y^{1-h}$ and dimensionless ratio $g_t = E_J / (\hbar v / L_y) \sim (|t_\mu| a_0^h / \hbar v) L_y^{2-h}$. Within the $p$-dimensional space spanned by the lowest sector states $\ket{n}$ of unperturbed CFT energies $\epsilon_n = (2\pi\hbar v / L_y) h_n + \mathrm{const.}$, transforming to the transfer eigenbasis $\ket{a} = p^{-1/2}\sum_{n=0}^{p-1} e^{-2\pi\ii a n / p}\ket{n}$ maps $H_0$ to
\begin{equation}
\bra{a}H_0\ket{a'} = \frac{1}{p}\sum_{n=0}^{p-1}\epsilon_n\,e^{2\pi\ii(a - a')n/p}.
\label{eq:FourierDetuning}
\end{equation}
Generic unequal scaling dimensions $h_n$ produce off-diagonal matrix elements ($a \neq a'$) of order $\Delta_J \sim \hbar v / L_y$. For a symmetric single-mode chiral junction at $p \ge 3$ where $h_n \propto \min_m(n + p m - r)^2$ depends on a single common shift $r$, three distinct sectors cannot be aligned simultaneously. Even across two asymmetric contacts, all six charge-$e/3$ sectors modulo $2e$ in a $\nu = 1/3$ monolayer can never align into a $12\pi$ cycle, and any multi-parameter fine-tuned three-sector alignment reopens $\Delta_J \sim \hbar v / L_y$ under generic detuning. If $h < 2$ and $L_y$ increases into $g_t \gtrsim 1$, $E_J$ exceeds the level spacing $2\pi\hbar v / L_y$ and mixes the excited gapless edge states without an underlying contact gap $\Delta_{\mathrm{edge}}$, opening an inter-edge scale $\Delta_t \gg \hbar v / L_y$ with extensive modulation $E_J \sim \Delta_t^2 L_y / (\hbar v)$ and $\Delta_J \sim \Delta_t$ for asymmetric contacts or $\hbar v / L_y$ at a symmetric crossing, as in Appendix~\ref{app:monolayer}, again leaving no exponentially protected crossing.

\emph{Condensed regime.} When $\mu$ condenses at both contacts, $\Delta_{\mathrm{edge}} > 0$ gaps all intra-sector boundary modes while $|\epsilon_n - \epsilon_{n'}| \sim \Delta_{\mathrm{bulk}} e^{-L_y/\xi_y}$. Let $P = \sum_{n=0}^{p-1}\ket{n}\bra{n}$ project onto the $p$-dimensional ground-state space. Within this space, $\bra{n+1}T_\mu(y)\ket{n} = c_\mu$ integrates to $E_J = 2|t_\mu c_\mu| L_y$, giving Eqn.~\eqref{eq:generalBranches}. Virtual transitions out of $P$ into gapped boundary states above $\Delta_{\mathrm{edge}}$ are identical across all $n$ up to $O(e^{-L_y/\xi_y})$ and remain controlled at all $L_y$ by $(|t_\mu|\xi_{\mathrm{edge}} / \Delta_{\mathrm{edge}})^2 \ll 1$, generating only exponentially smaller higher harmonics $\cos[k(\phi + 2\pi a)/p]$ ($k \ge 2$) without mixing the $p$ branches.

\section{Higher-charge condensates and transmon phase slips}
\label{app:higherQ}

Here we derive the selection rules for higher-charge condensates in Sec.~\ref{sec:criterion} and review the vortex-braiding picture~\cite{SenthilFisherGauge2000,HanssonOganesyanSondhi2004} and transmon Bloch-band asymptotics~\cite{LikharevZorin1985,MatveevLarkinGlazman2002,Koch2007Transmon} underlying the inner-disk splitting in Sec.~\ref{sec:poisoning}.

\emph{Charge-$4e$ contacts across a trivial barrier.} Consider two pure charge-$4e$ superconducting contacts ($Q = 4e$)~\cite{Berg4e2009} separated by a trivial insulator, across which local Cooper pairs ($2e = Q/2$, $p = 2$) tunnel via $H_t(\phi_{4e}) = -\int_0^{L_y} dy\,[t_{2e} e^{\ii\phi_{4e}/2} B_{2e,R}^\dagger(y) B_{2e,L}(y) + \hc]$ after the gauge rotation of Eqn.~\eqref{eq:projectedTransfer}. Under the $\Z_2$ charge transformation $c_\sigma \mapsto \ii c_\sigma$, the $4e$ condensate operator is invariant whereas $B_{2e}^\dagger \mapsto -B_{2e}^\dagger$. When $\langle B_{2e}\rangle = 0$ and the barrier has no bulk topological order, each contact has a unique $\Z_2$-even ground state in sector $n = 0$ and a finite quasiparticle gap $\Delta_{\mathrm{qp}}$ to mobile odd-$2e$ excitations in sector $n = 1$ (correlation length $\xi_{\mathrm{qp}}$). Consequently $P_0 H_t P_0 = 0$ at first order, and second-order Schrieffer--Wolff perturbation theory yields
\begin{align}
H_{\mathrm{eff}}^{(2)}(\phi_{4e}) &= -P_0 H_t(\phi_{4e})\frac{1 - P_0}{H_0 - E_0} H_t(\phi_{4e}) P_0 \nonumber\\
&= \mathrm{const.} - E_{2\pi}\cos\phi_{4e},
\label{eq:SW4e}
\end{align}
with $E_{2\pi} \sim (|t_{2e}|^2 \xi_{\mathrm{qp}} / \Delta_{\mathrm{qp}}) L_y$, which is $2\pi$-periodic in $\phi_{4e}$. If local $2e$ order instead develops alongside $4e$ order ($\langle\Delta_{2e}\rangle \neq 0$), the internal Josephson term $-g(\Delta_{4e}^* \Delta_{2e}^2 + \hc)$ breaks $\Z_2$ locally, locks $\phi_{4e} = 2\phi_{2e} \pmod{2\pi}$, and confines $h/(4e)$ vortices in pairs, reducing the contacts to conventional $2e$ superconductors with elementary vortex flux $h/(2e)$ ($\Delta\phi_{4e} = 4\pi$)~\cite{Berg4e2009,RadzihovskyVishwanath2009}. Only when a deconfined charge-$2e$ bulk anyon condenses at pure $4e$ contacts do $n = 0$ and $n = 1$ stay locally indistinguishable while $\langle B_{2e}\rangle = 0$, protecting $4\pi$ branches in $\phi_{4e}$.

\emph{Vortex braiding and Corbino transmon dispersion.} Conceptually, branch switching can also be viewed through Aharonov--Bohm braiding with a unit condensate vortex, which carries magnetic flux $\Phi_v = h / Q$ in a superconductor~\cite{SenthilFisherGauge2000,HanssonOganesyanSondhi2004} or a $2\pi$ relative-layer phase winding with zero magnetic flux in an exciton condensate~\cite{Moon1995}. Taking a charge-$Q/p$ anyon around such a vortex accumulates the phase $e^{2\pi\ii/p}$. Dragging a unit vortex around $L_y$ across the radial tunneling path therefore gives
\begin{equation}
W_v T_\mu = e^{2\pi\ii/p} T_\mu W_v
\label{eq:vortexClock}
\end{equation}
and permutes the $p$ branches. In an actual gapped FQH or FCI barrier, however, no mobile Josephson vortex propagates along $L_y$, and experimental branch switching occurs via bulk $\eta$ anyons as discussed in Sec.~\ref{sec:poisoning}. By contrast, in an excitonic Corbino device where a central metallic contact mediates interlayer electron hopping of amplitude $t_{\mathrm{in}}$ inside the enclosed inner EC disk of single-electron charging energy $E_C = e^2 / (2C)$ and gate offset $N_g$, $2\pi$ phase slips directly govern the electrostatic branch splitting in Sec.~\ref{sec:poisoning}. After $n$ fractional anyons tunnel out of the inner disk, its relative charge is $Q(\hat{N} - n/p)$, where $\hat{N}$ counts integer $(e,-e)$ excitons of relative layer charge $Q = 2e$ on the inner disk and $\phi_{\mathrm{in}}$ is its conjugate condensate phase obeying $[\phi_{\mathrm{in}}, \hat{N}] = \ii$. Because hopping one electron between the two layers changes $\hat{N}$ by $\pm 1$~\cite{Moon1995}, sector $n$ obeys the transmon Hamiltonian~\cite{LikharevZorin1985,SchonZaikin1990,Koch2007Transmon}
\begin{equation}
H_{\mathrm{in}}^{(n)} = 4E_C\left(\hat{N} - \frac{n}{p} - N_g\right)^2 - t_{\mathrm{in}}\cos\phi_{\mathrm{in}}.
\label{eq:CorbinoTransmon}
\end{equation}
Writing $\hat{N} = -\ii\partial_{\phi_{\mathrm{in}}}$ on $2\pi$-periodic wavefunctions $\psi(\phi_{\mathrm{in}} + 2\pi) = \psi(\phi_{\mathrm{in}})$, the gauge transformation $\widetilde{\psi}(\phi_{\mathrm{in}}) = e^{-\ii(N_g + n/p)\phi_{\mathrm{in}}}\psi(\phi_{\mathrm{in}})$ removes the charge offset from the differential operator,
\begin{align}
\widetilde{H}_{\mathrm{in}}\widetilde{\psi} &= \bigl(-4E_C\partial_{\phi_{\mathrm{in}}}^2 - t_{\mathrm{in}}\cos\phi_{\mathrm{in}}\bigr)\widetilde{\psi}, \nonumber\\
\widetilde{\psi}(\phi_{\mathrm{in}} + 2\pi) &= e^{-2\pi\ii(N_g + n/p)}\widetilde{\psi}(\phi_{\mathrm{in}}).
\label{eq:transmonBC}
\end{align}
For $t_{\mathrm{in}} \gg E_C$, $\phi_{\mathrm{in}}$ is localized near $0 \pmod{2\pi}$, and only WKB instanton tunneling $\phi_{\mathrm{in}} \to \phi_{\mathrm{in}} \pm 2\pi$ depends on the twisted boundary condition in Eqn.~\eqref{eq:transmonBC}. Standard Mathieu asymptotics~\cite{LikharevZorin1985,MatveevLarkinGlazman2002,Koch2007Transmon} gives the inner-disk ground-state energy in sector $n$,
\begin{align}
E_{\mathrm{in}}^{(n)}(N_g) &= \bar{E}_{\mathrm{in}} - \frac{\epsilon_0}{2}\cos\!\left[2\pi\!\left(N_g + \frac{n}{p}\right)\right], \nonumber\\
\epsilon_0 &= 32\sqrt{\frac{2}{\pi}}\,E_C\left(\frac{t_{\mathrm{in}}}{2E_C}\right)^{3/4} e^{-\sqrt{8 t_{\mathrm{in}} / E_C}},
\label{eq:transmonExact}
\end{align}
where $\bar{E}_{\mathrm{in}}$ is the $n$-independent mean energy and $\epsilon_0$ is the transmon charge dispersion. In the Fourier branch basis $\ket{a}$, the variation of $E_{\mathrm{in}}^{(n)}$ across $n \in \Z_p$ acts as an off-diagonal branch-mixing matrix element opening an avoided crossing $\epsilon_0 / 2$ for $p \ge 3$ independent of $N_g$, giving Eqn.~\eqref{eq:transmonMain} while suppressing displacement-field noise sensitivity $|\partial E_{\mathrm{in}}^{(n)} / \partial N_g|$ by the same exponential factor. Because the disk capacitance $C \propto E_C^{-1}$ grows with contact area while $t_{\mathrm{in}}$ stays finite or grows with contact size, $\sqrt{8 t_{\mathrm{in}} / E_C}$ grows with $L_y$.

\section{Fermion-parity gauging of quantum spin Hall junctions}
\label{app:hallbar}

\begin{figure}[!tbp]
\centering
\includegraphics[width=\columnwidth]{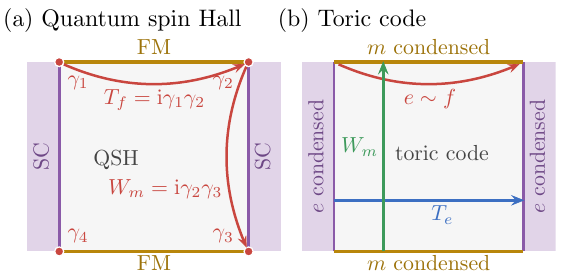}
\caption{Quantum spin Hall and toric-code Hall-bar junctions. (a) QSH bar between superconducting (SC) contacts and ferromagnetic (FM) edges, with corner Majorana modes $\gamma_1, \dots, \gamma_4$, edge transfer $T_f = \ii\gamma_1\gamma_2$, and parity operator $W_m = \ii\gamma_2\gamma_3$. (b) Gauged toric-code bar with $e$-condensed left and right contacts, $m$-condensed top and bottom edges (where $e \sim f$), bulk transfer $T_e$, and cross-junction string $W_m$.}
\label{fig:hallbars}
\end{figure}

Starting from the Fu--Kane junction~\cite{FuKane2009}, we obtain the toric-code Corbino junction of Sec.~\ref{sec:geometries} by gauging fermion parity~\cite{RanVishwanathLee2008,BarkeshliJianQi2013} and then joining the two ferromagnetic edges. Along the perimeter coordinate $u$ of the QSH Hall bar in Fig.~\ref{fig:hallbars}(a), the helical edge Nambu spinor $(\psi_\uparrow, \psi_\downarrow, \psi_\downarrow^\dagger, -\psi_\uparrow^\dagger)^T$ with pairing $\Delta_{\mathrm{SC}}(u)$ on the left and right contacts and Zeeman mass $B(u)$ on the top and bottom edges obeys~\cite{FuKane2009}
\begin{equation}
H_{\mathrm{QSH}} = -\ii\hbar v s_z \tau_z \partial_u + \Delta_{\mathrm{SC}}(u)\tau_x + B(u)s_x.
\label{eq:QSHedge}
\end{equation}
Because the spin and particle-hole Pauli matrices $s_x$ and $\tau_x$ commute with $s_x \tau_x = \pm 1$, Eqn.~\eqref{eq:QSHedge} decomposes into two Dirac modes of masses $B(u) + \Delta_{\mathrm{SC}}(u)$ and $B(u) - \Delta_{\mathrm{SC}}(u)$. Crossing each SC--FM corner reverses the sign of $B(u) - \Delta_{\mathrm{SC}}(u)$ and binds a normalizable Jackiw--Rebbi Majorana zero mode $\gamma_i = \gamma_i^\dagger$ ($\{\gamma_i,\gamma_j\} = 2\delta_{ij}$, $i = 1, \dots, 4$). With $P$ projecting onto the four-Majorana zero-mode subspace at $\phi = 0$, $P c_L P = u_L \gamma_1$ and $P c_R P = u_R \gamma_2$ map single-electron tunneling $-t_f e^{\ii\phi/2} c_L^\dagger c_R + \hc$ along the upper edge to
\begin{equation}
H_J(\phi) = -E_J\cos(\phi/2)\,T_f, \qquad T_f = \ii\gamma_1\gamma_2,
\label{eq:QSHHJ}
\end{equation}
with $E_J = 2|t_f u_L^* u_R|$ (choosing phases so $-t_f \ii u_L^* u_R = |t_f u_L^* u_R|$).

More generally, a short helical segment of normal transmission $D$ supports Andreev levels $\varepsilon_\pm(\phi) = \pm\Delta_{\mathrm{SC}}\sqrt{D}\cos(\phi/2)$~\cite{FuKane2009}, which reduce to Eqn.~\eqref{eq:QSHHJ} in the weak-tunneling limit $D \ll 1$ while merging with the continuum at $\phi = 0$ when $D = 1$. Advancing $\phi \to \phi + 2\pi$ sends $e^{\pm\ii\phi/2} \to -e^{\pm\ii\phi/2}$ on the right contact, flipping $(\gamma_2,\gamma_3) \to (-\gamma_2,-\gamma_3)$. Within the four-Majorana space at fixed total parity $-\gamma_1\gamma_2\gamma_3\gamma_4 = +1$, this transformation is generated by the right-contact parity $W_m = \ii\gamma_2\gamma_3$ (equivalently implemented by moving an $h/(2e)$ parity vortex across the junction), which satisfies $W_m T_f = -T_f W_m$ and swaps the two $4\pi$ branches.

Gauging fermion parity promotes the $\Z_2$ fermion-parity symmetry of the QSH bulk to a dynamical $\Z_2$ gauge theory~\cite{RanVishwanathLee2008}. The neutral $\Z_2$ parity flux $m$ becomes a deconfined boson, the electron $f$ carries fermionic spin $\theta_f = -1$ and mutual sign $M_{f,m} = -1$, and their bound state
\begin{equation}
e = f \times m, \qquad \theta_e = \theta_f \theta_m M_{f,m} = +1
\label{eq:gaugedBoson}
\end{equation}
is a boson of charge $e = Q/2$ in the $\Z_2$ toric code $\{1,e,m,f\}$ (Table~\ref{tab:QSHTC}). Since $e^2$ is a local Cooper pair, the superconducting contacts can condense $e$. Condensing the Kramers doublet $m$ breaks time-reversal symmetry and is allowed on the ferromagnetic edges. Each $e$/$m$ corner in Fig.~\ref{fig:hallbars}(b) binds a Majorana mode~\cite{Bombin2010,BarkeshliJianQi2013}. Along an $m$-condensed edge, $e = f \times m \sim f$, so $T_e$ acts as $T_f$.

Joining the two $m$-condensed edges removes the corner modes and closes the $m$ string into a loop $W_m$ around the annulus. This loop intersects the radial transfer path $T_e$ once, so $M_{m,e} = -1$ implies $W_m T_e = -T_e W_m$, and $W_m$ exchanges the two $4\pi$ branches.

\begin{table}[!tbp]
\caption{Comparison of the QSH Majorana Hall-bar junction and the toric-code Corbino junction.}
\label{tab:QSHTC}
\small
\setlength{\tabcolsep}{3pt}
\renewcommand{\arraystretch}{1.16}
\begin{ruledtabular}
\begin{tabular}{lll}
& QSH Hall bar & Toric-code Corbino \\
\hline
Carrier & \shortstack[l]{Electron via\\corner Majoranas} & \shortstack[l]{Bulk anyon $e$ via\\condensed contacts} \\
Transfer path & Connecting edge & Gapped bulk \\
Operator & $T_f = \ii\gamma_1\gamma_2$ & $T_e$ \\
Branch switch & \shortstack[l]{Parity-flux crossing\\$W_m = \ii\gamma_2\gamma_3$} & Bulk winding $W_m$ \\
Poisoning & \shortstack[l]{Unpaired lead\\electrons} & \shortstack[l]{Thermally activated\\bulk $m$ anyons} \\
Corner modes & Present & Absent \\
\end{tabular}
\end{ruledtabular}
\end{table}

\section{Gapless edge modes and sweep dynamics}
\label{app:sweep}

Here we derive the thermal free energy, current-noise spectrum, thresholds from irrelevant edge perturbations, adiabatic sweep bounds, and incoherent branch-switching rates used in Sec.~\ref{sec:partiallyGapped}, Sec.~\ref{sec:window}, Sec.~\ref{sec:poisoning}, and Sec.~\ref{sec:measurements}.

\emph{Thermal current and emission linewidth with gapless edge modes.} When a condensed tunneling operator acts as the identity on remaining gapless edge modes as in Eqn.~\eqref{eq:spectatorTower}, eigenstates in branch $a$ have energies $E_{a\ell}(\phi) = E_a(\phi) + \epsilon_\ell$ with $\partial_\phi \epsilon_\ell = 0$. When intra-branch edge relaxation is fast compared to $\dot{\phi}$ while inter-branch transitions remain slow ($\Gamma T_J \ll 1$), the current in branch $a$ follows from the restricted free energy
\begin{align}
F_a(\phi) &= -k_B T\ln\sum_\ell e^{-E_{a\ell}(\phi)/(k_B T)} \nonumber\\
&= E_a(\phi) + F_{\mathrm{gapless}}(T), \nonumber\\
I_a(\phi) &= \frac{Q}{\hbar}\partial_\phi F_a(\phi) = \frac{Q}{\hbar}\partial_\phi E_a(\phi),
\label{eq:sectorFreeEnergy}
\end{align}
independent of thermal occupation of the gapless modes. Likewise, with thermal Boltzmann weights $p_\ell = e^{-\epsilon_\ell / (k_B T)} / \sum_m e^{-\epsilon_m / (k_B T)}$, the current fluctuation $\delta\hat{I}_a = \hat{I}_a - \langle\hat{I}_a\rangle_a$ within branch $a$ has nonsymmetrized noise spectral density
\begin{align}
S_a(\omega) ={}& 2\pi\sum_{\ell,m} p_\ell\,\bigl|\bra{a,m}\delta\hat{I}_a\ket{a,\ell}\bigr|^2 \nonumber\\
&\times \delta\!\left(\omega - \frac{E_{am} - E_{a\ell}}{\hbar}\right).
\label{eq:edgeNoise}
\end{align}
At leading order in Eqn.~\eqref{eq:spectatorTower}, $\hat{I}_a = (Q/\hbar)\partial_\phi E_a(\phi)\,\id$, so $\delta\hat{I}_a = 0$ and $S_a(\omega) = 0$ identically: the $O(\hbar v / L_y)$ edge level spacing contributes zero broadening to the AC Josephson line at $\omega_J = QV / (p\hbar)$.

Dressing $T_\mu(y)$ by an irrelevant neutral boundary operator $\mathcal{O}_{\mathrm{irr}}(y)$ of combined scaling dimension $h_{\mathrm{irr}} > 2$ adds a subleading intra-branch perturbation,
\begin{align}
\delta H_{\mathrm{gapless}}^a(\phi) ={}& -\lambda_{\mathrm{irr}}\cos\!\left(\frac{\phi + 2\pi a}{p}\right) \nonumber\\
&\times \int_0^{L_y} dy\,\mathcal{O}_{\mathrm{irr}}(y),
\label{eq:irrelevantDressing}
\end{align}
with $|\bra{a,\ell'}\delta H_{\mathrm{gapless}}^a\ket{a,\ell}| \propto |\lambda_{\mathrm{irr}}|\,a_0^{h_{\mathrm{irr}}} L_y^{1 - h_{\mathrm{irr}}}$. Comparing $\partial_\phi \delta H_{\mathrm{gapless}}^a$ against $|E_{a\ell'} - E_{a\ell}| \sim \hbar v / L_y$ yields the strict intra-branch adiabatic threshold
\begin{equation}
|V| \ll \frac{\hbar^2 v^2}{Q |\lambda_{\mathrm{irr}}| a_0^{h_{\mathrm{irr}}}}\,L_y^{h_{\mathrm{irr}} - 3},
\label{eq:irrelevantThreshold}
\end{equation}
and even if neutral modes are excited within branch $a$, fast intra-branch equilibration preserves $a$ and leaves $I_a(\phi)$ $2\pi p$-periodic up to $O\bigl((a_0 / L_y)^{h_{\mathrm{irr}} - 1}\bigr)$ corrections. A marginal $h = 2$ energy-density dressing commutes with $H_{\mathrm{gapless}}$, contributing zero linewidth broadening and only a relative $O\bigl((k_B T a_0 / \hbar v)^2\bigr)$ thermal amplitude shift while preserving period $2\pi p$.

\emph{Adiabatic sweep bounds and separation from SNS junctions.} At an avoided crossing $\Delta_J$ with branch slope difference $s = |\partial_\phi(E_+ - E_-)|$, sweeping at $\dot{\phi} = QV / \hbar$ keeps the system on the same branch with Landau--Zener probability $P_{\mathrm{LZ}} = \exp[-\pi\Delta_J^2 / (2 s Q |V|)]$~\cite{Zener1932}, giving Eqn.~\eqref{eq:LZvoltage} at $s \sim E_J$, with $s = (\sqrt{3}/3)E_J$ at $\phi = \pi$ for $p = 3$ in Eqn.~\eqref{eq:generalBranches}. Staying adiabatic with respect to an excited state $\ket{j}$ outside the branch manifold requires
\begin{equation}
Q|V|\,|\bra{j}\partial_\phi H\ket{i}| \ll |E_j - E_i|^2,
\label{eq:adiabaticBound}
\end{equation}
defining $V_{\mathrm{ad}}$ in Eqn.~\eqref{eq:voltageWindow}. In a two-dimensional metallic SNS junction of fixed length $L_x$, the normal-state mean level spacing scales as inverse area $\propto 1/L_y$, while in a diffusive junction with transparent interfaces the quasiclassical proximity minigap closes at $\phi = \pi$~\cite{IvanovRotenBlatter2002}, leaving finite-size avoided crossings that shrink algebraically with $L_y$. At zero temperature, consider at fixed $L_x$ a sweep duration $\tau_{\mathrm{sweep}} = \tau_0 \exp(\sqrt{L_y / a_0})$ ($|V| \sim \hbar / (Q\tau_{\mathrm{sweep}})$) as $L_y \to \infty$. Every algebraically shrinking excitation gap satisfies Eqn.~\eqref{eq:adiabaticBound}, while the Landau--Zener exponent $\propto \Delta_J^2 \tau_{\mathrm{sweep}} / E_J$ tends to $0$ when $\Delta_J \propto e^{-L_y/\xi_y}$ ($P_{\mathrm{LZ}} \to 1$), whereas it diverges to $+\infty$ whenever $\Delta_J$ shrinks algebraically ($P_{\mathrm{LZ}} \to 0$), cleanly separating intrinsic boundary-condensed junctions from both FQH monolayers without boundary condensation and metallic SNS junctions~\cite{SauBergHalperin2012}.

\emph{Incoherent branch-switching rates.} Consider an environmental bath $B$ interacting with a branch-switching operator $O_\eta$ via $\lambda O_\eta B + \hc$, with bath spectral density $S_B(\omega) = \int dt\,e^{\ii\omega t}\langle B(t)B(0)\rangle$. Fermi's golden rule gives the transition rate between branches $\ket{i}$ and $\ket{f}$,
\begin{equation}
\Gamma_{i\to f} = \frac{|\lambda|^2}{\hbar^2}\,|\bra{f}O_\eta\ket{i}|^2\,S_B\!\left(\frac{E_i - E_f}{\hbar}\right).
\label{eq:FGRpoison}
\end{equation}
On a gapless boundary without anyon condensation where $O_\eta$ is a deconfined primary of dimension $h_\eta$, $\bra{f}O_\eta(y)\ket{i} \propto (a_0 / L_y)^{h_\eta}$ decays only algebraically, allowing algebraic zero-temperature relaxation whenever $E_i(\phi) > E_f(\phi)$. When $\mu$ condenses, every $\eta$ with $M_{\eta,\mu} \neq 1$ is confined at both contacts, and local electrons $f$ in the contacts satisfy $M_{f,\mu} = 1$ so electron tunneling and cotunneling preserve $a$ to all orders. At $T = 0$, virtual $\eta$ tunneling across $L_y$ gives $\bra{f}O_\eta\ket{i} \propto e^{-L_y/\xi_y}$, suppressing zero-temperature bath-assisted relaxation from an upper branch $E_i(\phi) > E_f(\phi)$ as $\Gamma_{T=0} \propto e^{-2L_y/\xi_y}$. At finite temperature, branch switching is dominated by thermally activated bulk $\eta$ quasiparticles diffusing across the annulus at rate $\Gamma(T) \propto L_y e^{-\Delta_{\mathrm{bulk}}/(k_B T)}$, with total rate $\Gamma = \Gamma_{T=0} + \Gamma(T)$ constrained by $\Gamma T_J \ll 1$ over $T_J = 2\pi p\hbar / (Q|V|)$~\cite{RainisLoss2012,Houzet2013}.

\section{\texorpdfstring{$K$}{K}-matrix realizations of the \texorpdfstring{$6\pi$}{6pi}-periodic platforms}
\label{app:49}

Here we verify the anyon quantum numbers, condensed fractional bosons $\mu$, and remaining gapless edge modes for all three $6\pi$-periodic ($p = 3$) platforms in Sec.~\ref{sec:candidatePlatforms}. For an Abelian state with symmetric integer matrix $K$ and charge vector $\boldsymbol{q}$, an integer vector $\boldsymbol{\ell}$ carries charge $Q_{\boldsymbol{q}}(\boldsymbol{\ell}) = e\boldsymbol{q}^T K^{-1}\boldsymbol{\ell}$, conformal spin $h(\boldsymbol{\ell}) = \frac{1}{2}\boldsymbol{\ell}^T K^{-1}\boldsymbol{\ell} \pmod 1$ ($\theta_{\boldsymbol{\ell}} = e^{2\pi\ii h(\boldsymbol{\ell})}$), and mutual braiding $M_{\boldsymbol{\ell},\boldsymbol{\ell}'} = \exp(2\pi\ii\boldsymbol{\ell}^T K^{-1}\boldsymbol{\ell}')$, while local electron combinations correspond to $\boldsymbol{\ell} \in K\Z^{\dim K}$.

\emph{$\nu = 1/3 + 2/3$ bilayer with exciton-condensate contacts.} Combining $\nu_\uparrow = 1/3$ ($K_\uparrow = 3$) with $\nu_\downarrow = 2/3 = 1 - 1/3$ ($K_\downarrow = \operatorname{diag}(1,-3)$) gives
\begin{equation}
K_{1/3+2/3} = \operatorname{diag}(3, 1, -3), \qquad \boldsymbol{q}_\pm = (1, \pm 1, \pm 1)^T,
\label{eq:K1323}
\end{equation}
where $\boldsymbol{q}_\pm$ measure total ($Q_\uparrow + Q_\downarrow$) and relative ($Q_\uparrow - Q_\downarrow$) layer charge. Choosing $\boldsymbol{\ell}_\mu = (1, 0, 1)^T$ gives $Q_+(\mu) = 0$, $Q_-(\mu) = 2e/3 = Q/3$ ($Q = 2e$), $\frac{1}{2}\boldsymbol{\ell}_\mu^T K_{1/3+2/3}^{-1}\boldsymbol{\ell}_\mu = 0$ ($\theta_\mu = +1$), and $3\boldsymbol{\ell}_\mu = K_{1/3+2/3}(1, 0, -1)^T$, which creates one electron in layer $\uparrow$ and one hole in layer $\downarrow$ (a local interlayer exciton). The integer mode $\boldsymbol{\ell}_{\mathrm{int}} = (0, 1, 0)^T$ satisfies $\boldsymbol{\ell}_{\mathrm{int}}^T K_{1/3+2/3}^{-1}\boldsymbol{\ell}_\mu = 0$ ($M_{\mathrm{int},\mu} = 1$) and connects continuously to the $\nu_{\mathrm{tot}} = 1$ integer mode of the EC contacts, while $\boldsymbol{\ell}_\eta = (1, 0, 0)^T$ gives $M_{\eta,\mu} = e^{2\pi\ii/3}$.

\emph{$\nu = -4/3$ FQSH state with superconducting contacts.} Combining time-reversal-conjugate $\nu = -2/3$ valleys $(K{\uparrow},\,K'{\downarrow})$ of opposite Hall conductances $\mp\frac{2}{3}\frac{e^2}{h}$ gives
\begin{equation}
K_{-4/3} = \operatorname{diag}(-1, 3, 1, -3), \qquad \boldsymbol{t} = (1, 1, 1, 1)^T,
\label{eq:K43}
\end{equation}
with $\boldsymbol{t}^T K_{-4/3}^{-1}\boldsymbol{t} = 0$. The composite vector $\boldsymbol{\ell}_\mu = (0, 1, 0, -1)^T$ binds $+e/3$ quasiholes from opposite valleys, giving $Q(\mu) = e\boldsymbol{t}^T K_{-4/3}^{-1}\boldsymbol{\ell}_\mu = 2e/3 = Q/3$, $\frac{1}{2}\boldsymbol{\ell}_\mu^T K_{-4/3}^{-1}\boldsymbol{\ell}_\mu = 0$ ($\theta_\mu = +1$), and $3\boldsymbol{\ell}_\mu = K_{-4/3}(0, 1, 0, 1)^T$, a local spin-valley-singlet Cooper pair of charge $2e$. Both integer modes $(1,0,0,0)^T$ and $(0,0,1,0)^T$ satisfy $M = 1$ with $\mu$, while $\boldsymbol{\ell}_\eta = (0, 1, 0, 0)^T$ gives $M_{\eta,\mu} = e^{2\pi\ii/3}$.

\emph{Chiral $\nu = 4/9$ Jain state and twisted $\Z_3$ reduction.} In the symmetric $4\times 4$ representation~\cite{Jain1989,WenZee1992},
\begin{align}
K &= I_4 + 2J_4, \qquad K^{-1} = I_4 - \frac{2}{9}J_4, \nonumber\\
\boldsymbol{t} &= (1,1,1,1)^T,
\label{eq:49Kmatrix}
\end{align}
where $J_4$ is the $4\times 4$ all-ones matrix and $\det K = 9$, giving $\nu = \boldsymbol{t}^T K^{-1}\boldsymbol{t} = 4/9$ and local electron $\boldsymbol{\ell}_f = K(1,0,0,0)^T = (3,2,2,2)^T$ ($Q_f = e$, $h_f = 3/2$, $\theta_f = -1$). The discriminant group $\Z^4 / K\Z^4 \simeq \Z_9$ is generated by $\boldsymbol{\ell}_\eta = (1,0,0,0)^T$ ($Q_\eta = e/9$, $h_\eta = 7/18$, $\theta_\eta = e^{7\pi\ii/9}$, with $9\boldsymbol{\ell}_\eta = K(7,-2,-2,-2)^T$ local). Binding $-3\boldsymbol{\ell}_\eta$ to $\boldsymbol{\ell}_f$ forms $\mu = \eta^{-3} f$ with $\boldsymbol{\ell}_\mu = (0,2,2,2)^T$, satisfying
\begin{align}
Q_\mu &= e\boldsymbol{t}^T K^{-1}\boldsymbol{\ell}_\mu = \frac{2e}{3}, \qquad \frac{1}{2}\boldsymbol{\ell}_\mu^T K^{-1}\boldsymbol{\ell}_\mu = 2, \nonumber\\
3\boldsymbol{\ell}_\mu &= (0,6,6,6)^T = K(-4,2,2,2)^T,
\label{eq:49muCheck}
\end{align}
giving $\theta_\mu = +1$, local charge-$2e$ Cooper pair $3\boldsymbol{\ell}_\mu$ ($-4 + 2 + 2 + 2 = 2$), and $M_{\eta,\mu} = e^{-2\pi\ii/3}$. Defining the bosonic generator $m = \eta f$ with $\boldsymbol{\ell}_m = (4,2,2,2)^T$ gives $\frac{1}{2}\boldsymbol{\ell}_m^T K^{-1}\boldsymbol{\ell}_m = \frac{26}{9} \equiv -\frac{1}{9} \pmod 1$, so $\theta_{m^s} = e^{-2\pi\ii s^2/9}$ and $M_{m^s,m^{s'}} = e^{-4\pi\ii s s'/9}$, while $e \equiv m^3$ represented by $\boldsymbol{\ell}_e = 3\boldsymbol{\ell}_\eta + \boldsymbol{\ell}_f = (6,2,2,2)^T$ has $\frac{1}{2}\boldsymbol{\ell}_e^T K^{-1}\boldsymbol{\ell}_e = 8$ ($\theta_e = +1$), $Q_e = 4e/3$, $M_{e,m} = e^{2\pi\ii/3}$, and $\mu \equiv e^2 \pmod{f^2}$. These anyon data match the twisted $\Z_3$ gauge theory~\cite{Ellison2022Twisted}
\begin{equation}
K_{\mathrm{tw}} = \begin{pmatrix} 0 & 3 \\ 3 & 2 \end{pmatrix}, \qquad \boldsymbol{q}_{\mathrm{tw}} = \begin{pmatrix} 4 \\ 0 \end{pmatrix},
\label{eq:49twist}
\end{equation}
where $(0,1)^T$ is $e$ ($Q_e = 4e/3$, $\theta_e = +1$) and $(1,0)^T$ is $m$ ($Q_m = -8e/9 \equiv e/9 \pmod e$, $\theta_m = e^{-2\pi\ii/9}$). Alone, $(K_{\mathrm{tw}}, \boldsymbol{q}_{\mathrm{tw}})$ gives $\sigma_{xy}^{\mathrm{tw}} = \boldsymbol{q}_{\mathrm{tw}}^T K_{\mathrm{tw}}^{-1}\boldsymbol{q}_{\mathrm{tw}} = -32/9$ and chiral central charge $c_K = 0$, so stacking four integer quantum Hall edge modes restores both $\sigma_{xy} = 4 - 32/9 = 4/9$ and $c_- = 4 + c_K = 4$ without changing the fractional braiding. The hole-doped state $\nu = -5/9 = -1 + 4/9$ similarly combines a filled $\nu = -1$ Chern band with $K = I_4 + 2J_4$, leaving net chiral central charge $c_- = 3$ and the same condensed charge-$2e/3$ boson $\mu$. Microscopically, $3\boldsymbol{\ell}_\mu = K(-4,2,2,2)^T$ transfers electrons across distinct chiral edge modes and carries net valley momentum $2\boldsymbol{K}$ in a single valley. Hybridizing the chiral $\nu = 4/9$ edge with non-chiral electrons in a disordered spin-orbit contact supplies both the counterpropagating electron mode needed to form a pinnable non-chiral boson field for $\mu$ and the momentum relaxation needed to prevent rapid spatial oscillations from averaging out the multi-mode pairing term~\cite{ChenWen2022Boundaries,KurilovichRainesGlazman2023}. Explicitly, adjoining one non-chiral contact electron pair via $K' = K \oplus \operatorname{diag}(1,-1)$ and $\boldsymbol{t}' = (1,1,1,1,1,1)^T$ yields the Haldane null vector~\cite{Haldane1995}
\begin{equation}
\boldsymbol{\ell}' = (0,-1,-1,-1,0,-1)^T, \qquad {\boldsymbol{\ell}'}^T {K'}^{-1}\boldsymbol{\ell}' = 0,
\label{eq:49null}
\end{equation}
which differs from $(\boldsymbol{\ell}_\mu,0,0)^T$ by a local neutral excitation and carries charge $e{\boldsymbol{t}'}^T {K'}^{-1}\boldsymbol{\ell}' = 2e/3$. Because $3\boldsymbol{\ell}' = K'(2,-1,-1,-1,0,3)^T$ represents a primitive local charge-$2e$ Cooper pair, $\cos(3{\boldsymbol{\ell}'}^T\boldsymbol{\Phi} - \phi)$ has bare scaling dimension $9$ at the decoupled edge and pins ${\boldsymbol{\ell}'}^T\boldsymbol{\Phi}$ under attractive interactions or strong proximity coupling. At $\nu = -5/9 = -1 + 4/9$ where $K_{-5/9} = K \oplus (-1)$ already contains a counterpropagating integer mode, $\boldsymbol{\ell}'_{-5/9} = (0,-1,-1,-1,-1)^T$ forms this null vector directly without extra contact channels. If intrinsic same-valley chiral $p$-wave superconductors are used instead, valley momentum matches automatically while interfacial scattering still relaxes inter-mode momentum mismatch, and their chiral Majorana edge modes obey antiperiodic boundary conditions around a smooth vortex-free Corbino ring~\cite{ReadGreen2000} and contribute no zero mode.

\section{Outer-edge Josephson energy in a Hall bar}
\label{app:hallbarEJ}

Here we review the pinned finite-segment Luttinger dispersion~\cite{FazioHekkingOdintsov1995,MaslovStone1996,StoneLin2011} and determine the winding periodicity set by coexisting integer edge modes for the open Hall bars in Sec.~\ref{sec:geometries}. Along a single outer vacuum edge $x \in [0, L_x]$, while the coexisting integer edge mode carries no counterflow current, the fractional $(1/3,-1/3)$ electron-hole sector carries counterpropagating chiral Laughlin fields $\Phi_\uparrow(x)$ and $\Phi_\downarrow(x)$ obeying $[\partial_x\Phi_{\uparrow,\downarrow}(x), \Phi_{\uparrow,\downarrow}(x')] = \pm\ii(2\pi/3)\delta(x - x')$. Introducing $\Phi = \Phi_\uparrow + \Phi_\downarrow$ and $\Theta = \Phi_\uparrow - \Phi_\downarrow$ with $[\partial_x\Theta(x), \Phi(x')] = \ii(4\pi/3)\delta(x - x')$, the Luttinger Hamiltonian along one outer edge reads
\begin{equation}
H_{\text{1-edge}} = \frac{3\hbar}{8\pi}\int_0^{L_x} dx\,\bigl[v_\Phi(\partial_x\Phi)^2 + v_\Theta(\partial_x\Theta)^2\bigr].
\label{eq:HallBar1EdgeH}
\end{equation}
At the left ($x = 0$) and right ($x = L_x$) contacts, strong proximity coupling in Eqn.~\eqref{eq:bilayercos} pins $3\Phi(0) = \phi_L + 2\pi a_L$ and $3\Phi(L_x) = \phi_R + 2\pi a_R - 6\pi m_u$ ($m_u \in \Z$), while leaving $\partial_x\Theta = 0$ in the ground state~\cite{Kulik1970,Ishii1970,FazioHekkingOdintsov1995,MaslovStone1996,FuKane2009,StoneLin2011}. Minimizing Eqn.~\eqref{eq:HallBar1EdgeH} at fixed $a \equiv a_R - a_L \bmod 3$ and $\phi \equiv \phi_R - \phi_L$ selects $\partial_x\Phi = (\phi + 2\pi a - 6\pi m_u)/(3 L_x)$. In $\nu = 1/3 + 2/3$, intra-layer electron conversion between the $-1/3$ and $+1$ edge modes in layer $\downarrow$ allows all integer windings $m_u \in \Z$ on each edge while the excitation-free 2D bulk locks the relative branch index $a$ of the upper and lower edges together, giving period $6\pi$. Likewise, in a superconducting $\nu = -4/3$ FQSH Hall bar, advancing $\phi$ by $6\pi$ pumps $2$ electrons per edge: the odd fermion-parity shifts of the $\pm 1/3$ and $\mp 1$ edge modes cancel modulo $2$ via intra-valley electron conversion, keeping $m_u \in \Z$ and period $6\pi$~\cite{Mong2014}. By contrast, in a superconducting $(1/3,-1/3)$ junction without a coexisting integer edge mode, advancing $\phi$ by $6\pi$ pumps $1$ electron per edge, so single-edge fermion parity restricts $m_u \in 2\Z$ and doubles the period to $12\pi$~\cite{Cheng2012}. Summing the two symmetric outer edges doubles the single-edge stiffness and yields Eqn.~\eqref{eq:HallBarParabola},
\begin{equation}
E_a(\phi) = E_0 + \frac{\hbar v_\Phi}{12\pi L_x}\min_{m\in\Z}(\phi + 2\pi a + 6\pi m)^2,
\label{eq:HallBarTotalApp}
\end{equation}
where $E_0$ collects $\phi$-independent oscillator energies. Expanding $E_0(\phi) - E_0 = \frac{\hbar v_\Phi}{12\pi L_x}\phi^2$ on $\phi \in [-3\pi, 3\pi]$ in $6\pi$-periodic Fourier harmonics $E_a(\phi) = \bar{E} - \sum_{k=1}^\infty E_{J,k}\cos[k(\phi + 2\pi a)/3]$ gives
\begin{align}
E_{J,k} &= -\frac{1}{3\pi}\int_{-3\pi}^{3\pi} d\phi\,\frac{\hbar v_\Phi}{12\pi L_x}\phi^2 \cos\!\left(\frac{k\phi}{3}\right) \nonumber\\
&= (-1)^{k+1}\,\frac{3\hbar v_\Phi}{\pi k^2 L_x},
\label{eq:HallBarHarmonics}
\end{align}
whose $k = 1$ fundamental $6\pi$ harmonic sets $E_J = E_{J,1} = 3\hbar v_\Phi / (\pi L_x)$ in Eqn.~\eqref{eq:HallBarEJ}, while $k = 3$ supplies a $2\pi$-periodic harmonic $E_{2\pi} = E_{J,3} = E_J / 9$ ($I_{2\pi} = I_J / 3$).

\section{Mixed-harmonic Shapiro steps}
\label{app:shapiro}

Here we review the voltage-bias Jacobi--Anger calculation~\cite{Shapiro1963,Russer1972,Houzet2013} of pure and mixed-harmonic Shapiro-step heights used in Sec.~\ref{sec:measurements} and Fig.~\ref{fig:shapiro}(b). Under a combined DC and microwave voltage bias $V(t) = V_{\mathrm{dc}} - V_{\mathrm{ac}}\cos\Omega t$ conjugate to condensate charge $Q$, integrating $\hbar\dot{\phi} = QV(t)$ with dimensionless drive amplitude $\tilde{v} = Q V_{\mathrm{ac}} / (\hbar\Omega)$ yields
\begin{equation}
\phi(t) = \phi_0 + \frac{Q V_{\mathrm{dc}}}{\hbar}t - \tilde{v}\sin\Omega t.
\label{eq:ShapiroPhase}
\end{equation}
Consider first the two-harmonic Corbino tunnel current $I(\phi) = I_J\sin(\phi/p) + I_{2\pi}\sin\phi$ containing both the condensed fractional harmonic and a $2\pi$-periodic harmonic. Substituting Eqn.~\eqref{eq:ShapiroPhase} and applying the Jacobi--Anger identity $e^{-\ii z\sin\Omega t} = \sum_{\ell\in\Z} J_\ell(z) e^{-\ii\ell\Omega t}$ gives
\begin{align}
I(t) ={}& I_J\operatorname{Im}\sum_{\ell\in\Z} J_\ell(\tilde{v}/p)\,e^{\ii\phi_0/p + \ii[Q V_{\mathrm{dc}}/(p\hbar) - \ell\Omega]t} \nonumber\\
&+ I_{2\pi}\operatorname{Im}\sum_{k\in\Z} J_k(\tilde{v})\,e^{\ii\phi_0 + \ii(Q V_{\mathrm{dc}}/\hbar - k\Omega)t}.
\label{eq:JacobiAngerI}
\end{align}
At conventional step voltages $V_s = s\hbar\Omega / Q$ ($s \in \Z$), time-averaging Eqn.~\eqref{eq:JacobiAngerI} selects $k = s$ in the second sum and $\ell = s / p$ when $s = m p$ ($m \in \Z$) in the first sum, yielding the DC supercurrent
\begin{align}
\overline{I}_s(\phi_0) ={}& I_{2\pi} J_s(\tilde{v})\sin\phi_0 \nonumber\\
&+
\begin{cases}
I_J J_{s/p}(\tilde{v}/p)\sin(\phi_0/p), & s = m p, \\
0, & s \neq m p,
\end{cases}
\label{eq:mixedBessel}
\end{align}
with vertical current-step height $\Delta I_s = \max_{\phi_0}\overline{I}_s(\phi_0) - \min_{\phi_0}\overline{I}_s(\phi_0)$ maximized over $\phi_0 \in [0, 2\pi p)$. Setting $I_{2\pi} = 0$ and $s = m p$ immediately recovers $V_m = m p\hbar\Omega / Q$ and $\Delta I_m = 2 I_J|J_m(\tilde{v}/p)|$ in Eqn.~\eqref{eq:ShapiroVoltages}~\cite{Shapiro1963,Russer1972,Houzet2013}. More generally, in the Hall-bar sawtooth current $I_a(\phi) = \sum_{k=1}^\infty (-1)^{k+1}(I_J / k)\sin[k(\phi + 2\pi a)/p]$ derived from Eqn.~\eqref{eq:HallBarHarmonics}, the $k$th harmonic carries frequency $k Q V_{\mathrm{dc}} / (p\hbar)$ and phase-locks to $\ell\Omega$ at $Q V_{\mathrm{dc}} / (\hbar\Omega) = p\ell / k$ with step scale $(2 I_J / k)|J_\ell(k\tilde{v}/p)|$, producing fractional subharmonic steps such as $3\ell / 2$ from $k = 2$ at $p = 3$~\cite{Russer1972}. Summing all resonant harmonics $n k$ ($n \ge 1$) coherently on step $Q V_{\mathrm{dc}} / (\hbar\Omega) = 3 / k$ at $p = 3$ gives an exact closed form. Writing the $6\pi$-periodic sawtooth as $I_a(\phi) = (I_J / 2)[(\phi + 2\pi a)/3]_{2\pi}$ with $[\theta]_{2\pi} \in [-\pi, \pi)$ and folding $k$ drive periods $\tau = \Omega t$ of Eqn.~\eqref{eq:ShapiroPhase} collapses the time average to $\overline{I} / I_J = (4\pi k)^{-1}\int_0^{2\pi} dx\,[\alpha + x - (k\tilde{v}/3)\sin x]_{2\pi}$, where $\alpha \equiv k(\phi_0 + 2\pi a)/3 + (k - 1)\pi \pmod{2\pi}$. For $k\tilde{v} \le 3$, $x - (k\tilde{v}/3)\sin x$ is monotonic and wraps once per period at $\alpha + x_* - (k\tilde{v}/3)\sin x_* = \pi$, integrating to $\overline{I} = (I_J \tilde{v} / 6)\sin x_*$ and yielding
\begin{equation}
\Delta I_{3/k} = \frac{I_J \tilde{v}}{3} \qquad (k\tilde{v} \le 3),
\label{eq:exactSawtoothStep}
\end{equation}
independent of $k$, which persists up to $k\tilde{v}/3 = b_* \approx 1.38$, defined by $b_* + \sqrt{b_*^2 - 1} - \arccos(1/b_*) = \pi/2$. The $k = 2, 3$ steps at $Q V_{\mathrm{dc}} / (\hbar\Omega) = 3/2$ and $1$ therefore match the $k = 1$ step at $3$ identically for $\tilde{v} \le b_*$, reach first maxima $\Delta I_{\max} = \pi I_J / (2k)$ at $\tilde{v}_{\max} = (3/k)\sqrt{1 + \pi^2 / 4} \approx 5.59 / k$, and leave the $3m$ plateaus dominant for $\tilde{v} \gtrsim 3$ across the first lobe. In current-biased overdamped junctions with shunt resistance $R$, the high-frequency limit $\hbar\Omega \gg Q R I_J$ maps onto Eqn.~\eqref{eq:mixedBessel} with $V_{\mathrm{ac}} \simeq R I_{\mathrm{ac}}$, whereas low-frequency drives require solving the resistively shunted junction equation self-consistently~\cite{Dominguez2017}.

\bibcontrol
\bibliographystyle{apsrev4-2}
\bibliography{references}

\end{document}